\documentclass[amt, manuscript]{copernicus}

\usepackage{csvsimple} 

\begin{document}

\title{A Divergence-Based Gaussian Process Framework For Emission Quantification And Uncertainty Estimation From Synthetic Satellite Observations}


\Author[1,2][anssi.koskinen@fmi.fi]{Anssi}{Koskinen} 
\Author[2]{Janne}{Nurmela}
\Author[3]{Teemu}{Härkönen}
\Author[2]{Johanna}{Tamminen}

\affil[1]{University of Helsinki, Helsinki, 00014, Finland}
\affil[2]{Finnish Meteorological Institute, Helsinki, 00560, Finland}
\affil[3]{Aalto University, Espoo, 02150, Finland}

\runningtitle{A Divergence-Based Gaussian Process Framework }

\runningauthor{Anssi Koskinen, Janne Nurmela, Teemu Härkönen, Johanna Tamminen}

\received{}
\pubdiscuss{} 
\revised{}
\accepted{}
\published{}

\firstpage{1}

\maketitle
\nolinenumbers

\begin{abstract}
In this work, we present a divergence-based Gaussian process framework for quantifying emissions from point sources using satellite observations of atmospheric carbon dioxide (CO$_2$) column concentrations. The method is based on Gauss's divergence theorem, which relates total emissions within a region to the spatially integrated divergence of the atmospheric CO$_2$ flux. The wind and concentration fields are modeled using Gaussian processes, enabling estimation of concentration gradients and the resulting CO$_2$ flux divergence through analytical differentiation. The resulting framework provides probabilistic estimates of CO$_2$ emissions from individual satellite overpasses together with principled uncertainty quantification. The method is evaluated using synthetic CO$_2$ observations from the upcoming CO$_2$ Monitoring (CO2M) constellation. The estimated emissions are comparable in accuracy to established methods, with a small negative bias of approximately 1 Mt yr$^{-1}$. The estimated uncertainties yield reliable intervals: around 68 \% and 95 \% of the true emissions fall within one- and two-standard-deviation intervals, respectively. Natural extensions of the framework include, for example, incorporating observations of co-emitted nitrogen dioxide (NO$_2$) into the model. Furthermore, since our approach yields spatially continuous emission fields, it could be combined with time-domain filtering to estimate emissions continuously over time. An important next step is to apply the method to real satellite observations. 
\end{abstract}


\introduction  
With ongoing climate change and rising global temperatures, quantifying anthropogenic greenhouse gas (GHG) emissions has become increasingly critical. To meet the goals set by national governments and the European Union to significantly reduce GHG emissions under the Paris Agreement, observation-based top-down GHG monitoring systems are required to complement and independently verify the bottom-up estimates reported in national emission inventories \citep{Janssen-Maenhout20}. To address these challenges, the European CO$_2$ Monitoring and Verification Support Capacity (CO2MVS) \citep{Janssen-Maenhout20, Pinty17} is being developed to provide observation-based estimates of anthropogenic $\text{CO}_2$ emissions. A central component of this system will be the European Commission-funded Copernicus Anthropogenic CO$_2$ Monitoring mission (CO2M), a constellation of three satellites, the first expected to be launched in 2028 \citep{Janssen-Maenhout20,Meijer20}. 

Over the past two decades, this growing demand has driven significant advances in satellite-based remote sensing technologies, resulting in instruments with enhanced spatial resolution, improved measurement accuracy, and increased temporal and geographical coverage \citep{Kuze09l,Crisp17,Nassar17,Veefkind12}. Satellite measurements of CO$_2$ are typically provided as the mean concentration of CO$_2$ in vertical column, known as the column-averaged dry-air mole fraction of CO$_2$ (XCO$_2$). These measurements provide valuable information on the spatial distribution and temporal variability of atmospheric CO$_2$ from regional to global scales. While satellite observations provide extensive information on atmospheric CO$_2$, understanding these observations requires knowledge of the underlying surface fluxes that give rise to the observed concentration patterns. These fluxes include emissions from anthropogenic and natural sources and uptake by carbon sinks, whose effects are further shaped by atmospheric transport.

Turning trace gas concentration satellite observations into emissions is a complex inverse problem. Solving this inverse problem typically involves the use of an atmospheric transport model, such as TM5 \citep{Huijnen10}, but running such models is computationally expensive. With missions such as CO2M expected to observe several tens of thousands of CO$_2$ plumes each year globally, computationally lightweight methods are required to process such large amounts of data \citep{Koene21, Kuhlmann21, Wang20}. A shared collection of these lightweight emission quantification methods was implemented in the Data-driven emission quantification (\textit{ddeq}) Python library \citep{Kuhlmann24} for quantifying both CO$_2$ and NO$_x$ emissions from synthetic observations of the CO2M satellite \citep{Kuhlmann20a, Kuhlmann21}. The \textit{ddeq}-library has been extensively used to benchmark various approaches using synthetic CO2M observations \citep{Santaren25} and TROPOMI NO$_2$ data \citep{Hakkarainen2024}.

One of the recently developed lightweight approaches is the divergence method, originally introduced to estimate NO$_x$ emissions from TROPOMI NO$_2$ retrievals and later applied to estimate CO$_2$ emissions \citep{Beirle19,Beirle21, Hakkarainen2022,Beirle23}. The divergence method is based on the steady-state form of the continuity equations, where the divergence of the flux field corresponds to the difference between the emissions and the sinks \citep{Jacob99,Koene24}. The partial derivatives required for the divergence computation are typically approximated numerically using finite difference schemes. However, because the concentration data are noisy, especially for well-mixed gases such as CO$_2$, the numerical derivatives and the resulting divergence fields exhibit substantial noise.
This numerical noise can be mitigated, for example, by temporally averaging multiple satellite overpasses to a suitable grid, which has been the standard practice in recent applications of the divergence method \citep{Hakkarainen2022, Santaren25}. 
Removing the need for temporal averaging is the main motivation for our work: to develop a framework for robust divergence-based emission estimation from individual overpasses with explicit error analysis. This framework also enables the cross-validation of single satellite overpasses between the divergence method and other conventional methods, such as the Gaussian plume model, cross-sectional flux, or integrated mass enhancement \citep{Santaren25}.

In this work, we present a Gaussian process (GP) approach to the divergence method. We demonstrate the approach using the SMARTCARB dataset of synthetic CO$_2$ observations, which was produced to closely mimic the $\text{CO}_2$ and $\text{NO}_x$ observations of the upcoming CO2M mission \citep{Kuhlmann20b}. The strength of the GP framework lies in the well-behaved properties of Gaussian random variables, which enable analytical posterior inference. Moreover, GPs interact naturally with linear operators: Any linear transformation of a GP is itself a GP \citep{Rasmussen05}, with a covariance kernel derived by applying the same linear transformation to the original kernel \citep{Sarkka11}. Since differentiation is a linear operator, required partial derivatives can be estimated directly from the data by analytically differentiating the fitted GP rather than performing numerical differentiation on noisy observations. Furthermore, this formulation provides a framework for analytical uncertainty quantification and enables emission estimations from individual satellite overpasses.

The structure of this paper is as follows. Section 2 describes the problem setup and the theoretical background of the divergence method. In Section 3, we reformulate the divergence method using Gaussian processes, and Section 4 details the computational implementation. Section 5 presents the results, and Section 6 provides discussion and concluding remarks.

\section{Problem setup}
Our aim is to estimate anthropogenic $\mathrm{CO}_2$ emissions from point sources, such as cities and power plants. The main data consists of remotely sensed $\mathrm{CO}_2$ observations from space-based imaging spectrometers, especially the upcoming CO2M mission. The key steps of this estimation process typically include plume detection, estimation of the $\mathrm{CO}_2$ background, determination of effective wind speed and direction, and inversion of satellite-observed total column-averaged $\text{CO}_2$ concentrations into quantitative emission estimates \citep{Kuhlmann24}. In this work, we assume that source locations are known, and both the concentration field and the wind field near an individual source are modeled using independent Gaussian processes.

The divergence method \citep{Beirle19,Beirle21,Beirle23}, developed to estimate NO$_x$ emissions from TROPOMI NO$_2$ retrievals, is based on the continuity equations \citep{Jacob99,Koene24} at steady state.
The main principle is that the divergence of a flux field, describing the flow of density per unit of time through a unit area, corresponds to the difference between emissions and sinks.
For long-lived trace gases, such as $\text{CO}_2$, which exhibit little to no decay due to atmospheric chemistry, the sinks can be assumed to be zero.
This results in a direct equivalence between the emissions and the flux field divergence.
In other words, for long-lived gases at a spatial location $\vec{s}\in\mathbb{R}^2$, the divergence of a flux field $ \vec{F}(\vec{s})$ can be written as
\begin{equation}
    \label{eq: divergence}
     E(\vec{s})-S(\vec{s})
     = E(\vec{s})
     = \nabla \cdot \vec{F}(\vec{s}) 
     = \nabla \cdot  \left[  \vec{v}(\vec{s}) f(\vec{s}) \right] = v(\vec{s}) \cdot \nabla f(\vec{s}) + f(\vec{s}) (\nabla\cdot \vec{v}(\vec{s})),
\end{equation}
where $\nabla \cdot$ denotes the divergence operator, $E \colon \mathbb{R}^2\to\mathbb{R}$ describes emissions, $ S \colon \mathbb{R}^2\to\mathbb{R} $ represents sinks, $f\colon\mathbb{R}^2\to\mathbb{R}$ is a trace gas concentration field, $\nabla f$ is the gradient of the concentration field, and $ \vec{v}(\vec{s}) = \left( v_x(\vec{s}), v_y(\vec{s}) \right)$ is a wind field with components $v_x\colon\mathbb{R}^2\to\mathbb{R}$ and $v_y\colon\mathbb{R}^2\to\mathbb{R}$.

In some applications \citep{Koene24}, the wind divergence term $f(\vec{s}) (\nabla\cdot\vec{v}(\vec{s}))$ is neglected by assuming the divergence in Eq.~\eqref{eq: divergence} to be dominated by the advection term $ \vec{v}(\vec{s}) \cdot \nabla f(\vec{s}) $. Mathematically, this is equivalent to assuming that the horizontal wind field is approximately divergence-free. This assumption has two important consequences. 
First, in a simply connected domain, it implies that there exists a scalar field $\psi\colon\mathbb{R}^2\to\mathbb{R}$ such that
\begin{equation}
\label{eq: stream_function}
    (v_x,v_y) = \left( \frac{{\partial \psi}}{\partial y}, -\frac{\partial \psi}{\partial x} \right),
\end{equation}
where the up to a constant unique function $\psi$ is commonly known as the two-dimensional stream function \citep{Batchelor2000, holton13}.
Furthermore, it reduces the divergence in Eq.~\eqref{eq: divergence} to an advection $A \colon \mathbb{R}^2 \to \mathbb{R}$ given by
\begin{equation} 
    A(\vec{s}) = \nabla \cdot \vec{F}(\vec{s}) = \vec{v}(\vec{s}) \cdot \nabla f(\vec{s}) = v_x(\vec{s})f_x(\vec{s}) + v_y(\vec{s})f_y(\vec{s}),
\label{eq: Advection}
\end{equation}
where $ f_x \colon \mathbb{R}^2 \to \mathbb{R} $ and $ f_y \colon \mathbb{R}^2 \to \mathbb{R} $ denote the components of the gradient of the concentration field. Ultimately, integrating the advection field yields an emission estimate \citep{Beirle23} as
\begin{equation} 
    \label{eq: emission estimate}
    Q_\Omega 
    = \iint_{\Omega} A(\vec{s})\,d\Omega
    = \iint_{\Omega} v_x(\vec{s})f_x(\vec{s}) + v_y(\vec{s})f_y(\vec{s}) \,d\Omega,
\end{equation}
where $Q_\Omega$ denotes the total emissions inside the domain $\Omega$ and $\vec{s}\in\Omega$ is the integration variable. For a detailed discussion of the theoretical background and assumptions underlying the divergence method, we refer the reader to Koene et al. (2024) \citep{Koene24}. In the following section, we detail our statistical method for evaluating the emission rate $Q_\Omega$.

\section{Methodology}
\label{sec: GP_stuff}
Traditionally, the required partial derivatives of the concentration field in Eq.~\eqref{eq: Advection} have been computed using finite difference schemes \citep{Hakkarainen2022,Koene24}, necessitating temporal averaging of individual satellite overpass measurements to reduce numerical errors induced by measurement noise. We amend this requirement by combining two existing approaches. First, we utilize a GP model of the concentration field \citep{Harkonen23} to compute the gradient of this field. Second, we impose a GP prior assumption on the unobserved, latent stream function \citep{Berlinghieri23} which in turn yields an analytical formula for the wind field components. Combining the concentration and the wind GPs allows us to penultimately model the advection field in Eq.~\eqref{eq: Advection} as a random field from which we can derive analytical expectation and variance presentations for the total emissions in Eq.~\eqref{eq: emission estimate}. This allows us to explicitly propagate uncertainty induced by the measurement noise into our total emission estimate.

\subsection{Gaussian process for the concentration field}
\label{subsec: conc_GP}

We model the concentration field $f$ as a Gaussian process $f(\vec{s}) \sim \mathcal{GP}(m_f(\vec{s}),k_f(\vec{s},\vec{s}'))$ where $m_f$ and $k_f$ are the mean and the kernel function of the GP. We choose the mean function to be a constant, and the kernel function as a Mat\'ern kernel \citep{Rasmussen05}.
In this formulation, a vector of noisy observations $\vec{z}_f\in\mathbb{R}^{N}$ of function $f$ at observation coordinates $\mathbf{s} = \left[\vec{s}_1,\dots,\vec{s}_N\right]^\intercal \in \mathbb{R}^{ N \times 2 }$, where each $ \vec{s}_n = \left( x_n, y_n \right) \in \mathbb{R}^{ 2 \times 1 } $ for $n \in \{ 1, \dots, N \}$, has a multivariate normal distribution
\begin{equation} 
\label{eq: conc_obs_distribution}
    \vec{z}_f = \vec{f} + \vec{\epsilon}\sim \mathcal{N} \left( \vec{\mu}, \mathbf{K}(\mathbf{s},\mathbf{s}\,;\vec{\theta}_f) + \sigma_\epsilon^2\mathbf{I} \right),
\end{equation}
where $\vec{f} := ( f( \vec{s}_1), \dots, f( \vec{s}_N) )\in\mathbb{R}^N$ denotes a vector of noise-free values of $f$, the vector $\vec{\epsilon} = \left( \epsilon_1, \dots, \epsilon_N \right) \in \mathbb{R}^N $ describes independent measurement errors, the vector $\vec{\mu}=(\mu\,,\dots,\mu)\in\mathbb{R}^N$ is the mean function evaluated over the coordinates $\mathbf{s}$, the real number $\sigma_\varepsilon\in(0,\infty)$ is the standard deviation of the background noise distribution $ \epsilon_n \sim \mathcal{N}( 0, \sigma_\varepsilon^2) $, the kernel matrix $\mathbf{K}(\mathbf{s},\mathbf{s}\,;\vec{\theta}_f)\in\mathbb{R}^{N\times N}$ is retrieved by evaluating the kernel function over the coordinates $\mathbf{s}$, and $\mathbf{I}$ is the identity matrix. Specifically, each element of the matrix $\mathbf{K}(\mathbf{s},\mathbf{s}\,;\vec{\theta}_f)$ is computed as
\begin{equation} 
\label{eq: conc_kernel_function_evaluation}
    [\mathbf{K}(\mathbf{s},\mathbf{s}\,; \vec{\theta}_f)]_{ij} := k_f( \vec{s}_i, \vec{s}_j\,; \vec{\theta}_f ),
\end{equation}
where $ i,j \in \{1, \dots, N \}$, and for the GP associated with the concentration field we use the Mat\'ern-5/2 kernel function
\begin{equation}
    \label{eq: matern_covariance}
    k_f(\vec{s},\vec{s}';\vec{\theta}_f) = \sigma_f^2 \left(1+\sqrt5 d(s,s';l_x,l_y,\alpha) + \frac{5}{3} d(\vec{s},\vec{s}';l_x,l_y,\alpha)^2\right)
    \cdot \exp \left(-\sqrt{5}d(\vec{s},\vec{s}';l_x,l_y,\alpha)\right)
\end{equation}
where $d\colon\mathbb{R}^2\times\mathbb{R}^2\to\mathbb{R}$ is an anisotropic metric function, vectors $s,s'\in\mathbb{R}^2$ are any two locations, the hyperparameter vector $\vec{\theta}_f = ( \sigma_f, l_x, l_y, \alpha)$ contains the parameters of the kernel. The first kernel parameter $\sigma_f\in(0,\infty)$ describes the concentration field variance at any location while the length scales $l_x,l_y\in(0,\infty)$ together with the rotation parameter $\alpha\in[-\pi,\pi)$ define the explicit expression of the anisotropic metric function given in Appendix \ref{Appendix: kernel_selection} determine the decrease rate of the covariance to a fixed location when moving further to any direction.

This is in contrast to existing approaches, where the exponential kernel function was used to alleviate excessive smoothing introduced by a squared exponential function \citep{Harkonen23}.
However, due to Eq.~\eqref{eq: emission estimate}, we are interested in modeling the partial derivatives $f_x(\vec{s})$ and $f_y(\vec{s})$.
This requires the kernel function to be twice-differentiable, and the Mat\'ern kernel with $\nu=5/2$ is the simplest twice-differentiable Mat\'ern kernel function, making it a natural choice.
Note that the exponential and squared exponential kernel functions are special cases of the Mat\'ern kernel function with $\nu = 1/2$ and $ \nu \rightarrow \infty $, respectively.
We discuss the specifics of the partial derivative GP construction at the end of this Section.

The log-likelihood associated with the distribution in Eq. \eqref{eq: conc_obs_distribution} is given as
\begin{equation}
    \label{eq:gp_log_likelihood}
    \log\mathcal{L}( \vec{z}_f \mid \vec{\theta}_f,\mu,\sigma_\varepsilon) 
    = -\frac{1}{2} (\vec{z}_f-\vec{\mu})^\intercal [\mathbf{K}(\mathbf{s},\mathbf{s}\,;\vec{\theta}_f) +\sigma_\epsilon^2\mathbf{I} ]^{-1}(\vec{z}_f-\vec{\mu})
    - \frac{1}{2} \log \left\vert \mathbf{K}(\mathbf{s},\mathbf{s}\,;\vec{\theta}_f)+\sigma_\epsilon^2\mathbf{I} \right\vert -\frac{N}{2} \log(2\pi),
\end{equation}
where $ \left\vert \,\cdot\, \right\vert $ denotes the matrix determinant. Via Bayes' theorem, combining the likelihood with a prior distribution yields a posterior distribution for the GP parameters as
\begin{equation}
    \label{eq: conc_param_posterior}
    p_\mathrm{pos}(\vec{\theta}_f,\mu,\sigma_\varepsilon\,\vert\,\vec{z}_f) \propto \mathcal{L}(\vec{z}_f\,\vert\,\vec{\theta}_f,\mu,\sigma_\varepsilon) p_\mathrm{pri}( \vec{\theta}_f, \mu, \sigma_\varepsilon),
\end{equation}
where $ p_\mathrm{pri}(\vec{ \theta}_f, \mu, \sigma_\varepsilon) $ denotes the prior distribution of the GP parameters. We use a maximum a posteriori (MAP) estimate \citep{Rasmussen05} for the GP parameters, which we can obtain by minimizing the negative log-posterior
\begin{equation}
    \label{eq: concentration_minimizer}
    \hat{ \vec{\theta}}_f,\hat{\mu}, \hat{\sigma}_\varepsilon 
    = \underset{ \vec{\theta}_f,\mu, \sigma_\varepsilon}{\mathrm{argmin}} \left\{ -\log p_{\text{pos} }( \vec{\theta}_f,\mu, \sigma_\varepsilon \mid \vec{z}_f)\right\},
\end{equation}
where $ \hat{ \vec{\theta}}_f,\hat{\mu}, \hat{\sigma}_\varepsilon $ denote the MAP estimates.
The detailed forms of the analytical gradient used in optimization are described in Appendix \ref{Appendix: analytical_derivatives}.
Alternatively, the posterior distribution in Eq.~\eqref{eq: conc_param_posterior} can be sampled with MCMC methods \citep{Gelman1995} for propagating parameter samples for further uncertainty propagation, or for an alternative point estimate. We opt for the MAP estimate for computational expediency.

Given the parameter MAP estimates, the joint distribution of $\vec{z}_f$ and predicted concentration field gradient components $\vec{f^*}_{\hspace{-0.2cm}x} := f_x( \mathbf{s}^* )$ and $\vec{f^*}_{\hspace{-0.2cm}y} := f_y( \mathbf{s}^* )$ at prediction locations $\mathbf{s}^*=(\vec{s}_1^*,\dots,\vec{s}_P^*)^\intercal\in\mathbb{R}^{P\times 2}$ can be written as a multivariate Gaussian distribution
\begin{equation} 
\label{eq: joint distribution}
    \begin{bmatrix}
        \vec{z}_f \\
        \vec{f^*}_{\hspace{-0.2cm}x} \\
        \vec{f^*}_{\hspace{-0.2cm}y}
    \end{bmatrix} \sim 
    \mathcal{N}
    \left(
    \begin{bmatrix}
        \vec{\mu} \\
        \vec{0} \\
        \vec{0} 
    \end{bmatrix},
    \begin{bmatrix}
        \mathbf{K}(\mathbf{s},\mathbf{s}\,;\hat{\vec{\theta}}_f) + \hat{\sigma}_{\varepsilon}^2I & 
        \mathbf{K}_{x'}(\mathbf{s},\mathbf{s}^*\,;\hat{\vec{\theta}}_f) & 
        \mathbf{K}_{y'}(\mathbf{s},\mathbf{s}^*\,;\hat{\vec{\theta}}_f) \\
        \mathbf{K}_x(\mathbf{s}^*,\mathbf{s}\,;\hat{\vec{\theta}}_f) & 
        \mathbf{K}_{xx'}(\mathbf{s}^*,\mathbf{s}^*\,;\hat{\vec{\theta}}_f) & 
        \mathbf{K}_{xy'}(\mathbf{s}^*,\mathbf{s}^*;\hat{\vec{\theta}}_f) \\
        \mathbf{K}_y(\mathbf{s}^*,\mathbf{s};\hat{\vec{\theta}}_f) &
        \mathbf{K}_{yx'}(\mathbf{s}^*,\mathbf{s}^*\,;\hat{\vec{\theta}}_f) &
        \mathbf{K}_{yy'}(\mathbf{s}^*,\mathbf{s}^*\,;\hat{\vec{\theta}}_f)
    \end{bmatrix}
    \right)
\end{equation}
where the vector $\vec{0}\in\mathbb{R}^P$ corresponds to the partial derivative of the mean function with respect to both $x$ and $y$ evaluated over $\vec{s^*}$, and the matrices $K$ with subscripts $x,y,x',y'$ denote covariance matrices with elements computed similarly to Eq.~\eqref{eq: conc_kernel_function_evaluation} but using the first and the second-order partial derivative of the kernel function $k_f$.
The partial derivatives of the Mat\'ern-5/2 covariance kernel are available analytically.
The analytical forms and the resulting covariance matrices are detailed in Appendix \ref{Appendix: analytical_derivatives}.

The expectation of the conditional multivariate Gaussian distribution of the joint distribution of $\vec{f^*}_{\hspace{-0.2cm}x}$ and $\vec{f^*}_{\hspace{-0.2cm}y}$ can be computed as
\begin{equation}
\label{eq: conc_gradient_expectation}
    \begin{bmatrix}
        \vec{E}_{f_x} \\
        \vec{E}_{f_y}
    \end{bmatrix}
    :=
    \mathbb{E}
    \left[
    \begin{pmatrix}
        \vec{f^*}_{\hspace{-0.2cm}x} \\
        \vec{f^*}_{\hspace{-0.2cm}y}
    \end{pmatrix} \Big\vert\, \vec{z}_f
    \right] 
    =
    \begin{bmatrix}
    \mathbf{K}_{x}(\mathbf{s}^*,\mathbf{s}\,;\hat{\vec{\theta}}_f) \\
    \mathbf{K}_{y}(\mathbf{s}^*,\mathbf{s}\,;\hat{\vec{\theta}}_f)
    \end{bmatrix}
    \left[ \mathbf{K}(\mathbf{s},\mathbf{s}\,;\hat{\vec{\theta}}_f) + \hat{\sigma}_\varepsilon^2\mathbf{I} \right]^{-1}(\vec{z}_f-\vec{\mu}),
\end{equation}
with the corresponding covariance being
\begin{equation}
\label{eq: conc_gradient_covariance}
\begin{split}
\begin{bmatrix}
    \mathbf{C}_{f_xf_x} & \mathbf{C}_{f_xf_y} \\
    \mathbf{C}_{f_yf_x} & \mathbf{C}_{f_yf_y}
\end{bmatrix}
:=&
\textrm{Cov}
\left[
\begin{pmatrix}
\vec{f^*}_{\hspace{-0.2cm}x} \\
\vec{f^*}_{\hspace{-0.2cm}y}
\end{pmatrix}
\Big\vert\, \vec{z}_f
\right]
=
\begin{bmatrix}
    \mathbf{K}_{xx'}(\mathbf{s}^*,\mathbf{s}^*\,;\hat{\vec{\theta}}_f) & 
    \mathbf{K}_{xy'}(\mathbf{s}^*,\mathbf{s}^*\,;\hat{\vec{\theta}}_f) \\
    \mathbf{K}_{yx'}(\mathbf{s}^*,\mathbf{s}^*\,;\hat{\vec{\theta}}_f) & 
    \mathbf{K}_{yy'}(\mathbf{s}^*,\mathbf{s}^*\,;\hat{\vec{\theta}}_f)
\end{bmatrix} 
\\
-&
\begin{bmatrix}
    \mathbf{K}_{x}(\vec{s^*},\mathbf{s}\,;\hat{\vec{\theta}}_f) \\
    \mathbf{K}_{y}(\mathbf{s}^*,\mathbf{s}\,;\hat{\vec{\theta}}_f)   
\end{bmatrix}
\left[
\mathbf{K}(\mathbf{s},\mathbf{s}\,;\hat{\vec{\theta}}_f) + \hat{\sigma}_\varepsilon^2\mathbf{I} 
\right]^{-1}
\begin{bmatrix}
    \mathbf{K}_{x'}(\mathbf{s},\mathbf{s}^*\,;\hat{\vec{\theta}}_f) &
    \mathbf{K}_{y'}(\mathbf{s},\mathbf{s}^*\,;\hat{\vec{\theta}}_f)
\end{bmatrix}.
\end{split}
\end{equation}
The component-wise expectations $\vec{E}_{f_x} \in \mathbb{R}^{ P }$ and $\vec{E}_{f_y} \in \mathbb{R}^{ P }$ together with covariance blocks $ \mathbf{C}_{f_xf_x} \in \mathbb{R}^{P \times P}$, $ \mathbf{C}_{f_xf_y} \in \mathbb{R}^{P \times P} $, $ \mathbf{C}_{f_yf_x} \in \mathbb{R}^{P \times P} $, and $ \mathbf{C}_{f_yf_y} \in \mathbb{R}^{P \times P} $ are defined for notational convenience for our statistical advection modeling.
Next, we formulate our Gaussian process construction for the stream function $\psi$, and by extension for the associated wind field components.
\subsection{Gaussian process of the wind field}
\label{subsec: wind_GP}
For the wind field, we start by assigning a GP prior on the stream function $\psi$ which defines the wind components according to Eq.~\eqref{eq: stream_function}.
Given measurements of this stream function, we would end up with a similar construction to the concentration field in Eq.~\eqref{eq: conc_obs_distribution}.
However, we are unable to directly observe the stream function but rather its partial derivatives.
In this construction, the function $\psi$ serves as a latent auxiliary variable.
The existence of the linear mapping from the stream function to the wind components allows us to analytically construct a related GP for the wind field components themselves \citep{Rasmussen05}.
Specifically, we can obtain the joint covariance structure of the wind field components analytically via differentiation of the kernel associated with the stream field GP, naturally encoding the physical correlation between the two components.

We model the stream function $\psi$ as a Gaussian process $\psi(\vec{s}) \sim\mathcal{GP}(m_\psi(\vec{s}),k_\psi(\vec{s},\vec{s}'))$ where, as before, $m_\psi$ and $k_\psi$ are the mean and the kernel function.
As the mean function, we use a bilinear form $m_\psi(x,y)=\mu_{v_x}y-\mu_{v_y}x$. For the kernel function, we use a squared exponential kernel.
At locations $\tilde{\mathbf{s}}=[\tilde{\vec{s}}_1,\dots,\tilde{\vec{s}}_M]^\intercal\in\mathbb{R}^{M\times 2}$ with each $\tilde{\vec{s}}_m=(\tilde{x}_m,\tilde{y}_m)\in\mathbb{R}^{2\times 1}$ for $m = \{1, \dots, M\}$, noisy observations of the wind field components $\vec{w}_x \in \mathbb{R}^M$ and $\vec{w}_y\in\mathbb{R}^M$ have a joint multivariate Gaussian distribution given by
\begin{equation}
\label{eq: wind_obs_distribution}
\begin{bmatrix}
\vec{w}_x \\
\vec{w}_y
\end{bmatrix}
=
\begin{bmatrix}
\vec{v}_{x} + \vec{\epsilon}_x \\
\vec{v}_{y} + \vec{\epsilon}_y
\end{bmatrix}
\sim \mathcal{N}
\left(
\begin{bmatrix}
\vec{\mu}_{v_x} \\
\vec{\mu}_{v_y}
\end{bmatrix},
\begin{bmatrix}
\mathbf{K}_{yy'}(\tilde{\mathbf{s}},\tilde{\mathbf{s}}\,;\vec{\theta}_\psi) + \sigma_{\varepsilon_x}^2\mathbf{I} & -\mathbf{K}_{yx'}(\tilde{\mathbf{s}},\tilde{\mathbf{s}}\,;\vec{\theta}_\psi) \\
-\mathbf{K}_{xy'}(\tilde{\mathbf{s}},\tilde{\mathbf{s}}\,;\vec{\theta}_\psi) & \mathbf{K}_{xx'}(\tilde{\mathbf{s}},\tilde{\mathbf{s}}\,;\vec{\theta}_\psi) + \sigma_{\varepsilon_y}^2\mathbf{I}
\end{bmatrix}
\right),
\end{equation}
where $\vec{v}_x = \left(v_x(\tilde{\vec{s}}_1),\dots,v_x(\tilde{\vec{s}}_M) \right)\in\mathbb{R}^M$ and $\vec{v}_y=(v_y(\tilde{\vec{s}}_1),\dots,v_y(\tilde{\vec{s}}_M))\in\mathbb{R}^M$ are noise-free values of the wind components, vectors $\vec{\mu}_{v_x}=(\mu_{v_x},\dots,\mu_{v_x})\in\mathbb{R}^M$ and $\vec{\mu}_{v_y}=(\mu_{v_y},\dots,\mu_{v_y})\in\mathbb{R}^M$ are constants means of the wind field components $v_x,v_y$, and finally random vectors $\vec{\epsilon}_x,\vec{\epsilon}_y$ describe the independent noise of the wind components with multivariate normal distributions $\vec{\epsilon}_x\sim\mathcal{N}(\vec{0},\sigma_{\varepsilon_x}^2\mathbf{I}),\vec{\epsilon}_y\sim\mathcal{N}(\vec{0},\sigma_{\varepsilon_y}^2\mathbf{I})$ with $\sigma_{\varepsilon_x}^2,\sigma_{\varepsilon_y}^2$ being the noise variances for the wind components.
Elements of the second-order covariance matrices are computed using the second-order derivatives of the kernel function $k_\psi$ as
\begin{equation}
    \label{eq: wind_kernel_function_evaluation}
    \begin{aligned}
    {[}\mathbf{K}_{yy'}(\tilde{\mathbf{s}},\tilde{\mathbf{s}}\,;\vec{\theta}_\psi){[}_{ij} &= \frac{\partial^2k_\psi}{\partial y\partial y'}(\tilde{\vec{s}}_i,\tilde{\vec{s}}_j\,;\vec{\theta}_\psi), 
    \\
    {[}\mathbf{K}_{xx'}(\tilde{\mathbf{s}},\tilde{\mathbf{s}}\,;\vec{\theta}_\psi){[}_{ij} &= \frac{\partial^2k_\psi}{\partial x\partial x'}(\tilde{\vec{s}}_i,\tilde{\vec{s}}_j\,;\vec{\theta}_\psi), 
    \\
    {[}\mathbf{K}_{xy'}(\tilde{\mathbf{s}},\tilde{\mathbf{s}}\,;\vec{\theta}_\psi){[}_{ij} &= \frac{\partial^2k_\psi}{\partial x\partial y'}(\tilde{\vec{s}}_i,\tilde{\vec{s}}_j\,;\vec{\theta}_\psi), 
    \\
    {[}\mathbf{K}_{yx'}(\tilde{\mathbf{s}},\tilde{\mathbf{s}}\,;\vec{\theta}_\psi){[}_{ij} &= \frac{\partial^2k_\psi}{\partial y\partial x'}(\tilde{\vec{s}}_i,\tilde{\vec{s}}_j\,;\vec{\theta}_\psi).
    \end{aligned}
\end{equation}
The matrices $ K_{yy'}(\tilde{\mathbf{s}},\tilde{\mathbf{s}}\,;\vec{\theta}_\psi), K_{xx'}(\tilde{\mathbf{s}},\tilde{\mathbf{s}}\,;\vec{\theta}_\psi) \in \mathbb{R}^{M \times M} $ are the variance-covariance matrices determining the covariance of the partial derivatives with themselves, while $\mathbf{K}_{yx'}(\tilde{\mathbf{s}},\tilde{\mathbf{s}}\,;\vec{\theta}_\psi), \mathbf{K}_{xy'}(\tilde{\mathbf{s}},\tilde{\mathbf{s}}\,;\vec{\theta}_\psi) \in \mathbb{R}^{M \times M} $ are the cross-covariance matrices determining the covariance between the partial derivatives.
Note that due to symmetry of the covariance matrix, we have $\mathbf{K}_{xy'}(\tilde{\mathbf{s}},\tilde{\mathbf{s}}\,;\vec{\theta}_\psi)=\mathbf{K}_{yx'}(\tilde{\mathbf{s}},\tilde{\mathbf{s}}\,;\vec{\theta}_\psi)$.
The explicit form of the squared exponential kernel function $k_\psi$ is given by
\begin{equation}
\label{eq: SE_kernel}
k_\psi( \vec{s}, \vec{s}';\vec{\theta}_\psi) = \sigma_\psi^2\exp\left(-\frac{(x-x')^2+(y-y')^2}{2l_\psi^2}\right)
\end{equation}
where $\vec{s}=(x,y)$ and $\vec{s}'=(x',y')$, the parameter $\sigma_\psi^2$ correspond the variance of the function $\psi$ at each location and the $l_\psi$ is the length scale. Calculations for the explicit expressions for the second-order partial derivatives of the squared exponential kernel are presented in Appendix \ref{Appendix: analytical_derivatives}.

As with the GP for the concentration field, we find the MAP estimate $(\hat{\vec{\theta}}_\psi,\hat{\mu}_{v_x},\hat{\mu}_{v_y},\hat{\sigma}_{\varepsilon_x},\hat{\sigma}_{\varepsilon_y})$ by minimizing a negative log-posterior. The log-likelihood associated with the distribution in Eq. \eqref{eq: wind_obs_distribution} is given by
\begin{equation}
\begin{aligned}
\mathcal{L}(\vec{w}_x,\vec{w_y}\mid \vec{\theta}_\psi,\mu_{v_x},\mu_{v_y},\sigma_{\varepsilon_x},\sigma_{\varepsilon_y}) 
= &-\frac{1}{2}
\begin{bmatrix}
\vec{w}_x-\vec{\mu}_{v_x} \\
\vec{w}_y-\vec{\mu}_{v_y}
\end{bmatrix}^\intercal
[\mathbf{D}(\tilde{\mathbf{s}},\tilde{\mathbf{s}}\,;\vec{\theta}_\psi) + \mathbf{\Sigma}_\varepsilon]^{-1}
\begin{bmatrix}
\vec{w}_x-\vec{\mu}_{v_x} \\
\vec{w}_y-\vec{\mu}_{v_y}
\end{bmatrix}
\\
&- \frac{1}{2}\log|\mathbf{D}(\tilde{\mathbf{s}},\tilde{\mathbf{s}}\,;\vec{\theta}_\psi)+\mathbf{\Sigma}_\varepsilon| - M\log(2\pi)
\end{aligned}
\end{equation}
where the block kernel matrix $\mathbf{D}(\tilde{\mathbf{s}},\tilde{\mathbf{s}}\,;\vec{\theta}_\psi)$ and noise variance matrix $\mathbf{\Sigma}_\varepsilon$ are defined as
\begin{equation}
\label{eq: block_matrix}
\mathbf{D}(\tilde{\mathbf{s}},\tilde{\mathbf{s}}\,;\vec{\theta}_\psi) := 
\begin{bmatrix}
\mathbf{K}_{yy'}(\tilde{\mathbf{s}},\tilde{\mathbf{s}},;\vec{\theta}_\psi) & -\mathbf{K}_{yx'}(\tilde{\mathbf{s}},\tilde{\mathbf{s}}\,;\vec{\theta}_\psi) \\
-\mathbf{K}_{xy'}(\tilde{\mathbf{s}},\tilde{\mathbf{s}}\,;\vec{\theta}_\psi) & \mathbf{K}_{xx'}(\tilde{\mathbf{s}},\tilde{\mathbf{s}}\,;\vec{\theta}_\psi)
\end{bmatrix},
\mathbf{\Sigma}_\varepsilon := 
\begin{bmatrix}
\sigma_{\varepsilon_x}^2\mathbf{I} & 0 \\
0 & \sigma_{\varepsilon_y}^2\mathbf{I}
\end{bmatrix}.
\end{equation}
As before, according to Bayes' theorem, the posterior distribution of the GP parameters is proportional to the likelihood $\mathcal{L}$ and the prior distribution $p_{\mathrm{pri}}$ as
\begin{equation}
\label{eq: wind_param_posterior}
p_\mathrm{pos}(\vec{\theta}_\psi,\mu_{v_x},\mu_{v_y},\sigma_{\varepsilon_x},\sigma_{\varepsilon_y}
\mid \vec{w}_x,\vec{w}_y)
\propto \mathcal{L}(\vec{w}_x,\vec{w_y}\mid \vec{\theta}_\psi,\mu_{v_x},\mu_{v_y},\sigma_{\varepsilon_x},\sigma_{\varepsilon_y}) p_\mathrm{pri}(\vec{\theta}_\psi,\mu_{v_x},\mu_{v_y},\sigma_{\varepsilon_x},\sigma_{\varepsilon_y}),
\end{equation}
and minimizing this negative log-posterior yields the MAP estimate for the parameters associated with the stream function GP as
\begin{equation}
\label{eq: wind_minimizer}
\hat{\vec{\theta}}_\psi,\hat{\mu}_{v_x},\hat{\mu}_{v_y},\hat{\sigma}_{\varepsilon_x},\hat{\sigma}_{\varepsilon_y}
= \underset{ \vec{\theta}_\psi, \mu_{v_x}, \mu_{v_y}, \sigma_{\varepsilon_x},\sigma_{\varepsilon_y}}{\mathrm{argmin}} \left\{ -\log p_{\mathrm{pos} }( \vec{\theta}_\psi, \mu_{v_x}, \mu_{v_y}, \sigma_{\varepsilon_x},\sigma_{\varepsilon_y} \mid \vec{w}_x, \vec{w}_y)\right\}.
\end{equation}
where $\hat{\vec{\theta}}_\psi,\hat{\mu}_{v_x},\hat{\mu}_{v_y},\hat{\sigma}_{\varepsilon_x},\hat{\sigma}_{\varepsilon_y}$ denotes the MAP estimate.
For this optimization, we are again able to utilize the analytical gradient as described in Appendix \ref{Appendix: analytical_derivatives}.

Next, we predict the wind components at coordinates $\mathbf{s}^*$ which correspond the same prediction coordinates as the concentration field predictions.
Given the above MAP estimate, the joint distribution of the vertically stacked wind data and predicted wind field components is
\begin{equation} 
\label{eq: joint distribution wind}
    \begin{bmatrix}
        \vec{w}_{x} \\
        \vec{w}_{y} \\
        {\vec{v}^*}_{\hspace{-0.15cm}x} \\
        {\vec{v}^*}_{\hspace{-0.15cm}y}
    \end{bmatrix} \sim 
    \mathcal{N}
    \left(
    \begin{bmatrix}
        \hat{\vec{\mu}}_{v_x} \\
        \hat{\vec{\mu}}_{v_y} \\
        {\vec{\hat{\mu}}^*}_{\hspace{-0.15cm}v_x} \\
        {\vec{\hat{\mu}}^*}_{\hspace{-0.15cm}v_y}
    \end{bmatrix},
    \begin{bmatrix}
        \mathbf{D}(\tilde{\mathbf{s}},\tilde{\mathbf{s}}\,;\hat{\vec{\theta}}_\psi) + \mathbf{\Sigma}_{\hat{\varepsilon}} & \mathbf{D}(\tilde{\mathbf{s}},\mathbf{s}^*\,;\hat{\vec{\theta}}_\psi) \\
        \mathbf{D}(\mathbf{s}^*,\tilde{\mathbf{s}}\,;\hat{\vec{\theta}}_\psi) & \mathbf{D}(\mathbf{s}^*,\mathbf{s}^*\,;\hat{\vec{\theta}}_\psi)
    \end{bmatrix}
    \right),
\end{equation}
where the matrices $\mathbf{D}(\tilde{\mathbf{s}},\tilde{\mathbf{s}}\,;\hat{\vec{\theta}}_w)\in\mathbb{R}^{2M\times 2M}$, $\mathbf{D}(\tilde{\mathbf{s}},\mathbf{s}^*\,;\hat{\vec{\theta}}_w)\in\mathbb{R}^{2M\times 2P}$, $\mathbf{D}(\mathbf{s}^*,\tilde{\mathbf{s}}\,;\hat{\vec{\theta}}_w)\in\mathbb{R}^{2P\times 2M}$ and
$\mathbf{D}(\mathbf{s}^*,\mathbf{s}^*\,;\hat{\vec{\theta}}_w)\in\mathbb{R}^{2P\times 2P}$ are computed according to Eq.~\eqref{eq: block_matrix}, resulting in the shape $(2M+2P)\times (2M+2P)$ where $2(M+P)$ corresponds two times the number of the observations plus the number of predictions.
The conditional predictive expectation for ${\vec{v}^*}_{\hspace{-1.5mm}x}$ and ${\vec{v}^*}_{\hspace{-1.5mm}y}$ is
\begin{equation}
\label{eq: wind_expectation}
\begin{bmatrix}
    \vec{E}_{v_x} \\
    \vec{E}_{v_y}
\end{bmatrix}
:=
\mathbb{E}
\left[
\begin{pmatrix}
{\vec{v}^*}_{\hspace{-1.5mm}x} \\
{\vec{v}^*}_{\hspace{-1.5mm}y}
\end{pmatrix}
\Bigg\vert\,
\begin{pmatrix}
\vec{w}_{x} \\
\vec{w}_{y}
\end{pmatrix}
\right]
= 
\begin{bmatrix}
{\vec{\hat{\mu}}^*}_{\hspace{-1.5mm}v_x} \\
{\vec{\hat{\mu}}^*}_{\hspace{-1.5mm}v_y}
\end{bmatrix}
+ 
\mathbf{D}(\mathbf{s}^*,\tilde{\mathbf{s}}\,;\hat{\vec{\theta}}_\psi)
[\mathbf{D}(\tilde{\mathbf{s}},\tilde{\mathbf{s}}\,;\hat{\vec{\theta}}_\psi) + \mathbf{\Sigma}_{\hat{\varepsilon}}]^{-1}
\begin{bmatrix}
\vec{w}_{x} - \hat{\vec{\mu}}_{v_x} \\
\vec{w}_{y} - \hat{\vec{\mu}}_{v_y}
\end{bmatrix},
\end{equation}
and the conditional covariance matrix can be obtained as
\begin{equation}
\label{eq: wind_covariance}
\begin{bmatrix}
    \mathbf{C}_{v_xv_x} & \mathbf{C}_{v_xv_y} \\
    \mathbf{C}_{v_yv_x} & \mathbf{C}_{v_yv_y}
\end{bmatrix}
:=
\mathrm{Cov}
\left[
\begin{pmatrix}
{\vec{v}^*}_{\hspace{-1.5mm}x} \\
{\vec{v}^*}_{\hspace{-1.5mm}y}
\end{pmatrix}
\Bigg\vert\,
\begin{pmatrix}
\vec{w}_{x} \\
\vec{w}_{y}
\end{pmatrix}
\right]
= \mathbf{D}(\mathbf{s}^*,\mathbf{s}^*\,;\hat{\vec{\theta}}_\psi) - \mathbf{D}(\mathbf{s}^*,\tilde{\mathbf{s}}\,;\hat{\vec{\theta}}_\psi)[\mathbf{D}(\tilde{\mathbf{s}},\tilde{\mathbf{s}}\,;\hat{\vec{\theta}}_\psi) + \mathbf{\Sigma}_{\hat{\varepsilon}}]^{-1}\mathbf{D}(\tilde{\mathbf{s}},\mathbf{s}^*\,;\vec{\hat{\theta}}_\psi),
\end{equation}
where we have defined component-wise expectation $\vec{E}_{v_x}\in\mathbb{R}^P$ and $\vec{E}_{v_y}\in\mathbb{R}^P$ together with matrices $\mathbf{C}_{v_xv_x}\in\mathbb{R}^{2P\times 2P}$, $\mathbf{C}_{v_xv_y}\in\mathbb{R}^{2P\times 2P}$, $\mathbf{C}_{v_yv_x}\in\mathbb{R}^{2P\times 2P}$ and $\mathbf{C}_{v_yv_y}\in\mathbb{R}^{2P\times 2P}$ for notational convenience.
In the following section, we construct emission expectation and variance estimates by combining the predictive means and covariances of the wind and concentration fields for the advection field, followed by integration.

\subsection{Expectation and variance of the emission}
\label{subsec: emission_estimate}
We combine Eqs.~\eqref{eq: joint distribution} and \eqref{eq: joint distribution wind} to construct a predicted random advection field $\vec{A}^*$ at the prediction location $\vec{s}^*$ according to Eq.~\eqref{eq: Advection}.
By linearity of conditional expectation, we can compute the conditional expectation and variance for the emission as
\begin{equation}
\label{eq: emission_expectation}
\mathbb{E}[Q_\Omega\mid\vec{z}_f,\vec{w}_{x},\vec{w}_{y}]
= \mathbb{E}\left[\iint_{\Omega}A(\vec{s}) d\Omega\,\Big\vert\,\vec{z},\vec{z}_{v_x},\vec{z}_{v_y}\right]
= \iint_{\Omega}\mathbb{E}[ A(\vec{s}) \mid\vec{z},\vec{z}_{v_x},\vec{z}_{v_y}]\,d\Omega,
\end{equation}
and
\begin{equation}
\label{eq: emission_variance}
\text{Var}[Q_\Omega\,\vert\,\vec{z}_f,\vec{w}_{x},\vec{w}_{y}] = \iint_{\Omega}\iint_{\Omega'}\text{cov}\left( A(\vec{s}),A(\vec{s}')\,\vert\,\vec{z},\vec{w}_{x},\vec{w}_{y} \right)\,d\Omega'\,d\Omega,
\end{equation}
where $\vec{s}\in\Omega$ and $\vec{s}'\in\Omega'$.
In practice, we need to approximate both of the integrals \eqref{eq: emission_expectation} and \eqref{eq: emission_variance} numerically.
For the expectation, we compute the Riemann sum approximation using
\begin{equation}
\label{eq: emission_expectation_discrete}
\mathbb{E}[Q_\Omega\,\vert\,\vec{z}_f,\vec{w}_{x},\vec{w}_{y}] \approx \sum_{p=1}^{P}\mathbb{E}[\vec{A^*}\mid\vec{z}_f,\vec{w}_{x},\vec{w}_{y}]_p \Delta\Omega_p,
\end{equation}
where $ \Delta\Omega_p $ is an intersection area between the domain $\Omega$ and some neighborhood around the prediction location $\vec{s}_p^*$ and $ \mathbb{E}[\vec{A^*}\mid\vec{z}_f,\vec{w}_{x},\vec{w}_{y}]_p $ is the $p_\text{th}$ component of the conditional expectation vector
\begin{equation}
\label{eq: advection_expect_discrete}
\mathbb{E}[\vec{A^*}\mid\vec{z}_f,\vec{w}_{x},\vec{w}_{y}]
= \vec{E}_{v_x}\odot\vec{E}_{f_x} + \vec{E}_{v_y}\odot\vec{E}_{f_y},
\end{equation}
with $ \odot $ denoting the element-wise multiplication.
In turn, for the conditional variance we have another Riemann sum
\begin{equation}
\label{eq: emission_variance_discrete}
\text{Var}[Q_\Omega\mid\vec{z}_f,\vec{w}_{x},\vec{w}_{y}] \approx \sum_{p=1}^{P}\sum_{q=1}^{P}\text{Cov}[\vec{A^*}\mid\vec{z}_f,\vec{w}_{x},\vec{w}_{y}]_{pq} \Delta\Omega_q\Delta\Omega_p
\end{equation}
where again $ \Delta\Omega_p,\Delta\Omega_q $ are intersection areas between the domain $ \Omega $ and some neighborhoods around the prediction location $\vec{s}_p^*,\vec{s}_q^*$, and $ \text{Cov}[\vec{A^*}\mid\vec{z}_f,\vec{w}_{x},\vec{w}_{y}]_{pq} $ is the $pq_\text{th}$ element of the conditional covariance matrix
\begin{equation}
\label{eq: advection_cov_discrete}
\begin{split}
\text{Cov}[\vec{A^*}\,\vert\,\vec{z}_f,\vec{w}_{x},\vec{w}_{y}]
=&\,\mathbf{C}_{v_xv_x}\odot\mathbf{C}_{f_xf_x} + \mathbf{C}_{v_xv_x}\odot(\vec{E}_{f_x}\otimes\vec{E}_{f_x}) + (\vec{E}_{v_x}\otimes\vec{E}_{v_x})\odot\mathbf{C}_{f_xf_x} \\
+&\,\mathbf{C}_{v_yv_y}\odot\mathbf{C}_{f_yf_y} + \mathbf{C}_{v_yv_y}\odot(\vec{E}_{f_y}\otimes\vec{E}_{f_y}) + (\vec{E}_{v_y}\otimes\vec{E}_{v_y})\odot\mathbf{C}_{f_yf_y} \\
+&\,\mathbf{C}_{v_xv_y}\odot\mathbf{C}_{f_xf_y} + \mathbf{C}_{v_xv_y}\odot(\vec{E}_{f_x}\otimes\vec{E}_{f_y}) + (\vec{E}_{v_x}\otimes\vec{E}_{v_y})\odot\mathbf{C}_{f_xf_y} \\
+&\,\mathbf{C}_{v_yv_x}\odot\mathbf{C}_{f_yf_x} + \mathbf{C}_{v_yv_x}\odot(\vec{E}_{f_y}\otimes\vec{E}_{f_x}) + (\vec{E}_{v_y}\otimes\vec{E}_{v_x})\odot\mathbf{C}_{f_yf_x}
\end{split}
\end{equation}
with $ \otimes $ denoting the outer product between vectors. For derivations of Eqs.~\eqref{eq: advection_expect_discrete} and \eqref{eq: advection_cov_discrete}, see Appendix \ref{Appendix: advection_expect_cov}.

Note that the neighborhood around each prediction location $\vec{s}_p^*$ is not unique. The requirement of these neighborhoods is to fully cover the domain $ \Omega $ and their only purpose is to define piecewise constant expectation and covariance functions which can be numerically integrated using the Riemann sums. Practical choices for these neighborhoods arise from plane tessellation methods, such as Voronoi diagrams, or closely related Delaunay triangulation \citep{Okabe00}. As we will specify in Section \ref{sec: implementation}, our prediction locations form a regular grid in which case these neighborhoods are approximately squares.

\section{SMARTCARB dataset}
The data we use in this study originates from a pre-existing SMARTCARB dataset generated during the SMARTCARB project \citep{smartcarb_report}. In this project, the simulations from central Europe were conducted using COSMO-GHG model \citep{COSMO} with a spatial resolution of $1\times 1\,\,\mathrm{km}^2$, and included the 15 largest power plants with underlying hourly emissions known. Using an orbit simulator, the simulated data with added background noise was transformed to correspond to observations from up to six hypothetical satellites. For emission computation, the most important variables are the column average of $\mathrm{CO}_2$ and the total vertical column of $\mathrm{NO}_2$. In addition to these trace gases, other relevant variables include COSMO-GHG wind fields, cloud mask, and surface pressure. The purpose of this dataset is to act as a uniform benchmark for various data-driven plume detection and quantification methods. The entirety of the SMARTCARB dataset is openly available through Zenodo \citep{Kuhlmann20b}. For further details of the SMARTCARB dataset \citep{Kuhlmann20a,Kuhlmann21}, we refer the reader to Kuhlmann et al. (2020a) and Kuhlmann et al. (2021).

\subsection{Concentration data}
\label{subsec: conc_data}
\begin{figure}
    \centering
    \includegraphics[width=0.8\linewidth]{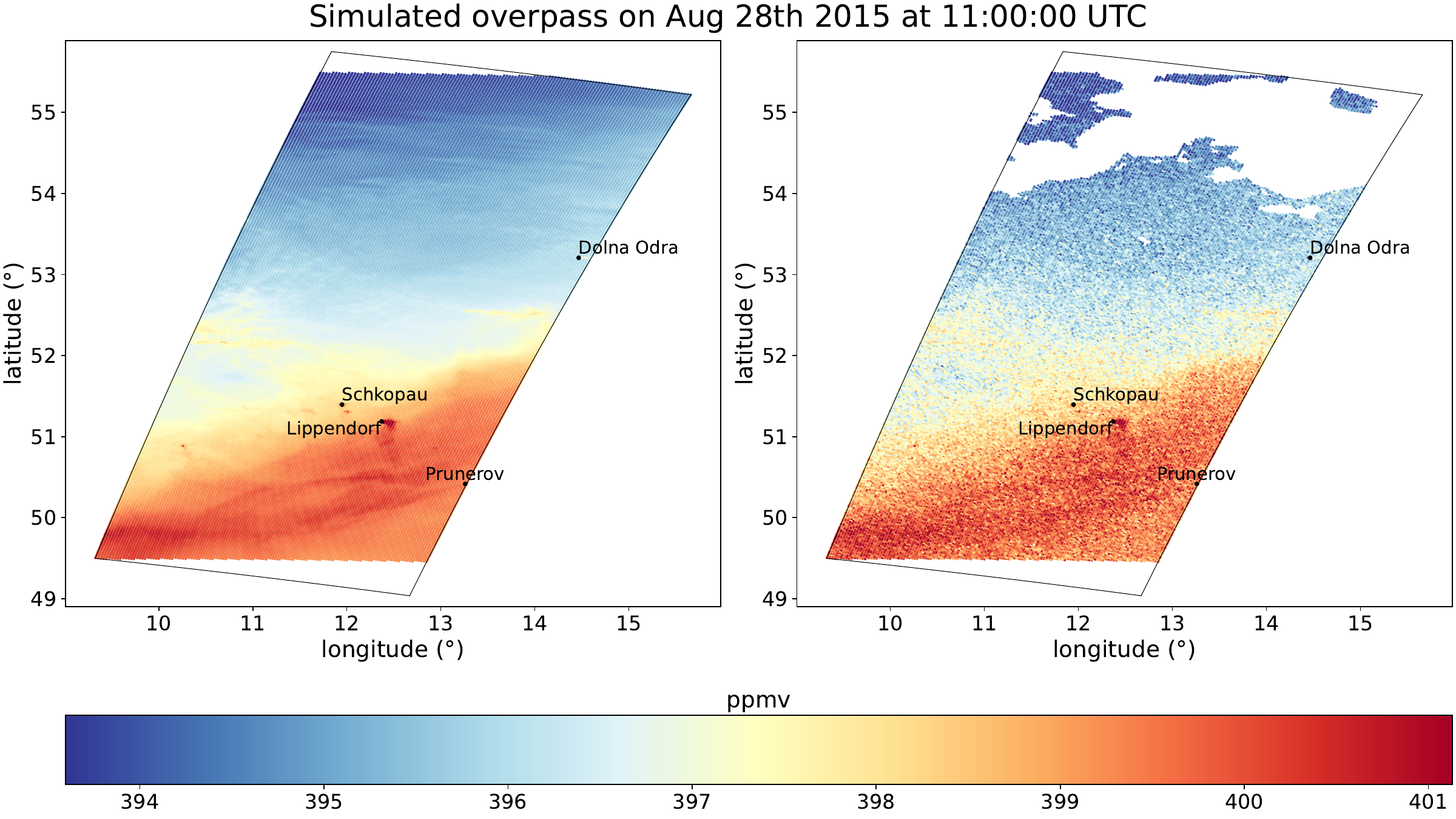}
    \caption{Example of a simulated singular overpass on 28th of August 2015 with sources inside the satellite footprint annotated. The left panel shows the ground truth with plumes present, and the right panel the ground truth with added medium level, or $0.7\,\,\mathrm{ppm}$, random noise. Missing pixels in right panel are observations where the uncertainty of $\text{XCO}_2$ is not available.}
    \label{fig: overpasses}
\end{figure}

In this study, concentration data refers to the $\text{CO}_2$ column average, or a ppm(v) portion of $\text{CO}_2$ in a total vertical column (TVC). Satellite observations of column average of $\mathrm{CO}_2$, denoted as $\mathrm{XCO}_2$, are recorded in longitude-latitude coordinates. An example overpass with noise-free and noisy $\mathrm{XCO}_2$ observations is shown in Fig. \ref{fig: overpasses}. Near large sources, such as Lippendorf Power Station, elevated values of $\mathrm{XCO}_2$ can be clearly seen.
The dimensionless $\mathrm{XCO}_2$ observations can be converted to the total vertical column ($\text{kg }\text{m}^{2}$) using the formula
\begin{equation}
\label{eq: xco2_to_tvc}
\text{TVC}_{\text{kg}\text{m}^{-2}} = \frac{\text{XCO}_2}{10^6} \times \frac{p_{\text{surf}}}{g} \times \frac{M_{\text{CO}_2}}{M_{\text{air}}},
\end{equation}
where $p_{\text{surf}}$ is the surface pressure, $g$ is the gravitational acceleration, $M_{\text{CO}_2}$ is the molar mass of $\text{CO}_2$, and $M_{\text{air}}$ is the molar mass of dry air.

The concentration data includes all pixels regardless of cloudiness. In realistic scenarios, presence of clouds over a specific scene significantly reduce the number of valid observations. This is due to the fact that the cloud cover interferes with the absorption spectrum of $\mathrm{CO}_2$ in near-infrared (NIR) and shortwave infrared (SWIR) wavelengths, thus requiring advanced cloud screening algorithms \citep{Crisp17}. For high-quality $\mathrm{XCO}_2$ observations, a cloud fraction of less than $1\,\%$ is required \citep{Kuhlmann19}, which corresponds to practically cloud-free conditions. However, for benchmarking, we use all the available data regardless of the cloud fraction.

\subsection{Wind field data}
\label{subsec: wind_data}

\begin{figure}
    \centering
    \includegraphics[width=0.8\linewidth]{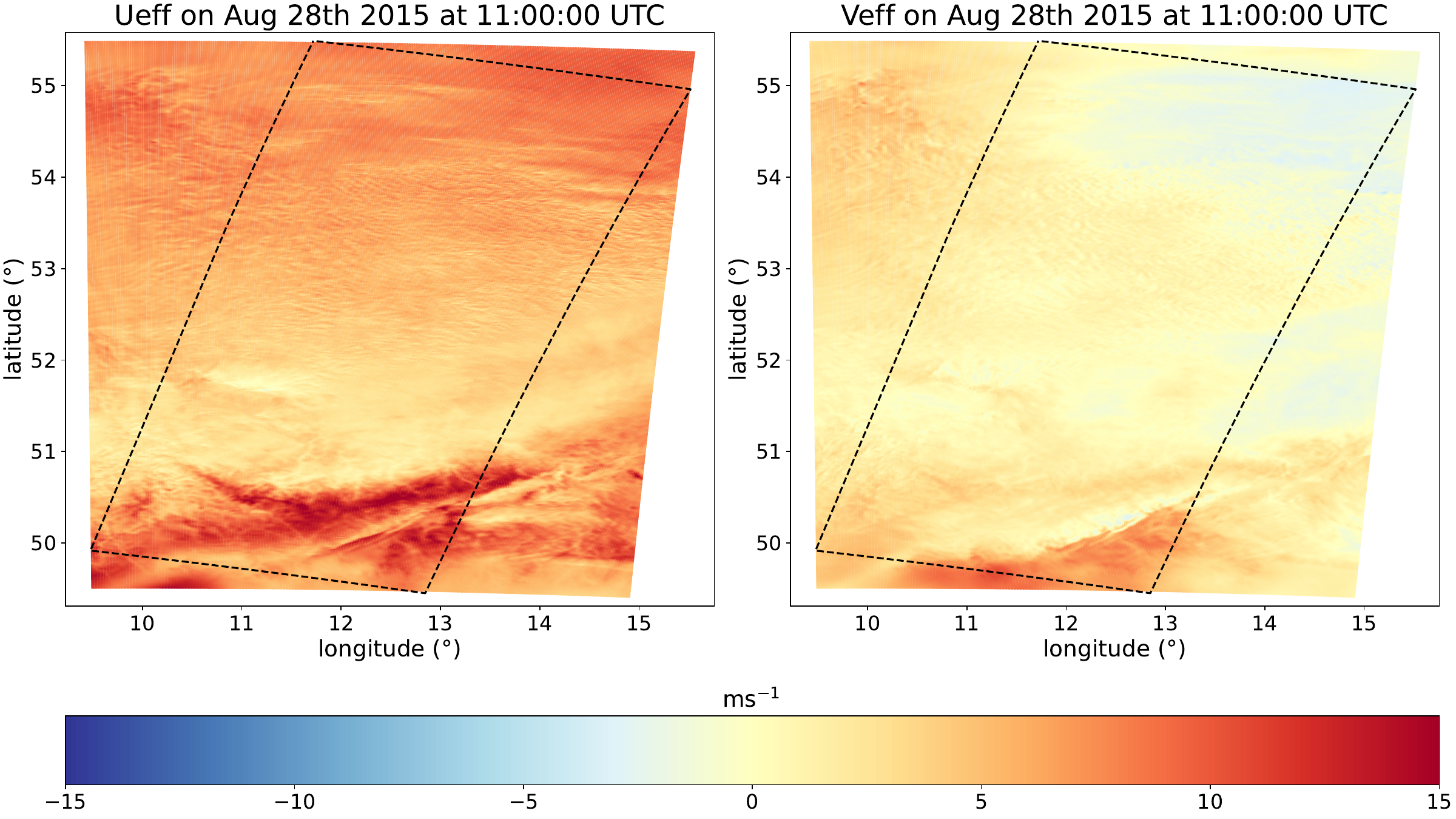}
    \caption{Eastward (left) and northward (right) components of the effective wind field on 28th of August 2015. The same simulated overpass introduced in Section \ref{subsec: conc_data} is shown with a dashed black line. The full wind field extends beyond the overpass shown, but in this image the coordinates far away from the overpass have been removed.}
    \label{fig: wind_components}
\end{figure}

The wind data we use in this study are the wind fields used by the COSMO-GHG model during synthetic data creation. While these wind fields are available on multiple pressure levels, transportation of an individual plume is affected by different wind layers, depending on the time and location. This wind is often referred to as the effective wind \citep{Hakkarainen2025}, and it takes into account the verticality of the plume. The eastward and northward components of this effective wind based on the COSMO-GHG winds are precomputed and included in the SMARTCARB dataset. An example of the effective wind field components is shown in Fig. \ref{fig: wind_components}.

The effective wind can depend on many variables, such as topography, temperature inversion layers, and atmospheric stability conditions. In addition, it can even depend on which method is used for estimating emissions \citep{Varon2018}. The effective wind included in the SMARTCARB is retrieved as a weighted average of wind fields at different pressure levels. We find that this effective wind does not always match the direction of the synthetic plumes. Due to this, we conduct pre-processing and adjust the local wind near each source based on the apparent direction of the plume from the source.

Finally, it is worth noting that the wind fields are based on physical models that create continuous and smooth winds on a global scale. Because of this, small-scale uncertainties due to factors such as turbulence or topography may not be captured by these models. A Gaussian process using a squared exponential kernel and optimized based on this smooth wind data produces extremely smooth random wind fields, resulting in unrealistically small standard deviation of the wind components at any prediction location. Since modeling errors and small-scale variations are not included in the wind data, we account for these additional uncertainty sources by adding an identity matrix to the variance-covariance matrices $ \mathbf{C}_{v_xv_x} $ and $ \mathbf{C}_{v_yv_y} $ of the predicted wind components given in Eq.~\eqref{eq: wind_covariance}. This corresponds to $ 1.0\,\,\text{m}^2\text{ s}^{-2} $ of additional variance for both wind components. The added uncertainty affects the emission uncertainty, especially with low wind speeds when mass transport is limited.

\subsection{Preprocessing}
\label{subsec: preprocessing}

Typically an emission estimation utilizing satellite-based remote-sensing data starts with a source detection \citep{Kuhlmann19}. Since SMARTCARB dataset already includes the source locations, we can simply clip both the total column concentration data and the wind field data near the source of interest to get the local overpass data and the local wind field. 
For the concentration GP construction, we use $\text{XCO}_2$ data from a synthetic satellite overpass by taking a $9\times 9$ pixels sized region around the source, translating to roughly $17.5\,\,\text{km}\times 17.5\,\,\text{km}$ area around the source. For the stream function GP construction, we use effective wind components from the SMARTCARB winds by taking about $15\times 15$ pixels around the source, translating also to roughly $17.5\,\,\text{km}\times 17.5\,\,\text{km}$ area around the source.

\begin{figure}
    \centering
    \includegraphics[width=0.9\linewidth]{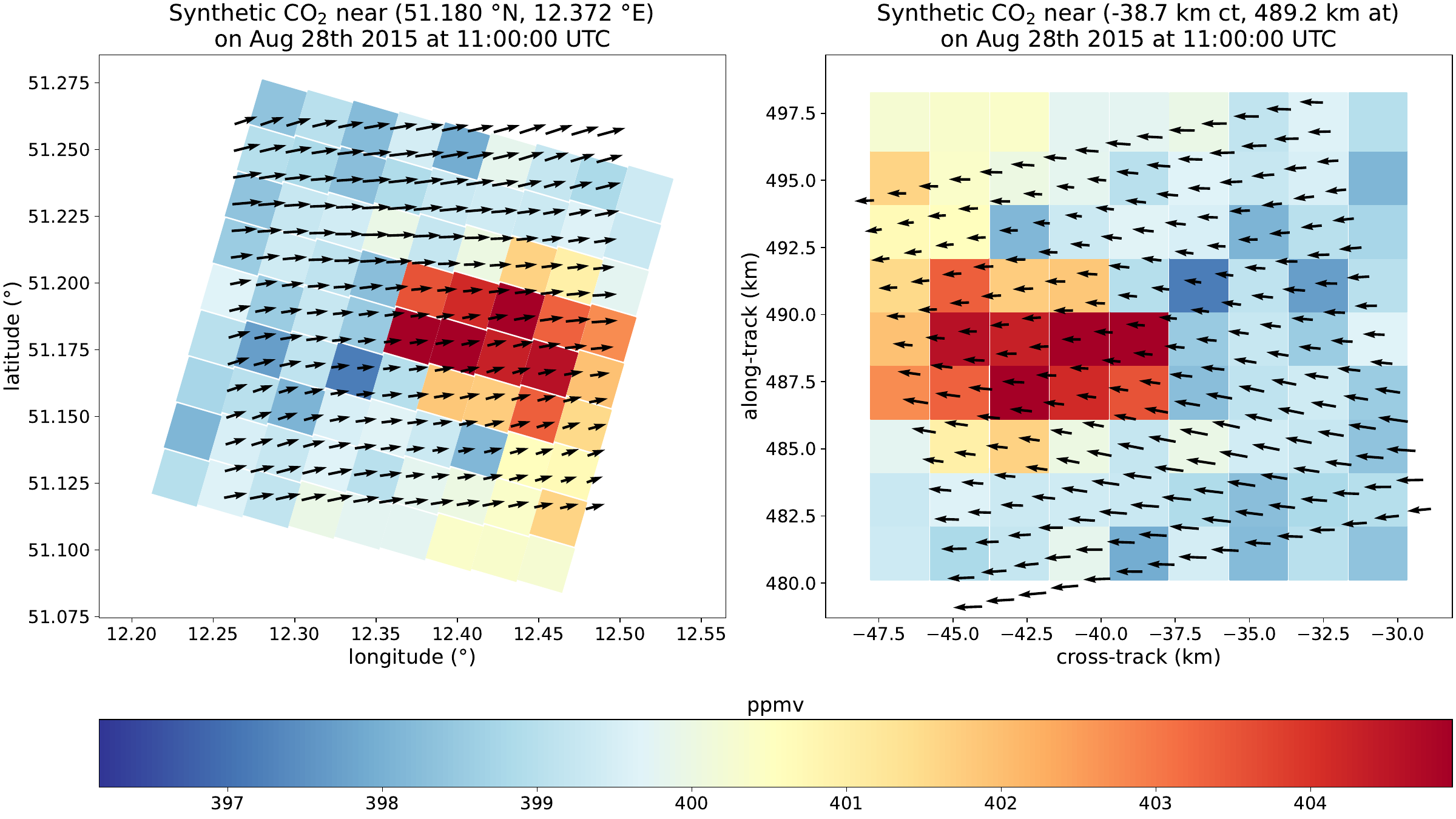}
    \caption{Column averages of $\mathrm{CO}_2$ near Lippendorf Power Station on August 28th 2015. The left panel shows the $\mathrm{XCO}_2$ observations in the original longitude-latitude coordinates with the northward and eastward wind components. The right panel shows the same $\mathrm{XCO}_2$ observations in satellite's cross-track and along-track coordinates together with the cross- and along-track wind components. The wind components in the right panel are adjusted to better match the apparent plume direction.}
    \label{fig: local_overpass}
\end{figure}

The satellite and the wind data are given in geographic longitude-latitude coordinates. We convert this geographic coordinate system to a Cartesian cross-track and along-track coordinate system using Python's \textit{cartopy}-library \citep{Cartopy} so that the computation of the required partial derivatives becomes easier. Note that under this transformation, the original wind vectors where the components components northward and eastward have to be rotated such that the components correspond $x$ and $y$ directions of the Cartesian system. Moreover, as mentioned in Section \ref{subsec: wind_data}, we adjust the rotation of the wind vectors such that they match the apparent plume direction determined by our Gaussian cone method. Details of this method are specified in Appendix \ref{Appendix: Gaussian_cone}. An example of the transformation from the geographic system to the Cartesian system is shown in Fig. \ref{fig: local_overpass}.

\section{Implementation in practice}
\label{sec: implementation}

\begin{figure}
    \centering
    \includegraphics[width=0.6\linewidth]{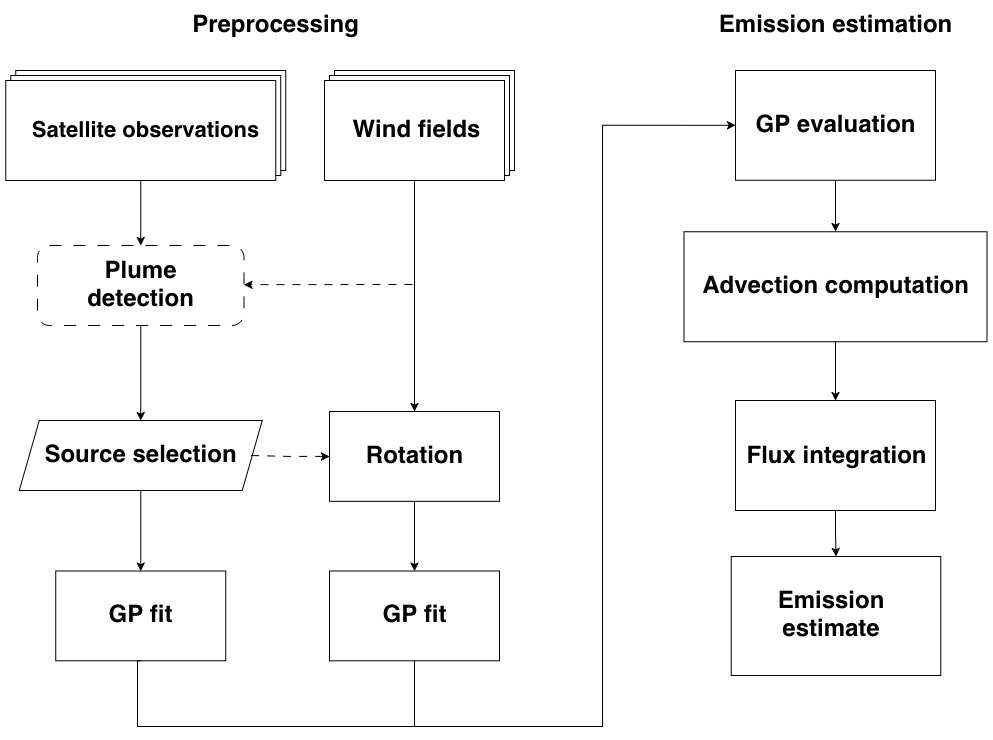}
    \caption{A flowchart illustrating typical steps for computing emissions from satellite-retrieved gas concentrations. Wind fields are generally obtained from external auxiliary datasets. In this simplified implementation, an explicit plume detection step is omitted since the source locations are known. For each source, the wind is aligned with the apparent plume direction constructing the GP. For the concentration, the orientation of the plume is incorporated within the concentration GP kernel. Combining the optimized concentration and wind GPs results in the advection field, and integrating it yields the emission estimate.}
    \label{fig: flow_chart}
\end{figure}

In this Section, we go through the steps for implementing our GP-aided divergence-based emission estimation utilizing $\mathrm{XCO}_2$ total column observations wind field data. A general flow chart of a practical implementation for the pipeline from satellite observations and wind fields to an emission estimation is described in Fig \ref{fig: flow_chart}. As mentioned earlier, the plume detection is not required for the synthetic data. 

As discussed in Section \ref{sec: GP_stuff}, concentration and wind field GPs are constructed independently. In both cases, we optimize the kernel function hyperparameters as well as the background parameters by finding the maximizer estimate of their respective posterior distributions. In practice, this is done by minimizing the negative log-posterior. For the numerical optimization, we use the limited memory Broyden-Fletcher-Goldfarb-Shanno algorithm with bounds (L-BFGS-B) implemented in \textit{SciPy}-library \citep{Virtanen20}. The optimization is supported by the analytical gradient for the negative log-posteriors associated with the concentration and wind GPs. Explicit computations of the analytical gradient and further details about the optimization of these GPs are described in Appendix \ref{Appendix: analytical_derivatives}.

\begin{figure}
    \centering
    \includegraphics[width=0.9\linewidth]{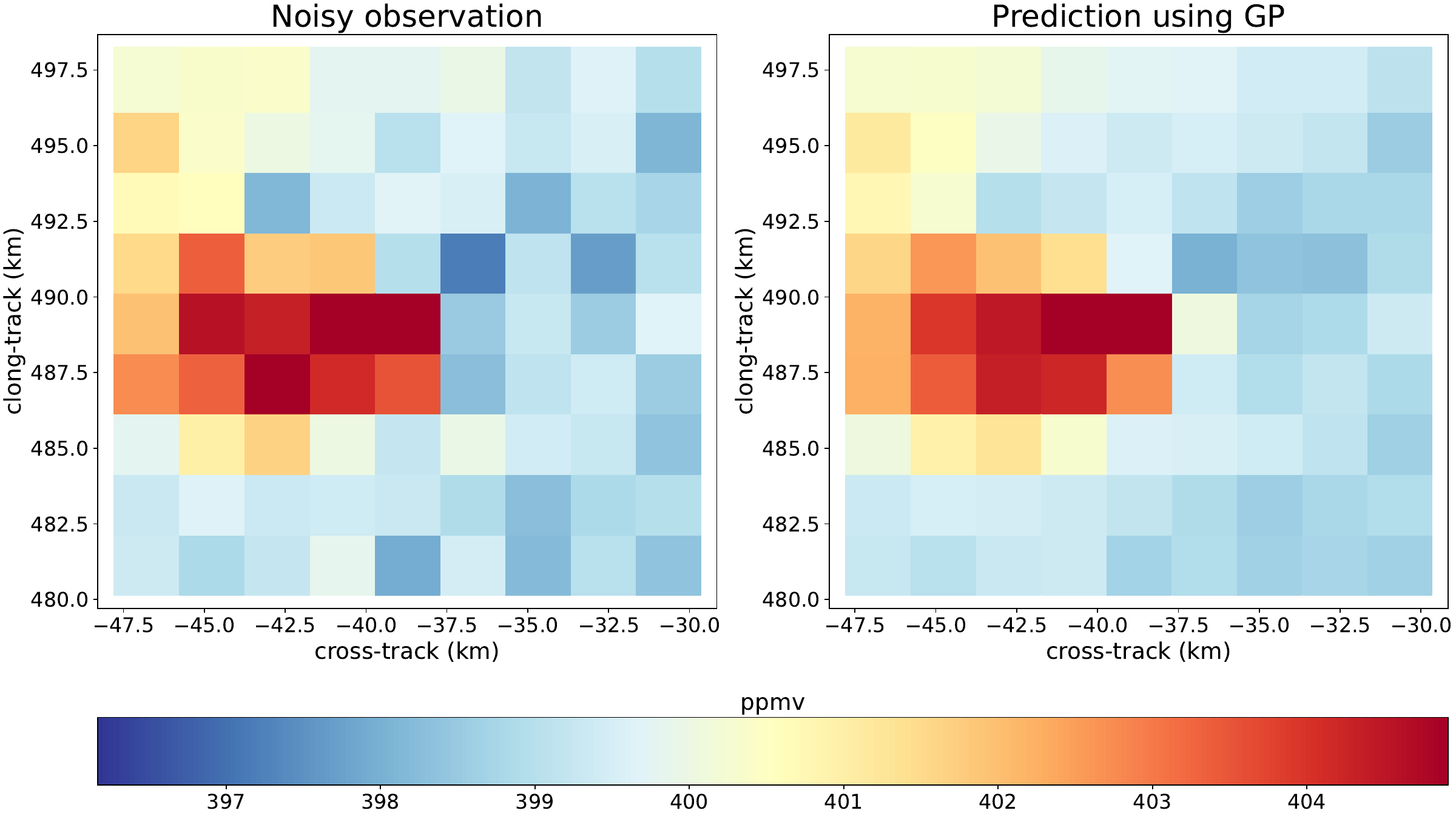}
    \caption{Predicted $\mathrm{XCO}_2$ values using the  optimized concentration GP for a synthetic plume over Lippendorf Power Station on 28th of August 2015. The left panel shows the synthetic observation with background noise include and the right panel shows the expected values of the predicted random field evaluated the observation coordinates. The RMSE difference between the observation and the expected value of the prediction is about $0.508\,\,\mathrm{ppm}$.}
    \label{fig: GPfit_test}
\end{figure}

\begin{figure}
    \centering
    \includegraphics[width=0.6\linewidth]{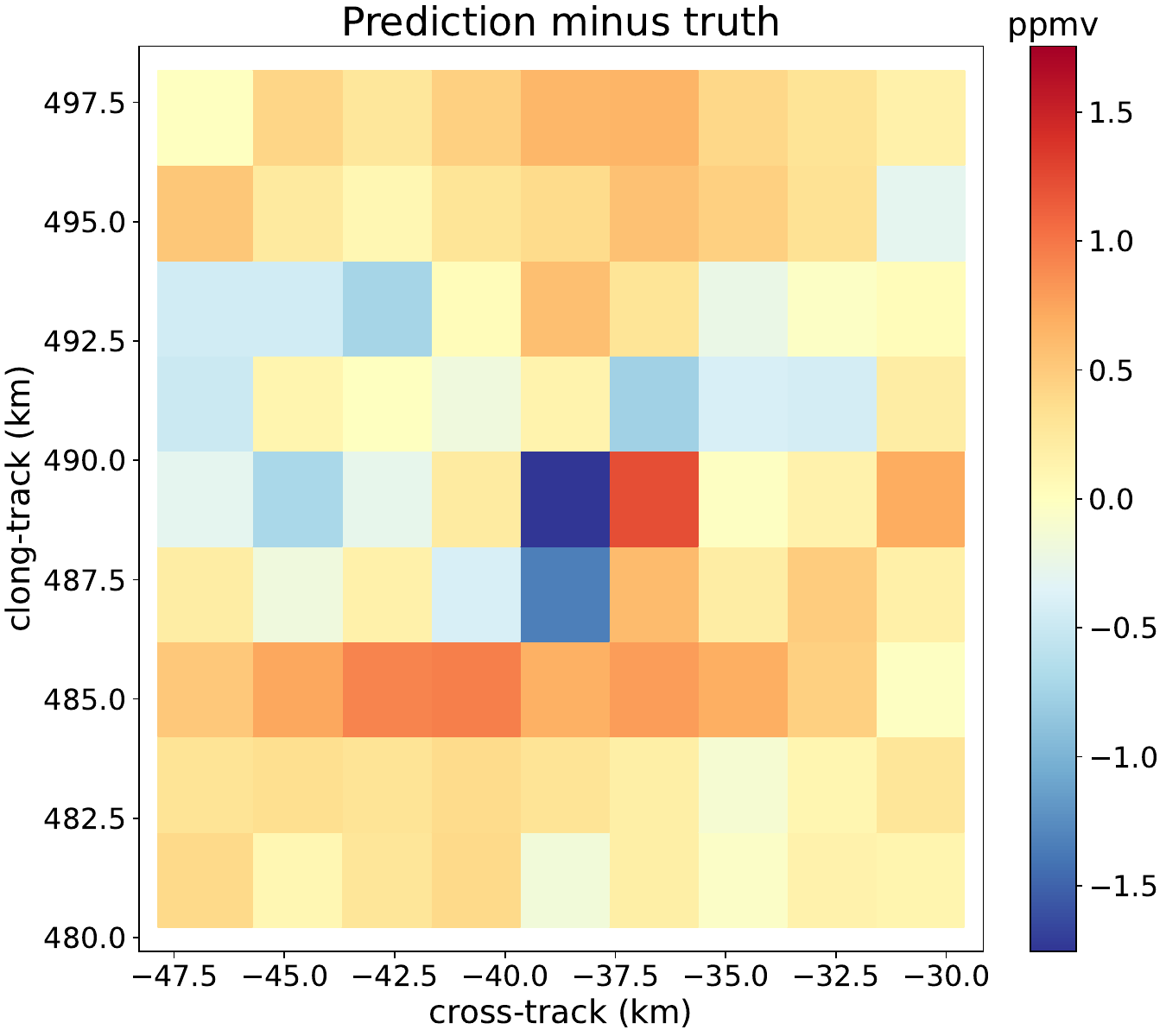}
    \caption{Difference between the ground truth $\mathrm{XCO}_2$ without the background noise and the expectation of the predicted concentration field using the optimized for a synthetic plume over Lippendorf Power Station on 28th of August 2015. The square-root of the mean square sum of residuals between the prediction and the ground truth is about $0.516\,\,\mathrm{ppm}$ In this case, the GP model underestimates the peak of the plume but otherwise manages to capture rest of the plume fairly well.}
    \label{fig: GPfit_difference}
\end{figure}

As explained in Section \ref{subsec: conc_GP}, the Mat\'ern-5/2 kernel combined with anisotropic metric includes four hyperparameters. Out of these parameters, the rotation parameters $\alpha$ and the constant background $\mu$ are not included in the maximization of the parameter posterior. In our setting, the optimal rotation parameter $\hat{\alpha}$ is taken directly from the apparent plume direction based on our Gaussian cone method. The optimal background parameter $\hat{\mu}$ is set as the median of the data surrounding the source, which is common practice for background estimation \citep{Kuhlmann21,Hakkarainen2022,Hakkarainen2025}. Using the prior distributions in Table \ref{table: conc_priors}, we obtain the MAP estimate $\hat{\sigma}_f,\hat{l}_x,\hat{l}_y,\hat{\sigma}_\varepsilon$ of the parameter posterior by minimizing the negative log-posterior as shown Eq.~\eqref{eq: concentration_minimizer}. With these optimized parameters, we can predict random fields based on the observed concentration data. An example of predicting the concentration field using the optimized GP is shown in Fig. \ref{fig: GPfit_test}. Due to inherent smoothing effect of the GP model, the highest peak of the plume is not fully captured, as can be seen in Fig. \ref{fig: GPfit_difference} showing the difference between the expectation of the predicted concentration field and the ground truth plume without added background noise.


\begin{table}
\centering
\begin{tabular}{|c|}
\hline
Concentration GP prior distributions \\
\hline
$\sigma_f \sim \mathrm{LogNormal}(0.1,0.7^2)$ \\
$l_x\sim \mathrm{LogNormal}(0.8,0.5^2)$ \\
$l_y\sim \mathrm{LogNormal}(0.4,0.3^2)$ \\
$\sigma_\varepsilon\sim\mathrm{Uniform}(0.1,1.5)$ \\
\hline
\end{tabular}
\vspace{0.4cm}
\caption{Prior distributions of the parameters associated with the concentration field GP. For the hyperparameters of the kernel, we use log-normal priors while the background standard deviation has a uniform prior ensuring bounds. The rotation parameter $\alpha$ and the constant background mean $\mu$ are not included in the optimization and thus have no prior distributions.}
\label{table: conc_priors}
\end{table}

\begin{table}
\centering
\begin{tabular}{|c|}
\hline
Stream field GP prior distributions \\
\hline
$ \sigma_\psi \sim \mathrm{LogNormal}(0.4, 0.8^2) $ \\
$ l_\psi \sim \mathrm{LogNormal}(1.2, 0.6^2) $ \\
$ \mu_{v_x} \sim \mathrm{Uniform}(-\infty,\infty) $ \\
$ \mu_{v_y} \sim \mathrm{Uniform}(-\infty,\infty) $ \\
$ \sigma_{\varepsilon_x} \sim \mathrm{Uniform}(0.01,1.3) $ \\
$ \sigma_{\varepsilon_y} \sim \mathrm{Uniform}(0.01,1.3) $ \\
\hline
\end{tabular}
\vspace{0.4cm}
\caption{Prior distributions of the parameters associated with the stream function GP. The hyperparameters of the kernel have log-normal priors while the parameters related to the background have uniform priors ensuring reasonable bounds.}
\label{table: wind_priors}
\end{table}

\begin{figure}
    \centering
    \includegraphics[width=0.6\linewidth]{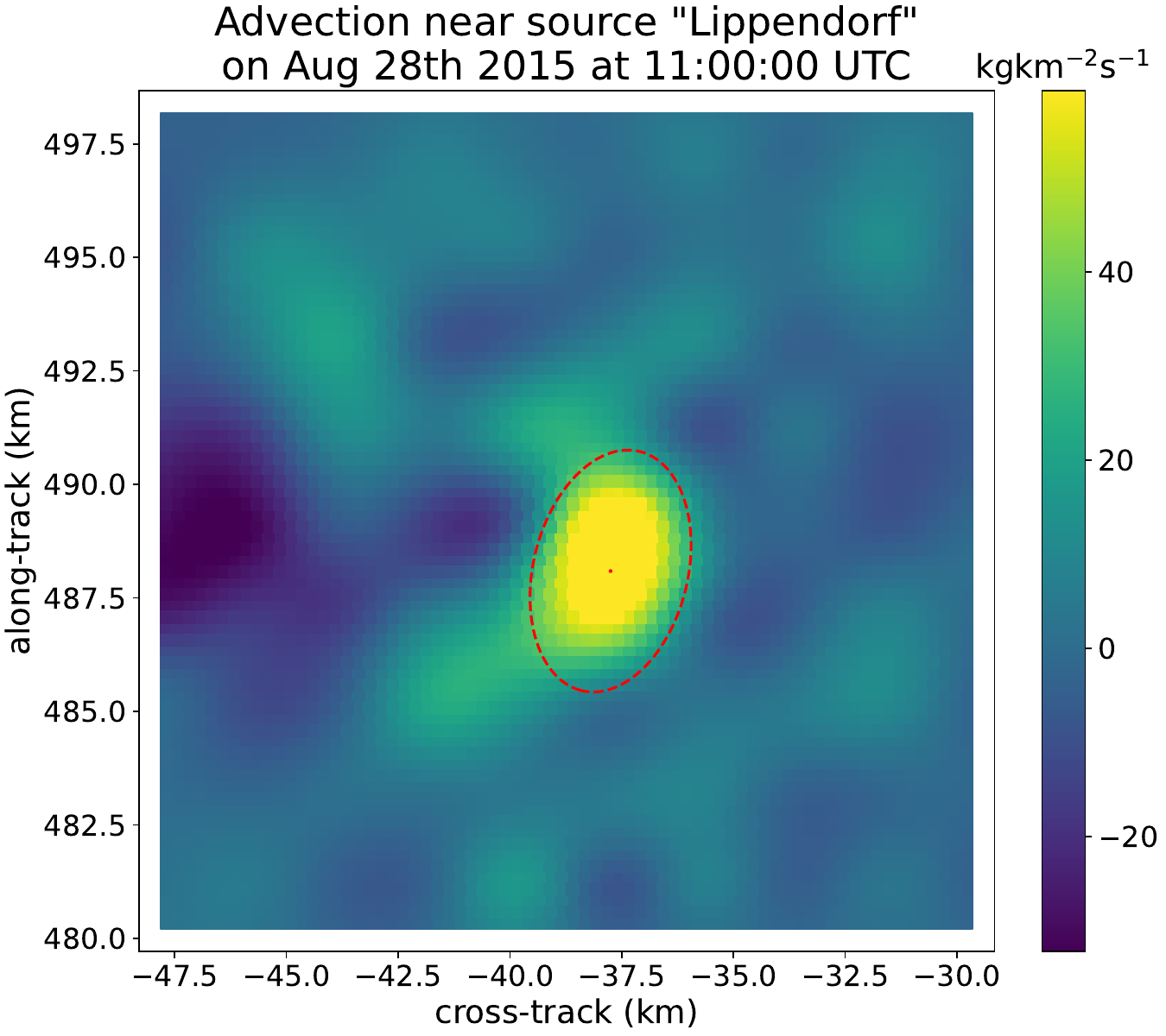}
    \caption{Expected advection field near Lippendorf Power Station on 28th of August 2015 in a fine grid. The advection near the source shows clearly elevated values. The elliptical domain in red is optimized such that it captures all the positive advection as well as possible while leaving out regions of negative advection. In this case, a discrete integral of the predicted advection yields the mean and the standard deviation of the $\mathrm{CO}_2$ emission as $22.10 \pm 7.38\,\,\mathrm{Mt \, yr^{-1}}$ while the true emission is about $17.26\,\,\mathrm{Mt\, yr^{-1}}$.}
    \label{fig: advection_map}
\end{figure}

For the stream field GP used for predicting the wind components, we perform a similar procedure as for the concentration field. We set the prior distributions according to Table \ref{table: wind_priors} and obtain the MAP estimate $\hat{\sigma}_\psi,\hat{l}_\psi,\hat{\mu}_{v_x},\hat{\mu}_{v_y},\hat{\sigma}_{\varepsilon_x},\hat{\sigma}_{\varepsilon_y}$ of the parameter posterior by minimizing the negative log-posterior as shown in Eq.~\eqref{eq: wind_minimizer}. Combining this stream field GP with the concentration GP allows us the predict the wind components and the concentration gradient required for the advection at any finite set of locations. An example of a predicting the advection field is shown in Fig.~\ref{fig: advection_map}. The advection grid is predicted in a regular $72 \times 72$ grid created by dividing each pixel in the original $9\times 9$ observation grid into eight equal-sized smaller pixels. The expectation vector and the covariance matrix of the advection field prediction are used to compute the expectation and the variance of the emission inside a suitable domain using a numerical integration, as described in Section \ref{subsec: emission_estimate}. The suitable integration domain is not mathematically well-defined, but in our setting, it is an ellipse for which the centroids as well as the minor and major axes are optimized such that the domain captures most of the positive advection while leaving out regions of negative advection.

\section{Results}
\label{sec: results}
\begin{figure}
    \centering
    \includegraphics[width=0.6\linewidth]{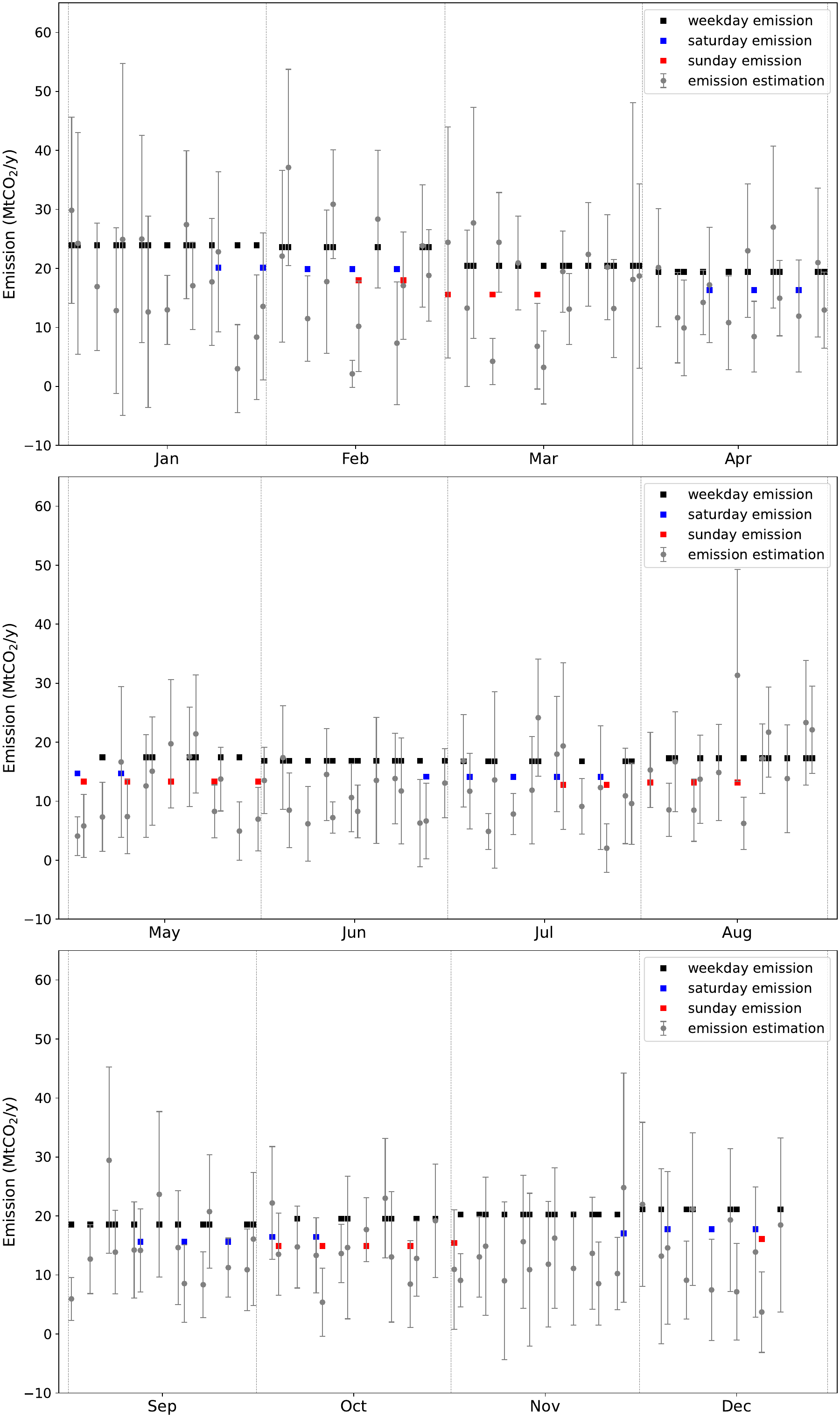}
    \caption{Time series of all successful Lippendorf Power Station emission estimations. The gray dots and uncertainty bars denote the expected values and $1\sigma$ confidence region of the estimated emissions. Black, blue and red squares denote true emissions for weekdays, Saturdays and Sundays, correspondingly.  Overall, the $1\sigma$-uncertainty interval around the estimation expectations contains more than $50\,\%$ true values while the $2\sigma$-uncertainty contains over $90\,\%$ of the true values.}
    \label{fig: timeseries}
\end{figure}

In this section, we present results for synthetic $\text{XCO}_2$ observations using the SMARTCARB dataset. In Section \ref{sec: implementation}, we showed an example of predicting a concentration plume and a corresponding advection field from a single overpass. As a case study, we used an overpass on 28th of Aug 2015 over Lippendorf Power Station which is the third largest source in the SMARTCARB dataset. Continuing with this specific source, we estimated emissions and uncertainties for the entire year 2015 using SMARTCARB data from three of the six hypothetical satellite orbits. The expected values of the emission estimates, one standard deviation error bars and true values are shown in Fig.~\ref{fig: timeseries}. Over $50\,\%$ of the true values fall within the one standard deviation confidence interval around the estimation expectation.

For overall performance analysis, we run the emission estimations using the three satellite orbits for all the 15 sources over the entire year 2015. For each estimation, the domain optimization takes the most amount of time, generally taking about a half of the total time the single estimation takes. The second most time consuming process is including the cross-track and along-track satellite coordinates for the wind field data, taking roughly a quarter of the total time the single estimation takes. Each individual source estimation takes on average $60\pm30 \, \text{s}$ while the total runtime of all emission estimations is around 30 hours with the current implementation.

Before we start analysis the successful emission estimations, we first find out how many of the potential emission estimation attempts fail. The most common reason for a failed emission estimation is simply the lack of data near a specific source. The estimate is also considered failed if the expectation of the estimate is unphysical, meaning negative in our case. Table \ref{table: rejections} shows all potential overpasses and the number of those overpasses for which the emission estimation either failed or was rejected. The sources are sorted from the largest to the smallest according to average true emissions. It is worth reminding in realistic scenarios, there would be more failures due to the cloud cover.

\begin{table}
    \centering
    \begin{tabular}{|c|c|c|c|c|}
        \hline
        \textbf{source name} & \textbf{avg emission ($\text{Mt yr}^{-1}$)} & \textbf{\# of overpasses} & \textbf{\# with no data} & \textbf{\# unphysical} \\\hline 
        \begin{filecontents*}{rejections_reported.csv}
source,avg emission,no. of overpasses,no. with no data,no. of unphysical
Janschwalde,40.28,193,30,0
Boxberg,23.03,192,30,0
Lippendorf,18.44,193,30,0
Prunerov,13.24,193,30,0
Pocerady,10.80,193,30,0
Turow,10.54,192,30,1
Schwarze Pumpe,9.93,193,30,1
Dolna Odra,9.24,225,30,1
Opole,8.71,193,30,0
Patnow,7.04,193,30,0
Schkopau,6.86,194,30,0
Melnik,6.08,192,30,0
Heyden,6.04,225,30,0
Staudinger,5.72,193,30,1
Chvaletice,3.61,192,30,2
\end{filecontents*}
\csvreader[column count=5,
        head to column names,table head=\hline,
        late after line=\\\hline]{rejections_reported.csv}
        {source=\first, avg emission=\second, no. of overpasses=\third, no. with no data=\fourth, no. of unphysical=\fifth}{\first & \second & \third & \fourth & \fifth}
    \end{tabular}
    \vspace{0.4cm}
    \caption{For each source, the first column shows the average true emission of the source over the entire year 2015, the second column is the number of potential overpasses for which the emission estimation can be attempted, the third column shows the number of cases where there is too little or no data available near the source and the final column is the number of cases where the expected value of the emission estimate is negative.}
    \label{table: rejections}
\end{table}

For the successful estimates, we first study the ratio of the uncertainty with the expectation as well as the confidence intervals. Table \ref{table: error_analysis} shows the percentual amount of the successful emission estimates for which the true value of the emission falls within one and two standard deviation confidence interval around the estimation mean. If the distribution of each emission were exactly standard Gaussian distributions, the $1\sigma$ and $2\sigma$ confidence regions would be $68.27\,\%$ and $95.45\,\%$. Considering this, our quantified errors seem to produce good confidence intervals. Moreover, smaller sources have relatively larger errors which is also expected. Fairly high relative errors for the source ``Prunerov`` are most likely due to the fact that it often lies at the edge of one of the chosen satellite orbits. This implies that there is less data available for optimizing the concentration GP and more uncertainty in the predicted concentration.
\begin{table}
    \centering
    \begin{tabular}{|c|c|c|c|c|c|}
        \hline
        \textbf{source name} & \textbf{avg emissions} ($\text{Mt yr}^{-1}$) & \textbf{\# of estimations} & \textbf{avg unc ratio (\%)} & \textbf{Within $\vec{1\sigma}$ (\%)} & \textbf{Within $\vec{2\sigma}$ (\%)}  \\\hline 
        \begin{filecontents*}{uncertainty_analysis_reported.csv}
source,avg emission,no. of estimations,avg unc ratio,Within 1σ,Within 2σ
Janschwalde,40.28,163,46.8,85.3,98.2
Boxberg,23.03,162,61.6,77.2,96.3
Lippendorf,18.44,163,70.7,66.9,92.6
Prunerov,13.24,163,129.9,69.9,94.5
Pocerady,10.80,163,78.1,68.7,92.6
Turow,10.54,161,92.3,71.4,93.8
Schwarze Pumpe,9.93,162,133.6,68.5,95.1
Dolna Odra,9.24,194,116.9,67.5,90.2
Opole,8.71,163,107.5,65.6,89.0
Patnow,7.04,163,112.7,76.1,93.9
Schkopau,6.86,164,119.1,78.0,93.9
Melnik,6.08,162,114.0,72.2,90.1
Heyden,6.04,195,141.8,83.6,98.5
Staudinger,5.72,162,121.4,81.5,98.8
Chvaletice,3.61,160,176.5,78.8,96.9
\end{filecontents*}
\csvreader[column count=6,
        head to column names,table head=\hline,
        late after line=\\\hline]{uncertainty_analysis_reported.csv}
        {source=\first, avg emission=\second, no. of estimations=\third, avg unc ratio=\fourth, Within 1σ=\fifth, Within 2σ=\sixth}{\first & \second & \third & \fourth & \fifth & \sixth}
    \end{tabular}
    \vspace{0.4cm}
    \caption{A table showing the number of successful estimates, average ratio between the standard deviation and the expectation of the emission estimations as well as percentages of how many of the true emissions lie within one and two standard deviation confidence intervals of the estimated emission expectation. Assuming a normal distribution, $1\sigma$-confidence interval around the predicted expectation should contain about $68.27\,\%$ of the true values while $2\sigma$-confidence interval should contain about $95.45\,\%$ of the true values.}
    \label{table: error_analysis}
\end{table}

\begin{figure}
    \centering
    \includegraphics[width=\linewidth]{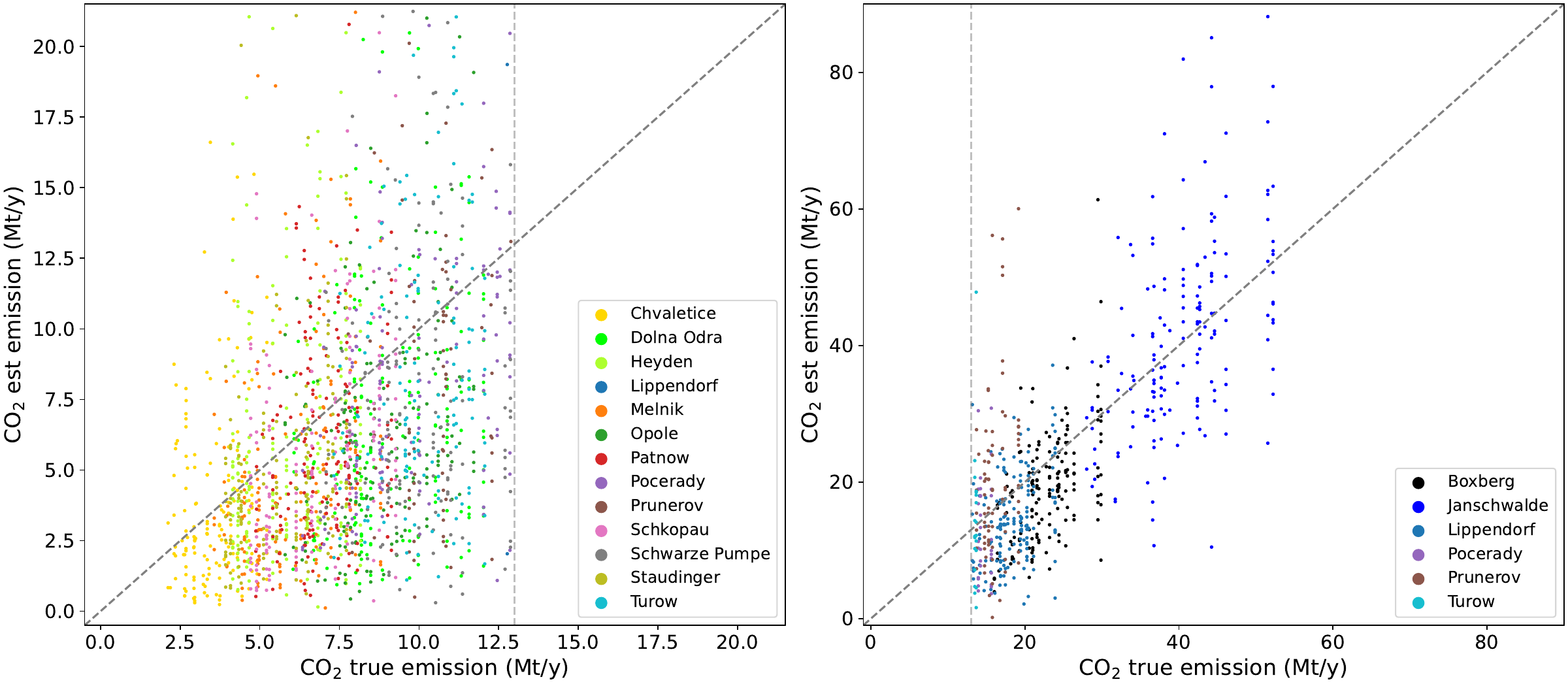}
    \caption{Model performance for the SMARTCARB data across the 15 point sources included in this study. The left panel shows estimations for sources which the true emission is less than or equal to $13.0\,\,\text{Mt yr}^{-1}$ and the right panel shows estimations for sources larger than $13.0\,\,\text{Mt yr}^{-1}$. Emission with negative expectation are not included. The relevant metrics are $R^2\approx0.490$, $\rho=0.816$, $\mathrm{RMSE}\approx6.675\,\,\text{Mt yr}^{-1}$, $\mathrm{RWMSE}\approx4.646\,\,\text{Mt yr}^{-1}$ and $\mathrm{Bias}\approx-1.019\,\,\text{Mt yr}^{-1}$. The weights of the weighted mean square error are the reciprocals of the estimation variances such that the sum of the weights is normalized to one.}
    \label{fig: div_method_summary}
\end{figure}

As a final performance study, we compute the coefficient of determination ($R^2$), the Pearson correlation ($\rho$), the square root of the mean square error (RMSE), the square root of the weighted mean square error (RWMSE) and the bias. The expectations of the emission estimates against the true emission values are shown in Fig.~\ref{fig: div_method_summary} with the relevant metrics reported in the caption. As can be seen, our model tends to underestimate the emission rates since more points are below the $1:1$ line than above it. This is also reflected by the negative bias of $-1.019\,\,\text{Mt yr}^{-1}$. It is worth noting that there some large overestimations in an absolute sense which balance out the negative bias. The RMSE between the ground truth emissions and estimated expectations is around $6.851\,\,\text{Mt yr}^{-1}$, suggesting that our model can have difficulties estimating smaller sources. However, the RWMSE value being $4.646\,\,\text{Mt yr}^{-1}$ suggests that even for weak sources the estimation uncertainties succeed at taking into account the discrepancies between the true values and the estimated expected emissions. This is supported by Table \ref{table: error_analysis} which shows that majority of the true values are within $95.45\,\%$ confidence interval if we assume a Gaussian distribution. It is also evident that weaker sources tend to have larger relative errors. This behavior is expected as the background noise is relatively large for a weak source. The coefficient of determination $R^2\approx 0.490$ suggests that our model performs well and is on par with other methods implemented in the \textit{ddeq}-Python library \citep{Santaren25}.

\conclusions[Discussion and future work]  
\label{sec: discussion_and_future}
In this study, we presented a divergence-based Gaussian process framework for quantifying emissions from point sources using satellite observations of atmospheric $\text{CO}_2$ column concentrations. Our framework provides a method for accurate analytical uncertainty quantification for the emission and enables computations of $\mathrm{CO}_2$ emission from individual satellite overpasses. First, we showed an example of predicting a $\text{CO}_2$ plume together with a related advection field and an emission estimate from a single overpass using our model for the Lippendorf Power Station. Subsequently, we estimated emissions across 15 sites, including mostly power plants, located in Central Europe using SMARTCARB data from three satellite orbits. We then analyzed the performance of our model across these 15 sites using different metrics, and studied how reasonably error bounds our uncertainty quantification provides.

As concluded in Section \ref{sec: results}, our model has negative bias. One possible reason is that the GP predictor fails to properly capture the peaks of a plume, which is evident in the visualization in Fig. \ref{fig: GPfit_difference}. This discrepancy can be reflected to the gradient of the concentration field, thus resulting in underestimated concentration gradients. Several avenues exist to improve the current model. One potential improvement is to model the background $\mu$ as a non-constant function, which could provide a more robust background estimation. For our framework, this mean function is required to be at least once differentiable. However, including a more complex mean function introduces additional variables into the optimization, possibly making it difficult given the limited amount of data near a source of interest.
Alternatively, it would be interesting to apply mixtures of Gaussian processes to separately model background and emission features for the concentration field for more flexible modeling regardless of their complex inference \citep{Tresp:2000, Nguyen:2014, Zhang:2019, Harkonen:2025}.
Additionally, our approach estimates the continuous emission field, which could be combined with time-domain filtering for continuous emission estimation \citep{Sarkka:2012}.

Another possible extension would be to incorporate co-registered $\mathrm{NO}_2$ observations \citep{Koene25} into the model. The $\mathrm{NO}_x$ emissions, including both $\mathrm{NO}$ and $\mathrm{NO}_2$, are co-emitted with $\mathrm{CO}_2$ \citep{Hakkarainen2021} and has substantially higher signal-to-noise ratio. The additional $\mathrm{NO}_2$ data could improve the optimization of the concentration GP but is also challenging due to its relatively short life-time in the atmosphere. As a final note, applying our framework for real-world satellite observations is an important step for future work.


\appendix
\section{Kernel selection}
\label{Appendix: kernel_selection}
In atmospheric sciences, Gaussian processes (GPs) have been successfully employed in a variety of applications, such as forward modeling of atmospheric radiative transfer \citep{Lamminpaa25}, predictive regression of synthetic WACCM4 ozone and OCO-2 V9 $\mathrm{XCO}_2$ data \citep{Susiluoto20}, and for estimating $\mathrm{NO}_2$ emissions from point sources using tropospheric column concentration data produced by the TROPOMI on board of Sentinel-5P satellite \citep{Harkonen23}. The kernel function is a crucial component of the GP predictor, as it encodes our prior assumptions about the smoothness, correlation structure, and variability of the underlying function we aim to learn. In this Appendix, we briefly go through some common choices for the kernel function, and why we have chosen specific types of kernels in our application.

A well-known family of generic kernel functions is called a Mat\'ern family \citep{Rasmussen05}. A kernel function of this family has a positive smoothness parameter $\nu$ which essentially dictates differentiability properties of the kernel function; it is differentiable equal number times as the floor of the real number $\nu$, or the largest integer less than or equal to $\nu$. For half-integers $\nu=1/2,3/2,5/2,\dots$ the Mat\'ern kernel function has a closed formula which is easy to evaluate and differentiate. For other positive numbers, the kernel contains expressions of special functions, such as the gamma function and the modified Bessel function of the second kind, which are both computationally and mathematically tedious to handle. 

In addition to the Mat\'ern family, another commonly used kernel is a squared exponential (SE) kernel which is a special of a Mat\'ern kernel when $\nu\to\infty$. The SE kernel infinitely differentiable \citep{Rasmussen05} and promotes smoothness; Gaussian random fields generated using this kernel function are also infinitely differentiable. Though this kernel has a simple form, it can be too rigid for predicting values for a data with prominent rate of changes present. That is to say, the SE kernel tends to smooth out abrupt increases in pollutant concentrations near the source too much \citep{Harkonen23,Lamminpaa25}.

In our framework, the kernel function of the GP associated with the concentration field must be at least twice differentiable in order for us to conduct an error analysis for the gradient of concentration field. Since we also want to avoid over-smoothing the resulting random fields, we choose a Mat\'ern kernel with $\nu=5/2$ which is the simplest twice-differentiable kernel of this family with mathematically easy closed formula. 

The standard Mat\'ern kernels are isotropic kernel functions which means that the covariance between two points is only dependent on the distance of them. However, in our setting, we allow our kernels to be anisotropic, implying that in addition to the distance, the covariance between two points is also dependent on their relative orientation. The anisotropic kernel function is achieved by combining the aforementioned Mat\'ern-5/2 kernel with an anisotropic metric function. In two-dimensions, using a length scale matrix
\begin{equation}
    L = \begin{bmatrix}
        l_x & 0 \\
        0 & l_y
    \end{bmatrix},\ \ l_x,l_y > 0,
\end{equation}
and a rotation matrix
\begin{equation*}
    R = 
    \begin{bmatrix}
        \cos \alpha & - \sin \alpha \\
        \sin \alpha & \cos \alpha 
    \end{bmatrix}, \ \ \alpha\in[-\pi,\pi\big),
\end{equation*}
the explicit expression for the anisotropic distance function $d_{\mathrm{ani}}\colon\mathbb{R}^2\times\mathbb{R}^2\to\mathbb{R}$ can be written as
\begin{equation}
    \label{eq: metric}
    \begin{aligned}
    d_{\text{ani}}((x,y),(x',y')) 
    &= \sqrt{\begin{bmatrix}x-x' \\ y-y'\end{bmatrix}^\intercal R^\intercal \left(L^\intercal L\right)^{-1}R
    \begin{bmatrix}
    x-x' \\ 
    y-y'
    \end{bmatrix}} \\
    &= \sqrt{\frac{((x-x')\cos\alpha-(y-y')\sin\alpha)^2}{l_x^2}
    + \frac{((x-x')\sin\alpha+(y-y')\cos\alpha)^2}{l_y^2}}.
    \end{aligned}
\end{equation}
where the latter expressions follows from expanding the matrix products. The function $d_\text{ani}$ produces a mathematically valid metric and a curve of equal distance in the Euclidean 2D-space forms a rotated ellipse instead of a circle. The value of the Mat\'ern-5/2 kernel function between two points $(x,y)$ and $(x',y')$ with respect to the distance function $d_\text{ani}$ can be computed as
\begin{equation}
    k_{5/2}((x,y),(x',y')) = \sigma^2 \left(1+\sqrt5 d_{\mathrm{ani}}((x,y),(x',y')) + \frac{5}{3} d_{\mathrm{ani}}((x,y),(x',y'))^2\right)
    e^{-\sqrt{5}d_{\mathrm{ani}}((x,y),(x',y'))}.
    \label{eq: appendix_kernel_function}
\end{equation}
This kernel itself has one hyperparameter $\sigma_f$ in the front determining the standard deviation of the GP model at any location. The metric function $d$ has three parameters: length scales $l_x,l_y$ and the rotation parameter $\alpha$. These three parameters determine how fast the covariance decreases when moving further from a fixed point to any direction.

In addition to the concentration field, we also construct an independent Gaussian process for the wind field. Unlike the concentration field with plumes present, the wind field has no directional features and fairly moderate variation. Since the wind field has no abrupt changes, oversmoothing it by using too smooth kernel function is not a concern. Thus, we opted to use a standard Euclidean metric a squared exponential (SE) kernel for its simple formulation and easy differentiation. The explicit expression of the SE kernel is given by
\begin{equation} 
\label{eq: appendix_SE_kernel}
k_{SE}((x,y),(x',y')) = \sigma^2 e^{ -\frac{(x-x')^2+(y-y')^2}{2l^2} }.
\end{equation}
This kernel has two hyperparameters: the front coefficient $\sigma$ determining the variance of the GP model at any location and the length scale $l$ determining how fast the covariance decreases when moving further from a fixed point.

\section{Analytical derivatives}
\label{Appendix: analytical_derivatives}
A traditional optimization of a GP requires maximizer the associated parameter posterior distribution \citep{Rasmussen05} or the MAP estimate. Generally, the MAP estimate can be found by minimizing the negative log-posterior using a numerical optimization algorithm. Since the posterior is proportional to the prior distribution and the likelihood as stated by the Bayes' theorem, the log-posterior is the sum between the log-likelihood and the log-prior. Assuming the likelihood has a multivariate normal form and the prior distribution is determined by nice continuously differentiable density function, we are able to compute analytical gradient with respect to the hyper parameters of the negative log-posterior. In this Appendix, we compute the explicit expressions for the relevant partial derivatives for both the Mat\'ern-5/2 kernel function associated with the concentration field GP and the SE kernel function related to the wind GP.

We start by considering the concentration GP. We define a vector $\vec{\theta}_f$ of four hyperparameters $\sigma_f,l_x,l_y,\alpha$ of the Mat\'ern-5/2 kernel function, the parameter $\mu$ corresponds the constant background and the parameter $\sigma_\varepsilon$ is the standard deviation of the background. With these, the posterior distribution of these parameters according to the Bayes' theorem is
\begin{equation}
\label{eq: appendix_conc_param_posterior}
p_{\text{pos}}(\vec{\theta}_f,\mu,\sigma_\varepsilon\mid\vec{z}_f) 
\propto \mathcal{L}(\vec{z}_f\mid\vec{\theta}_f,\mu,\sigma_\varepsilon)\cdot p_{\mathrm{pri}}(\vec{\theta}_f,\mu,\sigma_\varepsilon).
\end{equation}
where $\vec{z}\in\mathbb{R}^N$ is the observed data at locations $\mathbf{s}\in\mathbb{R}^{N\times 2}$.
The likelihood is assumed to have multivariate Gaussian form \citep{Rasmussen05}, in which case the likelihood of observing the data $\vec{z}_f$ given the parameters $\vec{\theta}_f,\mu,\sigma_\varepsilon$ is
\begin{equation*}
\mathcal{L}(\vec{z}_f\mid\vec{\theta}_f,\mu,\sigma_\varepsilon) = 
\left(
(2\pi)^N|\mathbf{K}(\mathbf{s},\mathbf{s}\,;\vec{\theta}_f)+\sigma_\epsilon^2\mathbf{I}|
\right)^{\hspace{-0.5mm}-1/2}
\hspace{-1.0mm}\cdot\exp\left(-\frac{1}{2}(\vec{z}_f-\vec{\mu})^T(\mathbf{K}(\mathbf{s},\mathbf{s}\,;\vec{\theta}_f)+\sigma_\varepsilon^2\mathbf{I})^{-1}(\vec{z}_f-\vec{\mu})\right)
\end{equation*}
where $\vec{\mu}=(\mu,\dots,\mu)$ corresponds the constant mean of the background, elements of the kernel matrix are defined using the Mat\'ern-5/2 kernel function as $\left[\mathbf{K}(\mathbf{s},\mathbf{s}\,;\vec{\theta}_f)\right]_{ij}=k_{5/2}(\vec{s}_i,\vec{s}_j\,;\vec{\theta}_f)$ with $\vec{s}_i=(x_i,y_j),\vec{s}_j=(x_j,y_j)$ and $|\cdot|$ is the determinant operator.
The explicit expression for the $k_{5/2}$-kernel function is given in Eq.~\eqref{eq: appendix_kernel_function} with the anisotropic distance function given in \eqref{eq: metric}. Taking the negative-log of the posterior in Eq.~\eqref{eq: appendix_conc_param_posterior} and ignoring the normalization factor of the posterior distribution, we end up with a loss function $L_c$ associated with the concentration GP as
\begin{equation*}
\begin{aligned}
L_c(\vec{\theta}_f,\mu,\sigma_\varepsilon)
:=& -\log p_{\text{pos}}(\vec{\theta}_f,\mu,\sigma_\epsilon\mid\vec{z}_f) \\ 
=& -\log\mathcal{L}(\vec{z}_f\mid\vec{\theta}_f,\mu,\sigma_\varepsilon) - \log p_{\text{pri}}(\vec{\theta}_f,\mu,\sigma_\varepsilon) \\
=& \frac{1}{2}(\vec{z}_f-\vec{\mu)}^\intercal(\mathbf{K}(\mathbf{s},\mathbf{s}\,;\vec{\theta}_f)+\sigma_\varepsilon^2\mathbf{I})^{-1}(\vec{z}_f-\vec{\mu)} 
+ \frac{1}{2}\log |K(\mathbf{s},\mathbf{s}\,;\vec{\theta}_f)+\sigma_\varepsilon^2\mathbf{I}| 
+ \frac{N}{2}\log 2\pi
- \log p_{\text{pri}}(\vec{\theta}_f,\mu,\sigma_\varepsilon)
\end{aligned}
\end{equation*}
from which the MAP estimate can be found as
\begin{equation*}
\hat{\vec{\theta}}_f,\hat{\mu}, \hat{\sigma}_\varepsilon = \underset{\vec{\theta}_f,\mu,\sigma_\varepsilon}{\mathrm{argmin}}\{L_c(\vec{\theta}_f,\mu,\sigma_\varepsilon)\}.
\end{equation*}
Since $\vec{\theta}_f$ contains four parameters, there are six parameters in total to be optimized. If the background a parametrized function instead of constant, those parameters can also be incorporated to this optimization.

Traditional optimization algorithms utilize numerical gradient and possibly the Hessian matrix computed using numerical differentiation schemes. However, with the assumption of differentiable prior density, the function $L_c$ is also differentiable in which case we can find explicit expressions for the partial derivatives with respect to posterior parameters, that is, the gradient of the function $L_c$. To compute this gradient, we start by computing the partial derivatives of the kernel matrix $\mathbf{K}$. Using the chain rule of the partial derivative and the derivatives of the distance function in Eq.~\eqref{eq: metric}, the $ij_\text{th}$ element of each of the partial derivative matrices with respect to the kernel hyperparameters $\sigma_f,l_x,l_y,\alpha$ are
\begin{align*}
&\left[
\frac{\partial\mathbf{K}}{\partial \sigma_f}(\mathbf{s},\mathbf{s}\,;\vec{\theta}_f)
\right]_{ij}
\hspace{-2.5mm}=\frac{2\sigma_f}{e^{\sqrt{5}\mathbf{d}_{ij}}}
\bigg(
1+\sqrt{5}\mathbf{d}_{ij}+\frac{5}{3}\mathbf{d}_{ij}^2
\bigg)
\\
&\left[
\frac{\partial\mathbf{K}}{\partial l_x}(\mathbf{s},\mathbf{s}\,;\vec{\theta}_f)
\right]_{ij} 
\hspace{-2.5mm}=\frac{5\sigma_f^2(1+\sqrt{5}\mathbf{d}_{ij})}{3l_x^3e^{\sqrt{5}\mathbf{d}_{ij}}}
\bigg(\hspace{-1.0mm}
(x_i-x_j)\cos\alpha-(y_i-y_j)\sin\alpha
\hspace{-1.0mm}\bigg)^2
\\
&\left[
\frac{\partial\mathbf{K}}{\partial l_y}(\mathbf{s},\mathbf{s}\,;\vec{\theta}_f)
\right]_{ij} 
\hspace{-2.5mm}=\frac{5\sigma_f^2(1+\sqrt{5}\mathbf{d}_{ij})}{3l_y^3e^{\sqrt{5}\mathbf{d}_{ij}}}
\bigg(\hspace{-1.0mm}
\left(x_i-x_j\right)\sin\alpha+\left(y_i-y_j\right)\cos\alpha
\hspace{-1.0mm}\bigg)^2
\\
&\left[
\frac{\partial\mathbf{K}}{\partial \alpha}(\mathbf{s},\mathbf{s}\,;\vec{\theta}_f)
\right]_{ij} 
\hspace{-2.5mm} = \frac{5\sigma_f^2(1+\sqrt{5}\mathbf{d}_{ij})}{3e^{\sqrt{5}\mathbf{d}_{ij}}}
\bigg(\hspace{-0.5mm}
\frac{1}{l_y^2}-\frac{1}{l_x^2}
\hspace{-0.5mm}\bigg)
\bigg(\hspace{-1.0mm}
(x_i-x_j)\cos\alpha-(y_i-y_j)\sin\alpha
\hspace{-1.0mm}\bigg)
\bigg(\hspace{-1.0mm}
(x_i-x_j)\sin\alpha+(y_i-y_j)\cos\alpha
\hspace{-1.0mm}\bigg)
\end{align*}
where we have used a convention $\mathbf{d}_{ij}=d_{\mathrm{ani}}(\vec{s}_i,\vec{s}_j\,;l_x,l_y,\alpha)=d_{\mathrm{ani}}((x_i,y_i),(x_j,y_j)\,;l_x,l_y,\alpha)$. With these partial derivative matrices and using differentiation rules involving matrices, the partial derivatives of the function $L_c$ with respect to the kernel hyperparameters are
\begin{equation*}
\begin{aligned}
\frac{\partial L_c}{\partial\sigma_f}(\vec{\theta}_f,\mu,\sigma_\varepsilon)
= &-\frac{1}{2}(\vec{z}_f-\vec{\mu})^\intercal(\mathbf{K}(\mathbf{s},\mathbf{s}\,;\vec{\theta}_f)+\sigma_\varepsilon^2\mathbf{I})^{-1}\frac{\partial\mathbf{K}}{\partial \sigma_f}(\mathbf{s},\mathbf{s}\,;\vec{\theta}_f)(\mathbf{K}(\mathbf{s},\mathbf{s}\,;\vec{\theta}_f)+\sigma_\varepsilon^2\mathbf{I})^{-1}(\vec{z}_f-\vec{\mu}) \\ 
&+\frac{1}{2}\text{Tr}\left((\mathbf{K}(\mathbf{s},\mathbf{s}\,;\vec{\theta}_f)+\sigma_\varepsilon^2\mathbf{I})^{-1}\frac{\partial\mathbf{K}}{\partial \sigma_f}(\mathbf{s},\mathbf{s}\,;\vec{\theta}_f)\right) - \frac{\partial\log p_{\mathrm{pri}}}{\partial\sigma_f}(\vec{\theta}_f,\mu,\sigma_\varepsilon)
\\
\frac{\partial L_c}{\partial l_x}(\vec{\theta}_f,\mu,\sigma_\varepsilon)
= &-\frac{1}{2}(\vec{z}_f-\vec{\mu})^\intercal(\mathbf{K}(\mathbf{s},\mathbf{s}\,;\vec{\theta}_f)+\sigma_\varepsilon^2\mathbf{I})^{-1}\frac{\partial\mathbf{K}}{\partial l_x}(\mathbf{s},\mathbf{s}\,;\vec{\theta}_f)(\mathbf{K}(\mathbf{s},\mathbf{s}\,;\vec{\theta}_f)+\sigma_\varepsilon^2\mathbf{I})^{-1}(\vec{z}_f-\vec{\mu}) 
\\ &+ \frac{1}{2}\text{Tr}
\left(
(\mathbf{K}(\mathbf{s},\mathbf{s}\,;\vec{\theta}_f)+\sigma_\varepsilon^2\mathbf{I})^{-1}\frac{\partial\mathbf{K}}{\partial l_x}(\mathbf{s},\mathbf{s}\,;\vec{\theta}_f)
\right) 
- \frac{\partial\log p_{\mathrm{pri}}}{\partial l_x}(\vec{\theta}_f,\mu,\sigma_\varepsilon)
\\
\frac{\partial L_c}{\partial l_y}(\vec{\theta}_f,\mu,\sigma_\varepsilon)
= &-\frac{1}{2}(\vec{z}_f-\vec{\mu})^\intercal(\mathbf{K}(\mathbf{s},\mathbf{s}\,;\vec{\theta}_f)+\sigma_\varepsilon^2\mathbf{I})^{-1}\frac{\partial\mathbf{K}}{\partial l_y}(\mathbf{s},\mathbf{s}\,;\vec{\theta}_f)(\mathbf{K}(\mathbf{s},\mathbf{s}\,;\vec{\theta}_f)+\sigma_\varepsilon^2\mathbf{I})^{-1}(\vec{z}_f -\vec{\mu}) \\
&+ \frac{1}{2}\text{Tr}
\left(
(\mathbf{K}(\mathbf{s},\mathbf{s}\,;\vec{\theta}_f)+\sigma_\varepsilon^2\mathbf{I})^{-1}\frac{\partial\mathbf{K}}{\partial l_y}(\mathbf{s},\mathbf{s}\,;\vec{\theta}_f)
\right) - \frac{\partial\log p_{\mathrm{pri}}}{\partial l_y}(\vec{\theta}_f,\mu,\sigma_\varepsilon)
\\
\frac{\partial L_c}{\partial \alpha}(\vec{\theta}_f,\mu,\sigma_\varepsilon)
= &-\frac{1}{2}(\vec{z}_f-\vec{\mu})^\intercal(\mathbf{K}(\mathbf{s},\mathbf{s}\,;\vec{\theta}_f)+\sigma_\varepsilon^2\mathbf{I})^{-1}\frac{\partial\mathbf{K}}{\partial \alpha}(\mathbf{s},\mathbf{s}\,;\vec{\theta}_f)(\mathbf{K}(\mathbf{s},\mathbf{s}\,;\vec{\theta}_f)+\sigma_\varepsilon^2\mathbf{I})^{-1}(\vec{z}_f -\vec{\mu}) \\
&+\frac{1}{2}\text{Tr}
\left(
(\mathbf{K}(\mathbf{s},\mathbf{s}\,;\vec{\theta}_f) +\sigma_\varepsilon^2\mathbf{I})^{-1}\frac{\partial\mathbf{K}}{\partial \alpha}(\mathbf{s},\mathbf{s}\,;\vec{\theta}_f)
\right) - \frac{\partial\log p_{\mathrm{pri}}}{\partial\alpha}(\vec{\theta}_f,\mu,\sigma_\varepsilon).
\end{aligned}
\end{equation*}
The partial derivatives with respect to the background parameters are
\begin{align*}
\frac{\partial L_c}{\partial\mu}(\vec{\theta}_f,\mu,\sigma_\varepsilon)
= &\sum_{n=1}^{N}
\left[
(\mathbf{K}(\mathbf{s},\mathbf{s}\,;\vec{\theta}_f)+\sigma_\varepsilon^2\mathbf{I})^{-1}(\vec{z}-\vec{\mu})
\right]_n 
- \frac{\partial\log p_{\mathrm{pri}}}{\partial\mu}(\vec{\theta}_f,\mu,\sigma_\varepsilon)
\\
\frac{\partial L_c}{\partial\sigma_\varepsilon}(\vec{\theta}_f,\mu,\sigma_\varepsilon)
= & -\sigma_\varepsilon 
\lVert
(\mathbf{K}(\mathbf{s},\mathbf{s}\,;\vec{\theta}_f)+\sigma_\varepsilon^2\mathbf{I})^{-1}(\vec{z}-\vec{\mu})
\rVert^2 
+ \sigma_\varepsilon\text{Tr}\left(
(\mathbf{K}(\mathbf{s},\mathbf{s}\,;\vec{\theta}_f)+\sigma_\varepsilon^2\mathbf{I})^{-1}
\right) - \frac{\partial\log p_{\mathrm{pri}}}{\partial\sigma_\varepsilon}(\vec{\theta}_f,\mu,\sigma_\varepsilon)
\end{align*}
where $\lVert\cdot\rVert$ is the Euclidean norm of a vector. 

In addition to the partial derivatives with respect to the posterior parameters, computing the expectation and the covariance of the GP predicted concentration field gradient requires partial derivatives of the kernel function with respect to the spatial variables $x,x',y,y'$. To compute these, we start by writing down the first-order spatial partial derivatives of the anisotropic metric function in Eq.~\eqref{eq: metric}. By the chain rule, the elements of the spatial partial derivatives matrices are given by
\begin{equation*}
    \begin{aligned}
     &\left[\frac{\partial \mathbf{d}}{\partial x}\right]_{ij}
    = \frac{\left(x_i-x_j\right)\cdot\left(\frac{\cos^2\alpha}{l_x^2}+\frac{\sin^2\alpha}{l_y^2}\right) 
    +\left(y_i-y_j\right)\cdot\left(\frac{1}{l_y^2}-\frac{1}{l_x^2}\right)\sin\alpha\cos\alpha}{d_{\mathrm{ani}}((x_i,y_i),(x_j,y_j)\,;l_x,l_y,\alpha)}
    \\
    &\left[\frac{\partial \mathbf{d}}{\partial x'}\right]_{ij}
    = -\frac{\left(x_i-x_j\right)\cdot\left(\frac{\cos^2\alpha}{l_x^2}+\frac{\sin^2\alpha}{l_y^2}\right)
    +\left(y_i-y_j\right)\cdot\left(\frac{1}{l_y^2}-\frac{1}{l_x^2}\right)\sin\alpha\cos\alpha}{d_{\mathrm{ani}}((x_i,y_i),(x_j,y_j)\,;l_x,l_y,\alpha)}
    \\
    &\left[\frac{\partial \mathbf{d}}{\partial y}\right]_{ij}
    = \frac{\left(x_i-x_j\right)\cdot\left(\frac{1}{l_y^2}-\frac{1}{l_x^2}\right)\sin\alpha\cos\alpha+\left(y_i-y_j\right)\cdot\left(\frac{\sin^2\alpha}{l_x^2}+\frac{\cos^2\alpha}{l_y^2}\right)}{d_{\mathrm{ani}}((x_i,y_i),(x_j,y_j)\,;l_x,l_y,\alpha)}
    \\
    &\left[\frac{\partial \mathbf{d}}{\partial y'}\right]_{ij}
    = -\frac{\left(x_i-x_j\right)\cdot\left(\frac{1}{l_y^2}-\frac{1}{l_x^2}\right)\sin\alpha\cos\alpha+\left(y_i-y_j\right)\cdot\left(\frac{\sin^2\alpha}{l_x^2}+\frac{\cos^2\alpha}{l_y^2}\right)
    }{d_{\mathrm{ani}}((x_i,y_i),(x_j,y_j)\,;l_x,l_y,\alpha)}.
\end{aligned}
\end{equation*}
Next, we can compute the same partial derivatives for the Mat\'ern-5/2 kernel function, which can be written with respect to the anisotropic metric function as $k_{5/2}(d_{\mathrm{ani}})=
\sigma_f^2\bigg(1+\sqrt{5}d_{\mathrm{ani}}+\frac{5}{3}d_{\mathrm{ani}}^2\bigg)e^{-\sqrt{5}d_{\mathrm{ani}}}$.
Again, utilizing the chain rule, the first-order partial derivative kernel matrices with respect to the spatial variables are
\begin{align*}
&\left[\mathbf{K}_x(\mathbf{s},\mathbf{s}\,;\vec{\theta}_f)\right]_{ij}
= -\frac{5\sigma_f^2(1+\sqrt{5}\mathbf{d}_{ij})}{3e^{\sqrt{5}\mathbf{d}_{ij}}}
\cdot\mathbf{d}_{ij}\cdot\left[\frac{\partial\mathbf{d}}{\partial x}\right]_{ij}
\\
&\left[\mathbf{K}_{x'}(\mathbf{s},\mathbf{s}\,;\vec{\theta}_f)\right]_{ij}
= -\frac{5\sigma_f^2(1+\sqrt{5}\mathbf{d}_{ij})}{3e^{\sqrt{5}\mathbf{d}_{ij}}}\cdot\mathbf{d}_{ij}\cdot\left[\frac{\partial\mathbf{d}}{\partial x'}\right]_{ij}
\\
&\left[\mathbf{K}_{y}(\mathbf{s},\mathbf{s}\,;\vec{\theta}_f)\right]_{ij}
= -\frac{5\sigma_f^2(1+\sqrt{5}\mathbf{d}_{ij})}{3e^{\sqrt{5}\mathbf{d}_{ij}}}\cdot\mathbf{d}_{ij}
\cdot\left[\frac{\partial\mathbf{d}}{\partial y}\right]_{ij}
\\
&\left[\mathbf{K}_{y'}(\mathbf{s},\mathbf{s}\,;\vec{\theta}_f)\right]_{ij}
= -\frac{5\sigma_f^2(1+\sqrt{5}\mathbf{d}_{ij})}{3e^{\sqrt{5}\mathbf{d}_{ij}}}
\cdot\mathbf{d}_{ij}
\cdot\left[\frac{\partial\mathbf{d}}{\partial y'}\right]_{ij}
\end{align*}
where we have used a notation $\mathbf{d}_{ij}=d_{\mathrm{ani}}((x_i,y_i),(x_j,y_j)\,;l_x,l_y,\alpha)$.
Similarly, the second-order derivatives are
\begin{align*}
\left[\mathbf{K}_{xx'}(\mathbf{s},\mathbf{s}\,;\vec{\theta}_f)\right]_{ij}
&= \frac{25\sigma_f^2}{3e^{\sqrt{5}\mathbf{d}_{ij}}}
\left(
\bigg(
\mathbf{d}_{ij}\cdot\left[\frac{\partial\mathbf{d}}{\partial x}\right]_{ij}
\bigg)
\bigg(
\mathbf{d}_{ij}\cdot\left[\frac{\partial\mathbf{d}}{\partial x'}\right]_{ij}
\bigg)
+ \frac{1}{5}
\bigg(
1+\sqrt{5}\mathbf{d}_{ij}
\bigg)
\bigg(
\frac{\cos^2\alpha}{l_x^2}+\frac{\sin^2\alpha}{l_y^2}
\bigg)
\right)
\\
\left[\mathbf{K}_{yy'}(\mathbf{s},\mathbf{s}\,;\vec{\theta}_f)\right]_{ij}
&= \frac{25\sigma_f^2}{3e^{\sqrt{5}\mathbf{d}_{ij}}}
\left(
\bigg(
\mathbf{d}_{ij}\cdot\left[\frac{\partial\mathbf{d}}{\partial y}\right]_{ij}
\bigg)
\bigg(
\mathbf{d}_{ij}\cdot\left[\frac{\partial\mathbf{d}}{\partial y'}\right]_{ij}
\bigg)
+ \frac{1}{5}
\bigg(
1+\sqrt{5}\mathbf{d}_{ij}
\bigg)
\bigg(
\frac{\sin^2\alpha}{l_x^2}+\frac{\cos^2\alpha}{l_y^2}
\bigg)
\right)
\\
\left[\mathbf{K}_{xy'}(\mathbf{s},\mathbf{s}\,;\vec{\theta}_f)\right]_{ij}
&= \frac{25\sigma_f^2}{3e^{\sqrt{5}\mathbf{d}_{ij}}}
\left(
\bigg(
\mathbf{d}_{ij}\cdot\left[\frac{\partial\mathbf{d}}{\partial x}\right]_{ij}
\bigg)
\bigg(
\mathbf{d}_{ij}\cdot\left[\frac{\partial\mathbf{d}}{\partial y'}\right]_{ij}
\bigg)
+ \frac{1}{5}
\bigg(
1+\sqrt{5}\mathbf{d}_{ij}
\bigg)
\bigg(
\frac{1}{l_y^2}-\frac{1}{l_x^2}
\bigg)
\sin\alpha\cos\alpha
\right)
\\
\left[\mathbf{K}_{yx'}(\mathbf{s},\mathbf{s}\,;\vec{\theta}_f)\right]_{ij} 
&= \frac{25\sigma_f^2}{3e^{\sqrt{5}\mathbf{d}_{ij}}}
\left(
\bigg(
\mathbf{d}_{ij}\cdot\left[\frac{\partial\mathbf{d}}{\partial y}\right]_{ij}
\bigg)
\bigg(
\mathbf{d}_{ij}\cdot\left[\frac{\partial\mathbf{d}}{\partial x'}\right]_{ij}
\bigg)
+ \frac{1}{5}
\bigg(
1+\sqrt{5}\mathbf{d}_{ij}
\bigg)
\bigg(
\frac{1}{l_y^2}-\frac{1}{l_x^2}
\bigg)
\sin\alpha\cos\alpha
\right).
\end{align*}
Note that $\mathbf{K}_{xy'}(\mathbf{s},\mathbf{s}\,;\vec{\theta}_f)=\mathbf{K}_{yx'}(\mathbf{s},\mathbf{s}\,;\vec{\theta}_f)$ due to symmetric properties of the distance function derivatives.

Next, we show similar explicit expression in the case of the GP associated with the wind field. To achieve a physics-based joint covariance structure for the wind components $v_x,v_y$, we use an auxiliary scalar function $\psi$ called the stream function. It defines the wind components $(v_x,v_y)$ through the differential operator $(\partial/\partial y, -\partial/\partial x)$ as $(v_x,v_y) = (
\partial \psi / \partial y, -\partial \psi / \partial x)$.
Similarly as with the concentration GP, we define a vector $\vec{\theta}_\psi$ such that it contains the two hyperparameters
$\sigma_\psi,l_\psi$ of the squared exponential kernel function, the parameters $\mu_{v_x},\mu_{v_y}$ define a bilinear mean function $m_\psi(x,y)=\mu_{v_x}y-\mu_{v_y}x$ and the parameters $\sigma_{\varepsilon_x},\sigma_{\varepsilon_y}$ are
the standard deviations of the noise in the wind components. In this case, the posterior distribution is
\begin{equation}
\label{eq: appendix_wind_param_posterior}
p_{\text{pos}}(\vec{\theta}_\psi,\mu_{v_x},\mu_{v_y},\sigma_{\varepsilon_x},\sigma_{\varepsilon_y} \mid \vec{w}) 
\propto \mathcal{L}(\vec{w} \mid \vec{\theta}_\psi,\mu_{v_x},\mu_{v_y},\sigma_{\varepsilon_x},\sigma_{\varepsilon_y})\cdot p_{\mathrm{pri}}(\vec{\theta}_\psi,\mu_{v_x},\mu_{v_y},\sigma_{\varepsilon_x},\sigma_{\varepsilon_y})
\end{equation}
where $\vec{w}=(\vec{w}_x,\vec{w}_y)\in\mathbb{R}^{2M}$ is the combined data vector of the wind components with both of them recorded at coordinates $\tilde{\mathbf{s}}\in\mathbb{R}^{M\times 2}$. Under the assumption of a multivariate normal likelihood, the explicit expression for the likelihood is
\begin{equation*}
\mathcal{L}
(
\vec{w}
\mid
\vec{\theta}_\psi,\mu_{v_x},\mu_{v_y},\sigma_{\varepsilon_x},\sigma_{\varepsilon_y}
) 
= 
\Big(
(2\pi)^{2M}
\left|
\mathbf{D}(\tilde{\mathbf{s}},\tilde{\mathbf{s}}\,;\vec{\theta}_\psi) + \mathbf{\Sigma}_\varepsilon
\right|
\Big)^{\hspace{-1mm}-1/2}
\hspace{-2.5mm}
\cdot\hspace{1mm}\exp
\left(
\hspace{-1.5mm} -\frac{1}{2}
\begin{bmatrix}
\vec{w}_x-\vec{\mu}_{v_x} \\
\vec{w}_y-\vec{\mu}_{v_y}
\end{bmatrix}^{\hspace{-0.5mm}\intercal}
\hspace{-1.5mm}
[\mathbf{D}(\tilde{\mathbf{s}},\tilde{\mathbf{s}}\,;\vec{\theta}_\psi) + \mathbf{\Sigma}_\varepsilon]^{-1}
\hspace{-1.5mm}
\begin{bmatrix}
\vec{w}_x-\vec{\mu}_{v_x} \\
\vec{w}_y-\vec{\mu}_{v_y}
\end{bmatrix}
\right)
\end{equation*}
where we have defined the matrices $D$ and $\Sigma_\varepsilon$ as a block matrices
\begin{equation*}
\mathbf{D}(\tilde{\mathbf{s}},\tilde{\mathbf{s}}\,;\vec{\theta}_\psi) :=
\begin{bmatrix}
\mathbf{K}_{yy'}(\tilde{\mathbf{s}},\tilde{\mathbf{s}}\,;\vec{\theta}_\psi) & -\mathbf{K}_{yx'}(\tilde{\mathbf{s}},\tilde{\mathbf{s}}\,;\vec{\theta}_\psi) \\
-\mathbf{K}_{xy'}(\tilde{\mathbf{s}},\tilde{\mathbf{s}}\,;\vec{\theta}_\psi) & \mathbf{K}_{xx'}(\tilde{\mathbf{s}},\tilde{\mathbf{s}}\,;\vec{\theta}_\psi)
\end{bmatrix},
\mathbf{\Sigma}_\varepsilon :=
\begin{bmatrix}
\sigma_{\varepsilon_x}^2\mathbf{I} & 0 \\
 0 & \sigma_{\varepsilon_y}^2\mathbf{I}
\end{bmatrix}
\end{equation*}
with the second-order derivative matrices $\mathbf{K}_{yy'},\mathbf{K}_{yx'},\mathbf{K}_{xy'},\mathbf{K}_{xx'}$ being computed by using the corresponding second-order partial derivatives of the squared exponential kernel function $k_\text{SE}$ given in Eq.~\eqref{eq: appendix_SE_kernel} and the matrix $\mathbf{\Sigma}_\varepsilon$
contains separate noise standard deviations $\sigma_{\varepsilon_x},\sigma_{\varepsilon_y}$ of the wind components. The vectors $\vec{\mu}_{v_x}=(\mu_{v_x},\dots,\mu_{v_x})$ and $\vec{\mu}_{v_y}=(\mu_{v_y},\dots,\mu_{v_y})$ are $(\partial/\partial y,-\partial/\partial x)$ derivatives of the bilinear mean function, and $|\cdot|$ is again the determinant.
By the chain rule, the elements of these second-order partial derivative matrices are
\begin{equation*}
\begin{aligned}
&[\mathbf{K}_{yy'}(\tilde{\mathbf{s}},\tilde{\mathbf{s}}\,;\vec{\theta}_\psi)]_{ij} 
=
\frac{\sigma_\psi^2}{l_\psi^2}
\left(
1-\left(\frac{y_i-y_j}{l_\psi}\right)^2
\right)
\cdot \exp\left(-\frac{(x_i-x_j)^2+(y_i-y_j)^2}{2l_\psi^2}\right) \\
& [\mathbf{K}_{xx'}(\tilde{\mathbf{s}},\tilde{\mathbf{s}}\,;\vec{\theta}_\psi)]_{ij} =
\frac{\sigma_\psi^2}{l_\psi^2}
\left(
1-\left(\frac{x_i-x_j}{l_\psi}\right)^2
\right)
\cdot \exp\left(-\frac{(x_i-x_j)^2+(y_i-y_j)^2}{2l_\psi^2}\right) 
\\
& [\mathbf{K}_{yx'}(\tilde{\mathbf{s}},\tilde{\mathbf{s}}\,;\vec{\theta}_\psi)]_{ij} =
-\frac{\sigma_\psi^2}{l_\psi^2}
\left(\frac{x_i-x_j}{l_\psi}\right)\left(\frac{y_i-y_j}{l_\psi}\right)\cdot \exp\left(-\frac{(x_i-x_j)^2+(y_i-y_j)^2}{2l_\psi^2}\right)
\\
& [\mathbf{K}_{xy'}(\tilde{\mathbf{s}},\tilde{\mathbf{s}}\,;\vec{\theta}_\psi)]_{ij} =
-\frac{\sigma_\psi^2}{l_\psi^2}\left(\frac{x_i-x_j}{l_\psi}\right)\left(\frac{y_i-y_j}{l_\psi}\right)\cdot \exp\left(-\frac{(x_i-x_j)^2+(y_i-y_j)^2}{2l_\psi^2}\right).
\end{aligned}
\end{equation*}
Taking the negative logarithm of the posterior in Eq.~\eqref{eq: appendix_wind_param_posterior} and ignoring the normalization of the posterior distribution yields a loss function $L_w$ related to the wind GP as
\begin{equation}
\label{eq: wind_loss_function}
\begin{aligned}
L_w(\vec{\theta}_\psi,\mu_{v_x},\mu_{v_y},\sigma_{\varepsilon_x},\sigma_{\varepsilon_y})
:=& -\log p_{\text{pos}}(\vec{\theta}_\psi,\mu_{v_x},\mu_{v_y},\sigma_{\varepsilon_x},\sigma_{\varepsilon_y}\mid\vec{w}) \\ 
=& -\log\mathcal{L}(\vec{w}
\mid
\vec{\theta}_\psi,\mu_{v_x},\mu_{v_y},\sigma_{\varepsilon_x},\sigma_{\varepsilon_y}) 
- \log p_{\text{pri}}(\vec{\theta}_\psi,\mu_{v_x},\mu_{v_y},\sigma_{\varepsilon_x},\sigma_{\varepsilon_y}) \\
=& \frac{1}{2}
\hspace{-0.5mm}
\begin{bmatrix}
\vec{w}_x-\vec{\mu}_{v_x} \\
\vec{w}_y-\vec{\mu}_{v_y}
\end{bmatrix}^{\hspace{-0.5mm}\intercal}
\hspace{-1.0mm}
[\mathbf{D}(\tilde{\mathbf{s}},\tilde{\mathbf{s}}\,;\vec{\theta}_\psi) + \mathbf{\Sigma}_\varepsilon]^{-1}
\hspace{-1.0mm}
\begin{bmatrix}
\vec{w}_x-\vec{\mu}_{v_x} \\
\vec{w}_y-\vec{\mu}_{v_y}
\end{bmatrix} \\
+& \frac{1}{2}\log 
\left|
\mathbf{D}(\tilde{\mathbf{s}},\tilde{\mathbf{s}}\,;\vec{\theta}_\psi) + \mathbf{\Sigma}_\varepsilon
\right|
+ M\log 2\pi - \log p_{\text{pri}}(\vec{\theta}_\psi,\mu_{v_x},\mu_{v_y},\sigma_{\varepsilon_x},\sigma_{\varepsilon_y})
\end{aligned}
\end{equation}
from which the MAP estimate is
\begin{equation*}
\hat{\vec{\theta}}_\psi,\hat{\mu}_{v_x},\hat{\mu}_{v_y},\hat{\sigma}_{\varepsilon_x}, \hat{\sigma}_{\varepsilon_y} = \underset{\vec{\theta}_\psi,\mu_{v_x},\mu_{v_y},\sigma_{\varepsilon_x},\sigma_{\varepsilon_y}}{\mathrm{argmin}}\{L_w(\vec{\theta}_\psi,\mu_{v_x},\mu_{v_y},\sigma_{\varepsilon_x},\sigma_{\varepsilon_y})\}
\end{equation*}
An analytical gradient of the function $L_w$ is again useful for numerical gradient-based optimization algorithms. 

We start computing the analytical partial derivatives of the function $L_w$ by first finding the partial derivatives of the kernel matrix $\mathbf{D}$. To start with, the explicit expression of the partial derivative matrix with respect to the first kernel hyperparameter $\sigma_\psi$ is
\begin{equation}
\begin{aligned}
\frac{\partial\mathbf{D}}{\partial \sigma_\psi}(\tilde{\mathbf{s}},\tilde{\mathbf{s}}\,;\vec{\theta}_\psi)
=
\begin{bmatrix}
\frac{\partial\mathbf{K}_{yy'}}{\partial \sigma_\psi}(\tilde{\mathbf{s}},\tilde{\mathbf{s}}\,;\vec{\theta}_\psi)
&
-\frac{\partial\mathbf{K}_{yx'}}{\partial \sigma_\psi}(\tilde{\mathbf{s}},\tilde{\mathbf{s}}\,;\vec{\theta}_\psi)
\\
-\frac{\partial\mathbf{K}_{xy'}}{\partial \sigma_\psi}(\tilde{\mathbf{s}},\tilde{\mathbf{s}}\,;\vec{\theta}_\psi) &
\frac{\partial\mathbf{K}_{xx'}}{\partial \sigma_\psi}(\tilde{\mathbf{s}},\tilde{\mathbf{s}}\,;\vec{\theta}_\psi)
\end{bmatrix}
\end{aligned}
\end{equation}
with elements of the second-order partial derivative matrices being
\begin{equation*}
\begin{aligned}
&\left[\frac{\partial\mathbf{K}_{yy'}}{\partial \sigma_\psi}(\tilde{\mathbf{s}},\tilde{\mathbf{s}}\,;\vec{\theta}_\psi)\right]_{ij}
= \frac{2\sigma_\psi}{l_\psi^2}\bigg(1-\bigg(\frac{y_i-y_j}{l_\psi}\bigg)^2\bigg)
\cdot\exp
\left(-\frac{(x_i-x_j)^2+(y_i-y_j)^2}{2l_\psi^2}\right) 
\\
&\left[\frac{\partial\mathbf{K}_{xx'}}{\partial \sigma_\psi}(\tilde{\mathbf{s}},\tilde{\mathbf{s}}\,;\vec{\theta}_\psi)\right]_{ij}
= \frac{2\sigma_\psi}{l_\psi^2}\bigg(1-\bigg(\frac{x_i-x_j}{l_\psi}\bigg)^2\bigg)
\cdot\exp\left(-\frac{(x_i-x_j)^2+(y_i-y_j)^2}{2l_\psi^2}\right)
\\
&\left[\frac{\partial\mathbf{K}_{xy'}}{\partial \sigma_\psi}(\tilde{\mathbf{s}},\tilde{\mathbf{s}}\,;\vec{\theta}_\psi)\right]_{ij}
= -\frac{2\sigma_\psi}{l_\psi^2}\left(\frac{x_i-x_j}{l_\psi}\right)
\hspace{-1.0mm}
\left(\frac{y_i-y_j}{l_\psi}\right)
\cdot\exp\left(-\frac{(x_i-x_j)^2+(y_i-y_j)^2}{2l_\psi^2}\right)
\\
&\left[\frac{\partial\mathbf{K}_{yx'}}{\partial \sigma_\psi}(\tilde{\mathbf{s}},\tilde{\mathbf{s}}\,;\vec{\theta}_\psi)\right]_{ij}
= -\frac{2\sigma_\psi}{l_\psi^2}\left(\frac{x_i-x_j}{l_\psi}\right)
\hspace{-1.0mm}
\left(\frac{y_i-y_j}{l_\psi}\right)
\cdot\exp\left(-\frac{(x_i-x_j)^2+(y_i-y_j)^2}{2l_\psi^2}\right)
\end{aligned}
\end{equation*}
Similarly, the expression of the partial derivative matrix with respect to the second kernel hyperparameter $l_\psi$ is the block matrix
\begin{equation}
\begin{aligned}
\frac{\partial\mathbf{D}}{\partial l_\psi}(\tilde{\mathbf{s}},\tilde{\mathbf{s}}\,;\vec{\theta}_\psi)
=
\begin{bmatrix}
\frac{\partial\mathbf{K}_{yy'}}{\partial l_\psi}(\tilde{\mathbf{s}},\tilde{\mathbf{s}}\,;\vec{\theta}_\psi)
&
-\frac{\partial\mathbf{K}_{yx'}}{\partial l_\psi}(\tilde{\mathbf{s}},\tilde{\mathbf{s}}\,;\vec{\theta}_\psi)
\\
-\frac{\partial\mathbf{K}_{xy'}}{\partial l_\psi}(\tilde{\mathbf{s}},\tilde{\mathbf{s}}\,;\vec{\theta}_\psi) &
\frac{\partial\mathbf{K}_{xx'}}{\partial l_\psi}(\tilde{\mathbf{s}},\tilde{\mathbf{s}}\,;\vec{\theta}_\psi)
\end{bmatrix}
\end{aligned}
\end{equation}
with elements of the second-order partial derivative matrices being
\begin{equation*}
\begin{aligned}
\left[\frac{\partial\mathbf{K}_{yy'}}{\partial l_\psi}(\tilde{\mathbf{s}},\tilde{\mathbf{s}}\,;\vec{\theta}_\psi)\right]_{ij}
&= \frac{\sigma_\psi^2}{l_\psi^3}
\left(
5\bigg(\frac{y_i-y_j}{l_\psi}\bigg)^2 + \bigg(\frac{x_i-x_j}{l_\psi}\bigg)^2 - \bigg(\frac{x_i-x_j}{l_\psi}\bigg)^2\bigg(\frac{y_i-y_j}{l_\psi}\bigg)^2 - \bigg(\frac{y_i-y_j}{l_\psi}\bigg)^4 -2
\right) \\
&\cdot\exp\left(-\frac{(x_i-x_j)^2+(y_i-y_j)^2}{2l_\psi^2}\right) 
\\
\left[\frac{\partial\mathbf{K}_{xx'}}{\partial l_\psi}(\tilde{\mathbf{s}},\tilde{\mathbf{s}}\,;\vec{\theta}_\psi)\right]_{ij}
&=
\frac{\sigma_\psi^2}{l_\psi^3}
\left(
5\bigg(\frac{x_i-x_j}{l_\psi}\bigg)^2 + \bigg(\frac{y_i-y_j}{l_\psi}\bigg)^2 - \bigg(\frac{x_i-x_j}{l_\psi}\bigg)^2\bigg(\frac{y_i-y_j}{l_\psi}\bigg)^2 - \bigg(\frac{x_i-x_j}{l_\psi}\bigg)^4 -2
\right) \\
&\cdot\exp\left(-\frac{(x_i-x_j)^2+(y_i-y_j)^2}{2l_\psi^2}\right)
\\
\left[\frac{\partial\mathbf{K}_{yx'}}{\partial l_\psi}(\tilde{\mathbf{s}},\tilde{\mathbf{s}}\,;\vec{\theta}_\psi)\right]_{ij}
&= -\frac{\sigma_\psi^2}{l_\psi^3}\bigg(\frac{x_i-x_j}{l_\psi}\bigg)\bigg(\frac{y_i-y_j}{l_\psi}\bigg)
\left(
\bigg(\frac{x_i-x_j}{l_\psi}\bigg)^2 + \bigg(\frac{y_i-y_j}{l_\psi}\bigg)^2 - 4
\right)
\\
&\cdot\exp\left(-\frac{(x_i-x_j)^2+(y_i-y_j)^2}{2l_\psi^2}\right)
\\
\left[\frac{\partial\mathbf{K}_{xy'}}{\partial l_\psi}(\tilde{\mathbf{s}},\tilde{\mathbf{s}}\,;\vec{\theta}_\psi)\right]_{ij}
&= -\frac{\sigma_\psi^2}{l_\psi^3}\bigg(\frac{x_i-x_j}{l_\psi}\bigg)\bigg(\frac{y_i-y_j}{l_\psi}\bigg)
\left(
\bigg(\frac{x_i-x_j}{l_\psi}\bigg)^2 + \bigg(\frac{y_i-y_j}{l_\psi}\bigg)^2 - 4
\right)
\\
&\cdot\exp\left(-\frac{(x_i-x_j)^2+(y_i-y_j)^2}{2l_\psi^2}\right)
\end{aligned}
\end{equation*}
Using these matrices and assuming a continuously differentiable prior density, the partial derivatives of the function $L_w$ with respect to the kernel hyperparameters are
\begin{equation*}
\begin{aligned}
\hspace{-0.5mm}\frac{\partial L_w}{\partial \sigma_\psi}(\vec{\theta}_\psi,\mu_{v_x},\mu_{v_y},\sigma_{\varepsilon_x},\sigma_{\varepsilon_y})
= &-\frac{1}{2}
\hspace{-1.0mm}
\begin{bmatrix}
\vec{w}_x-\vec{\mu}_{v_x} \\
\vec{w}_y-\vec{\mu}_{v_y}
\end{bmatrix}^{\hspace{-0.5mm}\intercal}
\hspace{-2.0mm}
(\mathbf{D}(\tilde{\mathbf{s}},\tilde{\mathbf{s}}\,;\vec{\theta}_\psi)+\mathbf{\Sigma}_\varepsilon)^{-1}
\hspace{-0.5mm}
\frac{\partial\mathbf{D}}{\partial \sigma_\psi}(\tilde{\mathbf{s}},\tilde{\mathbf{s}}\,;\vec{\theta}_\psi)
(\mathbf{D}(\tilde{\mathbf{s}},\tilde{\mathbf{s}}\,;\vec{\theta}_\psi)+\mathbf{\Sigma}_\varepsilon)^{-1}
\hspace{-1.0mm}
\begin{bmatrix}
\vec{w}_x-\vec{\mu}_{v_x} \\
\vec{w}_y-\vec{\mu}_{v_y}
\end{bmatrix} \\
&+ \frac{1}{2}\text{Tr}
\left(
(\mathbf{D}(\tilde{\mathbf{s}},\tilde{\mathbf{s}}\,;\vec{\theta}_\psi)+\mathbf{\Sigma}_\varepsilon)^{-1}\frac{\partial\mathbf{D}}{\partial \sigma_\psi}(\tilde{\mathbf{s}},\tilde{\mathbf{s}}\,;\vec{\theta}_\psi)
\right)
- \frac{\partial \log p_{\mathrm{pri}}}{\partial \sigma_\psi}(\vec{\theta}_\psi,\mu_{v_x},\mu_{v_y},\sigma_{\varepsilon_x},\sigma_{\varepsilon_y})
\\
\hspace{-0.5mm}\frac{\partial L_w}{\partial l_\psi}(\vec{\theta}_\psi,\mu_{v_x},\mu_{v_y},\sigma_{\varepsilon_x},\sigma_{\varepsilon_y})
= &-\frac{1}{2}
\hspace{-1.0mm}
\begin{bmatrix}
\vec{w}_x-\vec{\mu}_{v_x} \\
\vec{w}_y-\vec{\mu}_{v_y}
\end{bmatrix}^{\hspace{-0.5mm}\intercal}
\hspace{-2.0mm}
(\mathbf{D}(\tilde{\mathbf{s}},\tilde{\mathbf{s}}\,;\vec{\theta}_\psi)+\mathbf{\Sigma}_\varepsilon)^{-1}
\hspace{-0.5mm}
\frac{\partial\mathbf{D}}{\partial l_\psi}(\tilde{\mathbf{s}},\tilde{\mathbf{s}}\,;\vec{\theta}_\psi)
(\mathbf{D}(\tilde{\mathbf{s}},\tilde{\mathbf{s}}\,;\vec{\theta}_\psi)+\mathbf{\Sigma}_\varepsilon)^{-1}
\hspace{-1.0mm}
\begin{bmatrix}
\vec{w}_x-\vec{\mu}_{v_x} \\
\vec{w}_y-\vec{\mu}_{v_y}
\end{bmatrix} 
\\
&+ \frac{1}{2}\text{Tr}
\left(
(\mathbf{D}(\tilde{\mathbf{s}},\tilde{\mathbf{s}}\,;\vec{\theta}_\psi)+\mathbf{\Sigma}_\varepsilon)^{-1}\frac{\partial\mathbf{D}}{\partial l_\psi}(\tilde{\mathbf{s}},\tilde{\mathbf{s}}\,;\vec{\theta}_\psi)
\right)
- \frac{\partial \log p_{\mathrm{pri}}}{\partial l_\psi}(\vec{\theta}_\psi,\mu_{v_x},\mu_{v_y},\sigma_{\varepsilon_x},\sigma_{\varepsilon_y})
\end{aligned}
\end{equation*}
The partial derivatives of $L_w$ with respect to the background noise parameters are
\begin{equation*}
\begin{aligned}
\frac{\partial L_w}{\partial \sigma_{\varepsilon_x}}(\vec{\theta}_\psi,\mu_{v_x},\mu_{v_y},\sigma_{\varepsilon_x},\sigma_{\varepsilon_y})
= &-\frac{1}{2}
\begin{bmatrix}
\vec{w}_x-\vec{\mu}_{v_x} \\
\vec{w}_y-\vec{\mu}_{v_y}
\end{bmatrix}^{\hspace{-0.5mm}\intercal}
\hspace{-1.0mm}
(\mathbf{D}(\tilde{\mathbf{s}},\tilde{\mathbf{s}}\,;\vec{\theta}_\psi)+\mathbf{\Sigma}_\varepsilon)^{-1}
\hspace{-1.0mm}
\begin{bmatrix}
2\sigma_{\varepsilon_x}\mathbf{I} & \mathbf{0} \\
\mathbf{0} & \mathbf{0}
\end{bmatrix}
(\mathbf{D}(\tilde{\mathbf{s}},\tilde{\mathbf{s}}\,;\vec{\theta}_\psi)+\mathbf{\Sigma}_\varepsilon)^{-1}
\hspace{-1.0mm}
\begin{bmatrix}
\vec{w}_x-\vec{\mu}_{v_x} \\
\vec{w}_y-\vec{\mu}_{v_y}
\end{bmatrix} \\
&+ \frac{1}{2}\text{Tr}
\left(
(\mathbf{D}(\tilde{\mathbf{s}},\tilde{\mathbf{s}}\,;\vec{\theta}_\psi)+\mathbf{\Sigma}_\varepsilon)^{-1}
\hspace{-1.0mm}
\begin{bmatrix}
2\sigma_{\varepsilon_x}\mathbf{I} & \mathbf{0} \\
\mathbf{0} & \mathbf{0}
\end{bmatrix}
\right)
- \frac{\partial \log p_{\mathrm{pri}}}{\partial l_\psi}(\vec{\theta}_\psi,\mu_{v_x},\mu_{v_y},\sigma_{\varepsilon_x},\sigma_{\varepsilon_y})
\end{aligned}
\end{equation*}
and
\begin{equation*}
\begin{aligned}
\frac{\partial L_w}{\partial \sigma_{\varepsilon_y}}(\vec{\theta}_\psi,\mu_{v_x},\mu_{v_y},\sigma_{\varepsilon_x},\sigma_{\varepsilon_y})
= &-\frac{1}{2}
\begin{bmatrix}
\vec{w}_x-\vec{\mu}_{v_x} \\
\vec{w}_y-\vec{\mu}_{v_y}
\end{bmatrix}^{\hspace{-0.5mm}\intercal}
\hspace{-1.0mm}
(\mathbf{D}(\tilde{\mathbf{s}},\tilde{\mathbf{s}}\,;\vec{\theta}_\psi)+\mathbf{\Sigma}_\varepsilon)^{-1}
\hspace{-1.0mm}
\begin{bmatrix}
\mathbf{0} & \mathbf{0} \\
\mathbf{0} & 2\sigma_{\varepsilon_y}\mathbf{I}
\end{bmatrix}
(\mathbf{D}(\tilde{\mathbf{s}},\tilde{\mathbf{s}}\,;\vec{\theta}_\psi)+\Sigma_\varepsilon)^{-1}
\hspace{-1.0mm}
\begin{bmatrix}
\vec{w}_x-\vec{\mu}_{v_x} \\
\vec{w}_y-\vec{\mu}_{v_y}
\end{bmatrix} \\
&+ \frac{1}{2}\text{Tr}
\left(
(\mathbf{D}(\tilde{\mathbf{s}},\tilde{\mathbf{s}}\,;\vec{\theta}_\psi)+\mathbf{\Sigma}_\varepsilon)^{-1}
\hspace{-1.0mm}
\begin{bmatrix}
\mathbf{0} & \mathbf{0} \\
\mathbf{0} & 2\sigma_{\varepsilon_y}\mathbf{I}
\end{bmatrix}
\right)
- \frac{\partial \log p_{\mathrm{pri}}}{\partial l_\psi}(\vec{\theta}_\psi,\mu_{v_x},\mu_{v_y},\sigma_{\varepsilon_x},\sigma_{\varepsilon_y}).
\end{aligned}
\end{equation*}
Finally, the partial derivatives with respect to the parameters $\mu_{v_x},\mu_{v_y}$ of the bilinear mean function can be written in a compact form by first writing the inverse of the matrix the matrix $\mathbf{D}(\tilde{\mathbf{s}},\tilde{\mathbf{s}}\,;\vec{\theta}_\psi)+\mathbf{\Sigma}_\varepsilon$ as a block matrix. Since this matrix is symmetric, we can write
\begin{equation*}
(\mathbf{D}(\tilde{\mathbf{s}},\tilde{\mathbf{s}}\,;\vec{\theta}_\psi)+\mathbf{\Sigma}_\varepsilon)^{-1} = 
\begin{bmatrix}
\mathbf{A} & \mathbf{C} \\
\mathbf{C} & \mathbf{B}
\end{bmatrix}
\end{equation*}
where matrices $\mathbf{A},\mathbf{B},\mathbf{C}$ each represents one-quarter of the full inverse matrix. By the properties of the block vectors and block matrices, we have
\begin{equation*}
\begin{aligned}
&\begin{bmatrix}
\vec{w}_x-\vec{\mu}_{v_x} \\
\vec{w}_y-\vec{\mu}_{v_y}
\end{bmatrix}^{\hspace{-0.5mm}\intercal}
\hspace{-2.0mm}
(\mathbf{D}(\tilde{\vec{s}},\tilde{\vec{s}}\,;\vec{\theta}_\psi)+\mathbf{\Sigma}_\varepsilon)^{-1}
\hspace{-1.0mm}
\begin{bmatrix}
\vec{w}_x-\vec{\mu}_{v_x} \\
\vec{w}_y-\vec{\mu}_{v_y}
\end{bmatrix}
=
\begin{bmatrix}
\vec{w}_x-\vec{\mu}_{v_x} \\
\vec{w}_y-\vec{\mu}_{v_y}
\end{bmatrix}^\intercal
\begin{bmatrix}
\mathbf{A} & \mathbf{C} \\
\mathbf{C} & \mathbf{B}
\end{bmatrix}
\begin{bmatrix}
\vec{w}_x-\vec{\mu}_{v_x} \\
\vec{w}_y-\vec{\mu}_{v_y}
\end{bmatrix}
\\
=& (\vec{w}_x-\vec{\mu}_{v_x})^\intercal \mathbf{A} (\vec{w}_x-\vec{\mu}_{v_x}) +
(\vec{w}_x-\vec{\mu}_{v_x})^\intercal \mathbf{C} (\vec{w}_y-\vec{\mu}_{v_y})
+ (\vec{w}_y-\vec{\mu}_{v_y})^\intercal \mathbf{C} (\vec{w}_x-\vec{\mu}_{v_x}) + (\vec{w}_y-\vec{\mu}_{v_y})^\intercal \mathbf{B} (\vec{w}_y-\vec{\mu}_{v_y})
\end{aligned}.
\end{equation*}
From this form, we can compute the partial derivatives as
\begin{equation*}
\frac{\partial L_w}{\partial \mu_{v_x}}(\vec{\theta}_\psi,\mu_{v_x},\mu_{v_y},\sigma_{\varepsilon_x},\sigma_{\varepsilon_y})
= \sum_{m=1}^{M}[\mathbf{A} (\vec{w}_x-\vec{\mu}_{v_x}) - \mathbf{C} (\vec{w}_y-\vec{\mu}_{v_y})]_m
\end{equation*}
and
\begin{equation*}
\frac{\partial L_w}{\partial \mu_{v_y}}(\vec{\theta}_\psi,\mu_{v_x},\mu_{v_y},\sigma_{\varepsilon_x},\sigma_{\varepsilon_y})
= \sum_{m=1}^{M}[\mathbf{B} (\vec{w}_y-\vec{\mu}_{v_y}) - \mathbf{C} (\vec{w}_x-\vec{\mu}_{v_x})]_m.
\end{equation*}
in both of which we have utilized the fact that $\mathbf{C}=\mathbf{C}^\intercal$.

\section{Gaussian cone method}
\label{Appendix: Gaussian_cone}
As mentioned in Section \ref{subsec: wind_data}, the effective wind fields included as part of the SMARTCARB dataset may require adjustment to better match the apparent $\mathrm{CO}_2$ plume direction. This direction is determined with a method we call ``Gaussian cone``. 
In practice, we draw a cone-shaped area centered near the source of the plume such that integral of the concentration over the cone is maximized. Parameters of this cone include the origin and the direction, and for the optimization algorithm we use Sequential Least Squares Programming (SLSQP) from SciPy's \citep{Virtanen20} \textit{optimize}-package. The shape of this ``Gaussian cone`` is determined by a simple two-dimensional Gaussian plume model \citep{Nassar21} in which the footprint or the shape of a plume is given by
\begin{equation}
\text{footprint(plume)} \sim \frac{1}{\sqrt{2\pi}\sigma_y(x)}\cdot \exp\left(-\frac{y^2}{2\sigma_y^2(x)}\right).
\end{equation}
where $(x,y)$ is the cross-wind and along-wind distances in meters from the source and $\sigma_y(x)$ is spreading of the plume in the direction perpendicular to wind. The spreading term depends on the along-wind distance $x$ and has an empirically derived form $\sigma_y(x) = a\cdot\left(x/x_0\right)^b$ where $x_0=1000\,\,\text{m}$ is the characteristic length scale, $b\in[0.5,1.0]$ is the exponent determining how fast the plume is spreading, and $a$ is the atmospheric stability parameter \citep{martin1976}. 

\begin{figure}
    \centering
    \includegraphics[width=0.5\linewidth]{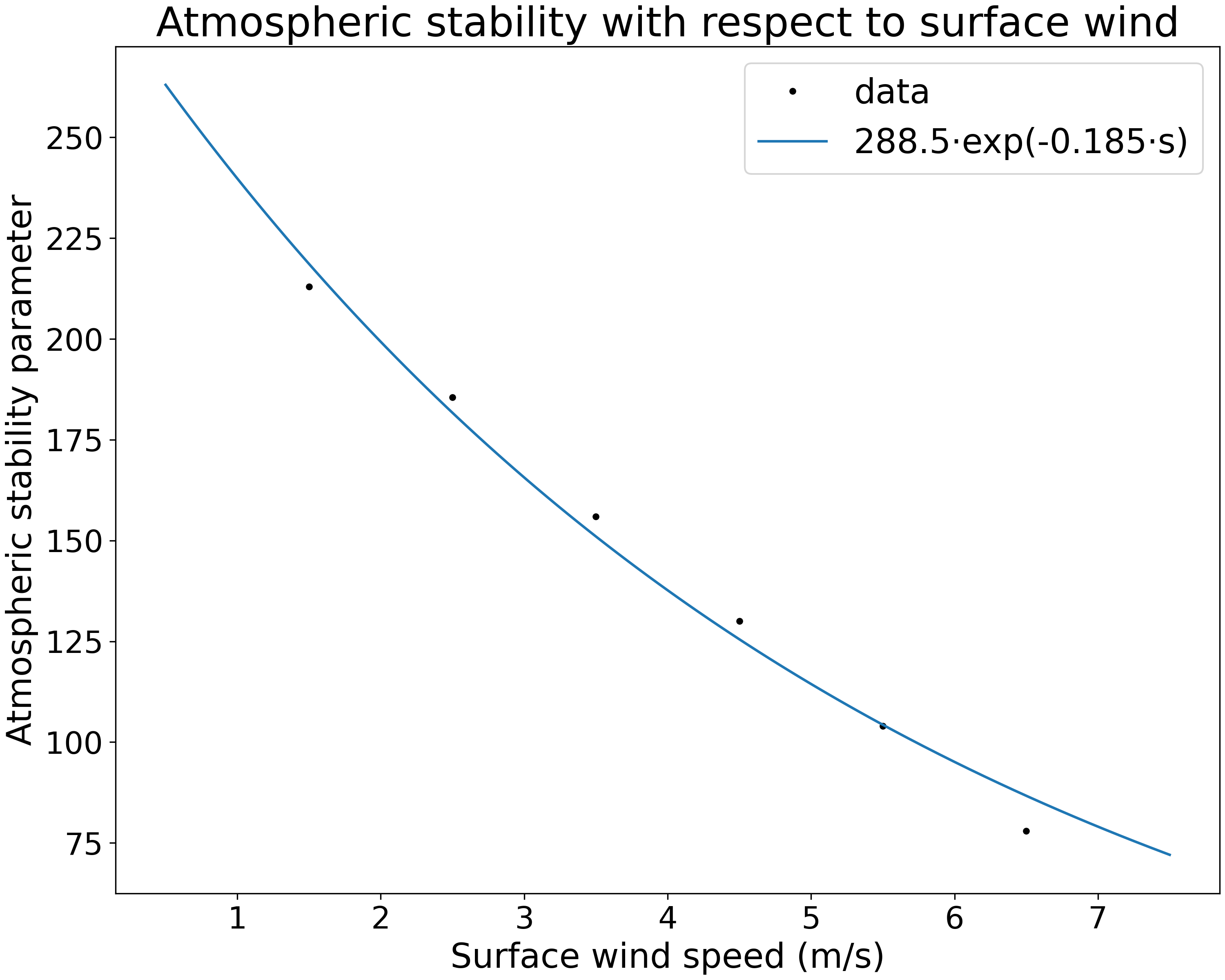}
    \caption{Visual presentation of dependency of the atmospheric stability parameter used in the Gaussian plume model to the surface wind speed. Black dots are values directly form the Table \ref{table: stability} and the blue curve is the interpolating function.}
    \label{fig: stability_wrt_wind}
\end{figure}

For emission estimation purposes, the exponent $b$ can be optimized but for us it is enough to set it as a constant value $b=0.894$ sometimes used with the Gaussian plume model \citep{Nassar17,Nassar21}. The atmospheric stability parameter $a$ depends on the surface wind speed, cloud cover and time of day \citep{Pasquill1961}. For simplicity, we assume clear-sky conditions, day-time, and assume that stability has a relation to the 10-meter surface wind speed shown in Table \ref{table: stability}. In practice, stability values for any surface wind speed are retrieved by interpolating the exponential function $a(s)=Ce^{-ps}$. A simple least-squares curve fitting algorithm from SciPy's \citep{Virtanen20} \textit{optimize}-library tells us that the optimal parameters given this relation are $C\approx 288.5$ and $p\approx0.185$. The optimal exponential curve and the data are shown in Fig. \ref{fig: stability_wrt_wind}. 
\begin{table}
    \centering
    \begin{tabular}{|c|c|c|c|c|c|c|}
    \hline
    Surface wind speed (m/s) & 1.5 & 2.5 & 3.5 & 4.5 & 5.5 & 6.5 \\
    \hline
    atmospheric stability parameter & 213.0 & 185.5 & 156.0 & 130.0 & 104.0 & 78.0 \\
    \hline
    \end{tabular}
    \caption{Relation between the surface wind speed and the atmospheric stability parameter in clear-sky day-time conditions. Values for any arbitrary surface wind speed can be retrieved by interpolating these values with a suitable exponential function of the form $a(s)=Ce^{-ps}$.}
    \label{table: stability}
\end{table}

\begin{figure}
    \centering
    \includegraphics[width=0.6\linewidth]{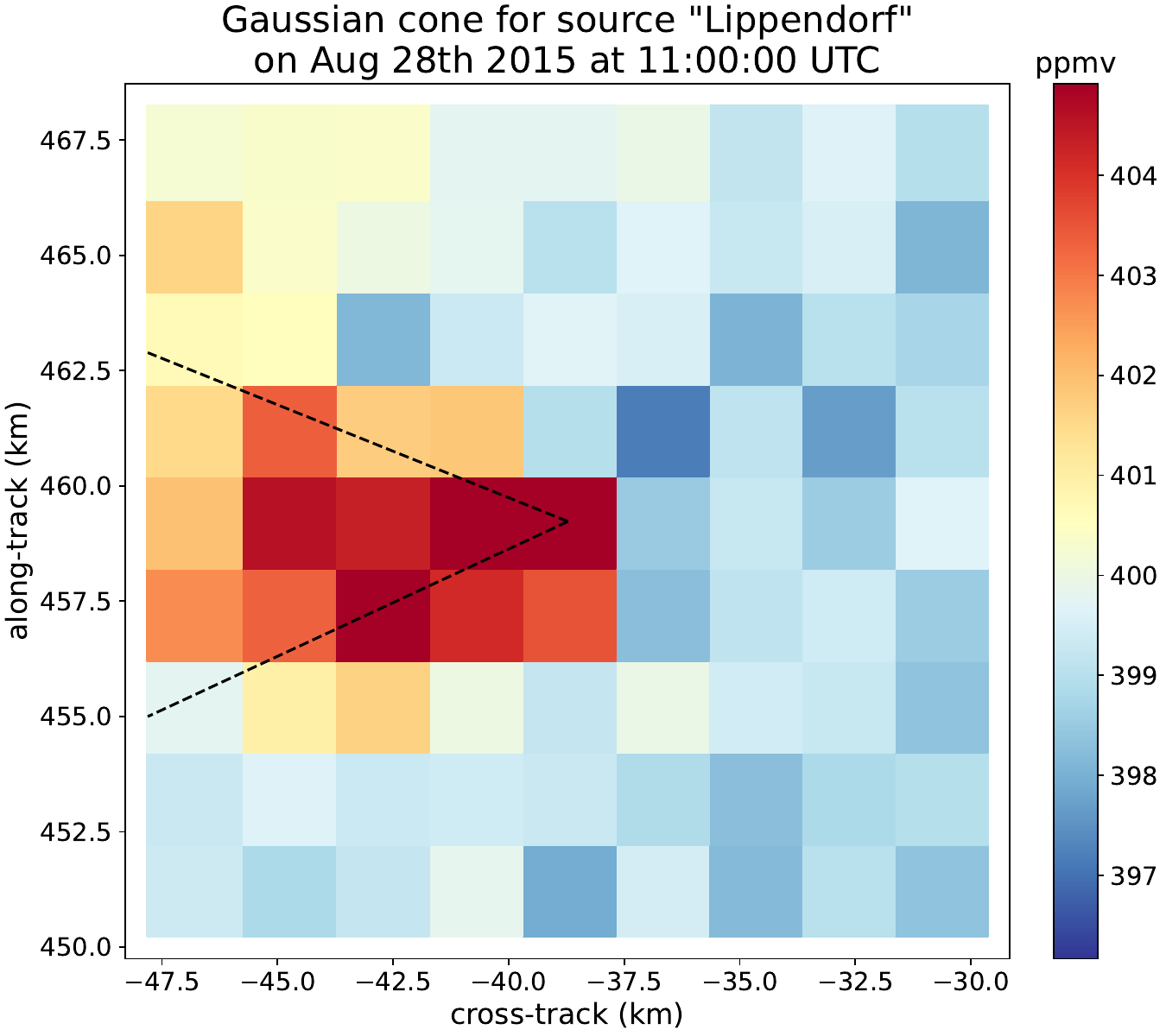}
    \caption{Observations of $\text{XCO}_2$ in cross-track and along-track coordinates and an optimized ``Gaussian cone`` near Lippendorf Power Station on 28th of August 2015. For the cone origin we allow a small $0.72\,\,\mathrm{km}$ shift from the center pixel. The discrete integral of the $\mathrm{XCO}_2$ over the cone is maximized and the direction of the optimized cone determined the apparent direction of the plume.}
    \label{fig: gaussian_cone}
\end{figure}

An example of the $\mathrm{XCO}_2$ observations in the cross-track and along-track coordinate system including the optimized ``Gaussian cone`` is shown in Fig. \ref{fig: gaussian_cone}. The primary purpose of this cone is to correct the local wind direction. The rotation adjustment is determined in such a way that the mean direction of the wind inside the optimized cone matches the direction of the cone's centerline. 

\section{An expectation and a covariance of an inner product}
\label{Appendix: advection_expect_cov}

In the Gaussian process framework we utilize in this study, the wind field and the concentration have a independent Gaussian processes. Moreover, the wind components are jointly Gaussian and the components of the concentration gradient are jointly Gaussian. These properties enable as to find an analytical expressions for the expectation and the covariance of the advection which is an inner product between the wind vector and the concentration gradient.

Under the Gaussian process construction, predicting $(v_x,v_y)$ and $(f_x,f_y)$ over a finite set of points yields conditional multivariate Gaussian distributions for which the expectation vectors and the covariance matrices can be computed. Unfortunately, the advection field $A=v_xf_x+v_yf_y$ over these prediction set is no longer follows a multivariate normal distribution, and the analytical form of this distribution is impossible to compute. While it is possible to sample this distribution using MCMC-based methods \citep{Gelman1995}, we are satisfied with computing the expectation vector and the covariance matrix of the advection distribution. 

We start by computing the expected value of the advection at a single location $\vec{s}^*_p$. The concentration GP and the wind GP are independent so their corresponding conditional multivariate normal distributions over a prediction set $\mathbf{s}^*$ are also independent. Especially, the conditional random variable of the first component of the concentration gradient $f_x(\vec{s}^*_p)\mid\vec{z}_f$ is independent of the conditional random variable of the first component of the wind $v_x(\vec{s}^*_p)\mid\vec{w}_x,\vec{w}_y$, and the conditional random variable of the second component of the concentration gradient $f_y(\vec{s}^*_p)\mid\vec{z}_f$ is independent of the conditional random variable of the second component of the wind $v_y(\vec{s}^*_p)\mid\vec{w}_x,\vec{w}_y$. Due to this independence, the expectation of the advection field $A$ at $\vec{s}^*_p$ can be computed as
\begin{equation*}
\begin{aligned}
\mathbb{E}[A(\vec{s}^*_p)\mid\vec{z}_f,\vec{w}_{x},\vec{w}_{y}]
&= \mathbb{E}[v_x(\vec{s}^*_p) f_x(\vec{s}^*_p) + v_y(\vec{s}^*_p) f_y(\vec{s}^*_p)\mid\vec{z}_f,\vec{w}_{x},\vec{w}_{y}] \\
&= \mathbb{E}[v_x(\vec{s}^*_p)\mid\vec{w}_x,\vec{w}_y]\cdot\mathbb{E}[f_x(\vec{s}^*_p)\,\vert\,\vec{z}_f] + \mathbb{E}[v_y(\vec{s}^*_p)\mid\vec{w}_x,\vec{w}_y]\cdot\mathbb{E}[f_y(\vec{s}^*_p)\,\vert\,\vec{z}_f]
\end{aligned}
\end{equation*}
Computing this for each $p=1,\dots,P$ gives us the expectation of the conditional distribution of the predicted advection field $\vec{A^*}\mid\vec{z}_f,\vec{w}_x,\vec{w}_y$ as
\begin{equation}
\label{eq: advection_expect}
\mathbb{E}[\vec{A^*}\mid\vec{z}_f,\vec{w}_x,\vec{w}_y]
= \mathbb{E}[{\vec{v}^*}_{\hspace{-1.5mm}x}\,\vert\,\vec{w}_x,\vec{w}_y]\odot\mathbb{E}[{\vec{f}^*}_{\hspace{-2mm}x}\,\vert\,\vec{z}_f] + \mathbb{E}[{\vec{v}^*}_{\hspace{-1.5mm}y}\,\vert\,\vec{w}_x,\vec{w}_y]\odot\mathbb{E}[{\vec{f}^*}_{\hspace{-2.0mm}y}\vert\,\vec{z}_f]
= \vec{E}_{v_x}\odot\vec{E}_{f_x} + \vec{E}_{v_y}\odot\vec{E}_{f_y}
\end{equation}
where $\odot$ is the element-wise product.

The covariance matrix can be deduced similarly. We start by computing the covariance between two locations $s^*_p$ and $s^*_q$. Using bi-linearity of the covariance yields a covariance expression consisting of four terms
\begin{equation}
\label{eq: adv_covariance_long}
\begin{split}
\mathrm{cov}[A(\vec{s}^*_p),A(\vec{s}^*_q)\mid\vec{z}_f,\vec{w}_x,\vec{w}_y]
&= \mathrm{cov}[v_x(\vec{s}^*_p)f_x(\vec{s}^*_p) + v_y(\vec{s}^*_p)f_y(\vec{s}^*_p),v_x(\vec{s}^*_q)f_x(\vec{s}^*_q) + v_y(\vec{s}^*_q)f_y(\vec{s}^*_q)\mid\vec{z}_f,\vec{w}_x,\vec{w}_y] \\
&= \mathrm{cov}[v_x(\vec{s}^*_p)f_x(\vec{s}^*_p),v_x(\vec{s}^*_q)f_x(\vec{s}^*_q)\mid\vec{z}_f,\vec{w}_x,\vec{w}_y] \\
&+ \mathrm{cov}[v_y(\vec{s}^*_p)f_y(\vec{s}^*_p),v_y(\vec{s}^*_q)f_y(\vec{s}^*_q)\mid\vec{z}_f,\vec{w}_x,\vec{w}_y] \\
&+ \mathrm{cov}[v_x(\vec{s}^*_p)f_x(\vec{s}^*_p),v_y(\vec{s}^*_q)f_y(\vec{s}^*_q)\mid\vec{z}_f,\vec{w}_x,\vec{w}_y] \\
&+ \mathrm{cov}[
v_y(\vec{s}^*_p)f_y(\vec{s}^*_p),v_x(\vec{s}^*_q)f_x(\vec{s}^*_q)\mid\vec{z}_f,\vec{w}_x,\vec{w}_y
]
\end{split}
\end{equation}
Again, we know that random variables describing wind field and concentration are independent. The key property here is that the conditional random variables of a single wind component between two locations have jointly bivariate Gaussian distribution. The same holds for the conditional random variables describing a single component of the concentration gradient at two locations. Finally, since a wind component and a concentration gradient component between two locations are always independent, together the two wind components and the two concentration components have jointly quadvariate Gaussian distribution. Thanks to aforementioned properties, for each term in the advection covariance formula, we can apply a product covariance formula \citep{product_covariance} given by
\begin{equation*}
\mathrm{cov}[AX,BY]=\mathrm{cov}[A,B]\mathrm{cov}[X,Y]+\mathbb{E}[A]\mathbb{E}[B]\mathrm{cov}[X,Y] + \mathrm{cov}[A,B]\mathbb{E}[X]\mathbb{E}[Y]
\end{equation*}
when $\mathrm{cov}[A,X]=\mathrm{cov}[B,Y]=0$.
With this, the first term becomes in Eq. \eqref{eq: adv_covariance_long} expands into a three-term expression
\begin{equation*}
\begin{split}
&\mathrm{cov}[v_x(\vec{s}^*_p)f_x(\vec{s}^*_p) + v_y(\vec{s}^*_p)f_y(\vec{s}^*_p),v_x(\vec{s}^*_q)f_x(\vec{s}^*_q) + v_y(\vec{s}^*_q)f_y(\vec{s}^*_q)\mid\vec{z}_f,\vec{w}_x,\vec{w}_y] 
\\
=& \mathrm{cov}[v_x(\vec{s}^*_p),v_x(\vec{s}^*_q)\mid\vec{w}_x,\vec{w}_y]\cdot\mathrm{cov}[f_x(\vec{s}^*_p),f_x(\vec{s}^*_q)\mid\vec{z}_f] 
\\
+& \mathbb{E}[v_x(\vec{s}^*_p)\mid\vec{w}_x,\vec{w}_y]\cdot\mathbb{E}[v_y(\vec{s}^*_q)\mid\vec{w}_x,\vec{w}_y]\cdot\mathrm{cov}[f_x(\vec{s}^*_p),f_x(\vec{s}^*_q)\mid\vec{z}_f] \\
+& \mathrm{cov}[v_x(\vec{s}^*_p),v_x(\vec{s}^*_q)\mid\vec{w}_x,\vec{w}_y]\cdot\mathbb{E}[f_x(\vec{s}^*_p)\mid\vec{z}_f]\cdot\mathbb{E}[f_y(\vec{s}^*_q)\mid\vec{z}_f],
\end{split}
\end{equation*}
and the three remaining terms behave similarly with each producing three new terms. In total, the fully expanded formula has 12 terms and running the indices $p=1,\dots,P$ and $q=1,\dots,P$ yields the desired covariance matrix
\begin{equation}
\label{eq: advection_cov}
\begin{aligned}
\text{Cov}[\vec{A^*}\,\vert\,\vec{z}_f,\vec{w}_{x},\vec{w}_{y}]
&= \mathbf{C}_{v_xv_x}\odot\mathbf{C}_{f_xf_x} + \mathbf{C}_{v_xv_x}\odot(\vec{E}_{f_x}\otimes\vec{E}_{f_x}) + (\vec{E}_{v_x}\otimes\vec{E}_{v_x})\odot\mathbf{C}_{f_xf_x} \\
&+ \mathbf{C}_{v_yv_y}\odot\mathbf{C}_{f_yf_y} + \mathbf{C}_{v_yv_y}\odot(\vec{E}_{f_y}\otimes\vec{E}_{f_y}) + (\vec{E}_{v_y}\otimes\vec{E}_{v_y})\odot\mathbf{C}_{f_yf_y} \\
&+ \mathbf{C}_{v_xv_y}\odot\mathbf{C}_{f_xf_y} + \mathbf{C}_{v_xv_y}\odot(\vec{E}_{f_x}\otimes\vec{E}_{f_y}) + (\vec{E}_{v_x}\otimes\vec{E}_{v_y})\odot\mathbf{C}_{f_xf_y} \\
&+ \mathbf{C}_{v_yv_x}\odot\mathbf{C}_{f_yf_x} + \mathbf{C}_{v_yv_x}\odot(\vec{E}_{f_y}\otimes\vec{E}_{f_x}) + (\vec{E}_{v_y}\otimes\vec{E}_{v_x})\odot\mathbf{C}_{f_yf_x},
\end{aligned}
\end{equation}
where $\otimes$ is the outer product, $\odot$ is the element-wise product and covariance matrices $\mathbf{C}$ describe variance-covariance and cross-covariance matrices between different random vectors.

\noappendix 




\appendixfigures  

\appendixtables   


\codedataavailability{Synthetic $\text{XCO}_2$, $\text{CO}$ and $\text{NO}_2$ for the CO2M and
Sentinel-5 satellites together with the COSMO-GHG wind data are openly available at https://doi.org/10.5281/zenodo.4048227 \citep{Kuhlmann20b}.
Implementation emission estimation model can be found in GitHub at https://github.com/fmidev/GPdiv (last access: 1 December 2026)}

\authorcontribution{Anssi Koskinen: Conceptualization, Methodology, Project administration, Visualization, Writing (original draft and review and editing). Janne Nurmela: Conceptualization, Software, Formal analysis, Visualization, writing (original draft and review and editing), Data curation. Teemu Härkönen: Writing (review and editing). Johanna Tamminen: Supervision, writing (review)} 

\competinginterests{The authors declare that they have no conflict of interest.} 


\begin{acknowledgements}
This work was supported by the Finnish Ministry of Education and Culture’s Pilot for Doctoral Programmes (Pilot project Mathematics of Sensing, Imaging and Modelling) and by the Research Council of Finland (Flagship of Advanced Mathematics for Sensing Imaging and Modeling grant 359182). During the preparation of this work, Microsoft Copilot (GPT-5) was minorly used in the writing process to improve the readability and language of the text. The authors assume full responsibility for the accuracy and originality of the content of the publication. 
\end{acknowledgements}


\bibliographystyle{copernicus}
\bibliography{references.bib}

@article{Pasquill1961,
  title = {{The Estimation of the Dispersion of Windborne Material}},
  author = {Pasquill, Frank},
  journal = {Meteorological Magazine},
  volume = {90},
  pages = {33--49},
  year = {1961},
  url = {https://cir.nii.ac.jp/crid/1570572699875553792},
  note = {last access: 7 December 2026}
}

@article{product_covariance,
  title = {{On the exact Covariance of Products of Random Variables}},
  author = {Bohrnstedt, George W and Goldberger, Arthur S},
  journal = {Journal of the American Statistical Association},
  volume = {64},
  number = {328},
  pages = {1439--1442},
  year = {1969},
  publisher = {Taylor \& Francis},
  doi = {10.1080/01621459.1969.10501069}
}

@article{martin1976,
  title = {{Comment On "The Change of Concentration Standard Deviations with Distance"}},
  author={Martin, Delance O},
  journal={Journal of the Air Pollution Control Association},
  volume={26},
  number={2},
  pages={145--147},
  year={1976},
  publisher={Taylor \& Francis},
  doi = {10.1080/00022470.1976.10470238}
}

@article{Veefkind12,
author = {J. P. Veefkind and I. Aben and K. McMullan and H. Förster and J. {de Vries} and G. Otter and J. Claas and H.J. Eskes and J. F. {de Haan} and Q. Kleipool and M. {van Weele} and O. Hasekamp and R. Hoogeveen and J. Landgraf and R. Snel and P. Tol and P. Ingmann and R. Voors and B. Kruizinga and R. Vink and H. Visser and P. F. Levelt},
title = {{TROPOMI} on the {ESA} {Sentinel-5} {Precursor}: A {GMES} mission for global observations of the atmospheric composition for climate, air quality and ozone layer applications},
journal = {Remote Sensing of Environment},
volume = {120},
pages = {70-83},
year = {2012},
doi = {10.1016/j.rse.2011.09.027}
}

@article{Huijnen10,
    author = {Huijnen, V. and Williams, J. and van Weele, M. and van Noije, T. and Krol, M. and Dentener, F. and Segers, A. and Houweling, S. and Peters, W. and de Laat, J. and Boersma, F. and Bergamaschi, P. and Van Velthoven, P. and Le Sager, P. and Eskes, H. and Alkemade, F. and Scheele, R. and N\'ed\'elec, P. and P{\"a}tz, H. },
    title = {The Global Chemistry Transport Model {TM5}: Description and Evaluation of the Tropospheric Chemistry Version 3.0},
    journal = {Geoscientific Model Development},
    volume = {3},
    number = {2},
    pages = {445-473},
    year = {2010},
    note = {JRC59547},
    doi = {10.5194/gmd-3-445-2010}
}

@book{Rasmussen05,
    author = {Rasmussen, C. E. and Williams, C. K. I.},
    title = {Gaussian Processes for Machine Learning (Adaptive Computation and Machine Learning)},
    publisher = {Cambridge: The MIT Press},
    year = {2005},
    doi = {10.7551/mitpress/3206.001.0001}
}

@book{Batchelor2000, place={Cambridge}, series={Cambridge Mathematical Library}, title={An Introduction to Fluid Dynamics}, publisher={Cambridge University Press}, author={Batchelor, G. K.}, year={2000}, collection={Cambridge Mathematical Library}, doi = {10.1017/CBO9780511800955}}

@book{Gelman1995,
  title={{Bayesian Data Analysis}},
  edition = {3},
  author={Gelman, A. and Carlin, J. B. and Stern, H. S. and Dunson, D. B. and Vehtari, A. and Rubin, D. B.},
  year={2013},
  publisher={{Chapman and Hall / CRC Press}},
  isbn = {9781439840955}
}

@article {Janssen-Maenhout20,
      author = {G. Janssens-Maenhout and B. Pinty and M. Dowell and H. Zunker and E. Andersson and G. Balsamo and {Bézy J.-L.} and T. Brunhes and H. Bösch and B. Bojkov and D. Brunner and M. Buchwitz and D. Crisp and P. Ciais and P. Counet and D. Dee and H. Denier van der Gon and H. Dolman and M. R. Drinkwater and O. Dubovik and R. Engelen and T. Fehr and V. Fernandez and M. Heimann and K. Holmlund and S. Houweling and R. Husband and O. Juvyns and A. Kentarchos and J. Landgraf and R. Lang and A. L{\"o}scher and J. Marshall and Y. Meijer and M. Nakajima and P. I. Palmer and P. Peylin and P. Rayner and M. Scholze and B. Sierk and J. Tamminen and P. Veefkind},
      title = {Toward an {Operational Anthropogenic CO$_2$ Emissions Monitoring and Verification Support Capacity}},
      journal = {Bulletin of the American Meteorological Society},
      year = {2020},
      publisher = {American Meteorological Society},
      address = {Boston MA, USA},
      volume = {101},
      number = {8},
      pages= {E1439 - E1451},
      doi = {10.1175/BAMS-D-19-0017.1}
}

@techreport{Meijer20,
  title={{Copernicus {CO$_2$} Monitoring Mission Requirements Document}},
  author={Meijer, Y. and Boesch, H. and Bombelli, A. and Brunner, D. and Buchwitz, M. and Ciais, P. and {others}},
  institution={European Space Agency, EOPSM/3088/YM-ym},
  year={2020}
}

@article{Beirle19,
    author = {Steffen Beirle  and Christian Borger and Steffen D{\"o}rner and Ang Li and Zhaokun Hu  and Fei Liu  and Yang Wang and Thomas Wagner},
    title = {Pinpointing nitrogen oxide emissions from space},
    journal = {Science Advances},
    volume = {5},
    number = {11},
    pages = {aax9800},
    doi = {10.1126/sciadv.aax9800},
    year = {2019}
}

@Article{Beirle21,
    author = {Beirle, S. and Borger, C. and D\"orner, S. and Eskes, H. and Kumar, V. and de Laat, A. and Wagner, T.},
    title = {Catalog of {NO$_x$} emissions from point sources as derived from the divergence of the {NO$_2$} flux for {TROPOMI}},
    journal = {Earth System Science Data},
    volume = {13},
    year = {2021},
    number = {6},
    pages = {2995--3012},
    doi = {10.5194/essd-13-2995-2021}
}

@article{Beirle23,
    author = {Beirle, S. and Borger, C. and Jost, A. and Wagner, T.},
    title = {Improved catalog of {NO$_x$} point source emissions (version 2)},
    journal = {Earth System Science Data},
    volume = {15},
    number = {7},
    pages = {3051-3073},
    year = {2023},
    doi = {10.5194/essd-15-3051-2023}
}

@article{Crisp17,
  title={The on-orbit performance of the {Orbiting} {Carbon} {Observatory-2} {(OCO-2)} instrument and its radiometrically calibrated products},
  author={Crisp, D. and Pollock, H. R. and Rosenberg, R. and Chapsky, L. and Lee, R. A. M. and Oyafuso, F. A. and Frankenberg, C. and O'Dell, C. W. and Bruegge, C. J. and Doran, G. B. and Eldering, A. and Fisher, B. M. and Fu, D. and Gunson, M. R. and Mandrake, L. and Osterman, G. B. and Schwandner, F. M. and Sun, K. and Taylor, T. E. and Wennberg, P. O. and Wunch, D.},
  journal={Atmospheric Measurement Techniques},
  volume={10},
  number={1},
  pages={59--81},
  year={2017},
  publisher={Copernicus Publications G{\"o}ttingen, Germany},
  doi = {10.5194/amt-10-59-2017}
}

@article{Nassar17,
  title={{Quantifying CO$_2$ Emissions From Individual Power Plants From Space}},
  author={Nassar, Ray and Hill, Timothy G and McLinden, Chris A and Wunch, Debra and Jones, Dylan BA and Crisp, David},
  journal={Geophysical Research Letters},
  volume={44},
  number={19},
  pages={10,045-10,053},
  year={2017},
  publisher={Wiley Online Library},
  doi = {10.1002/2017GL074702}
}

@article{Nassar21,
  title = {{Advances in quantifying power plant $\text{CO}_2$ emissions with OCO-2}},
  author={Nassar, Ray and Mastrogiacomo, Jon-Paul and Bateman-Hemphill, William and McCracken, Callum and MacDonald, Cameron G and Hill, Tim and O'Dell, Christopher W and Kiel, Matth{\"a}us and Crisp, David},
  journal={Remote Sensing of Environment},
  volume={264},
  pages={112579},
  year={2021},
  publisher={Elsevier},
  doi = {10.1016/j.rse.2021.112579}
}

@article{Kuze09l,
  title = {{Thermal and near infrared sensor for carbon observation Fourier-transform spectrometer on the Greenhouse Gases Observing Satellite for greenhouse gases monitoring}},
  author = {Kuze, Akihiko and Suto, Hiroshi and Nakajima, Masakatsu and Hamazaki, Takashi},
  journal = {Applied optics},
  volume = {48},
  number = {35},
  pages = {6716--6733},
  year = {2009},
  publisher = {Optical Society of America},
  doi = {10.1364/AO.48.006716}
}

@techreport{smartcarb_report,
  title = {{SMARTCARB -- Use of satellite measurements of auxiliary reactive trace gases for fossil fuel carbon dioxide emission estimation, Final report of ESA study contract $\text{n}^\circ$ 4000119599/16/NL/FF/mg}},
  author = {Kuhlmann, G. and Cl{\'e}ment, V. and Marshall, J. and Fuhrer, O. and Broquet, G. and Schnadt-Poberaj, C. and L\"oscher, A. and Meijer, Y. and Brunner, D.},
  Institution = {Empa, Swiss Federal Laboratories for Materials Science and Technology},
  doi = {10.5281/zenodo.4034266},
  year = {2019b}
}

@article{COSMO,
author = {J\"ahn, M. and Kuhlmann, G. and Mu, Q. and Haussaire, J.-M. and Ochsner, D. and Osterried, K. and Cl\'ement, V. and Brunner, D.},
title = {{An online emission module for atmospheric chemistry transport models: implementation in COSMO-GHG v5.6a and COSMO-ART v5.1-3.1}},
journal = {Geoscientific Model Development},
volume = {13},
year = {2020},
number = {5},
pages = {2379--2392},
doi = {10.5194/gmd-13-2379-2020}
}

@Article{Kuhlmann19,
author = {Kuhlmann, G. and Broquet, G. and Marshall, J. and Cl\'ement, V. and L\"oscher, A. and Meijer, Y. and Brunner, D.},
title = {{Detectability of {$\text{CO}_{2}$} emission plumes of cities and power plants with the Copernicus Anthropogenic {$\text{CO}_{2}$} Monitoring {(CO2M)} mission}},
journal = {Atmospheric Measurement Techniques},
volume = {12},
year = {2019a},
number = {12},
pages = {6695--6719},
doi = {10.5194/amt-12-6695-2019}
}

@article{Kuhlmann20a,
    author = {Kuhlmann, G. and Brunner, D. and Broquet, G. and and Meijer, Y.},
    title = {Quantifying {CO$_2$} {Emissions} of a {City} with the {Copernicus Anthropogenic} {CO$_2$} {Monitoring Satellite Mission}},
    journal = {Atmospheric Measurement Techniques},
    volume = {13},
    year = {2020},
    number = {12},
    pages = {6733--6754},
    doi = {10.5194/amt-13-6733-2020}
}

@misc{Kuhlmann20b,
  title = {Synthetic $\text{XCO}_2$, \text{CO} and $\text{NO}_2$ observations for the {CO2M} and {Sentinel-5} satellites, {Zenodo} {[Dataset]}},
  author = {Kuhlmann, Gerrit and Cl{\'e}ment, V and Marshall, J and Fuhrer, O and Broquet, G and Schnadt-Poberaj, C and L{\"o}scher, A and Meijer, Y and Brunner, D},
  year = {2020},
  doi = {10.5281/zenodo.4048227}
}

@article{Kuhlmann21,
    author = {Kuhlmann, G. and Henne, S. and Meijer, Y. and Brunner, D.},
    title = {{Quantifying} $\text{CO}_2$ {Emissions of Power Plants} with {CO$_2$ and NO$_2$ Imaging Satellites}},
    journal = {Front. Remote Sens.},
    volume = {2},
    year = {2021},
    pages = {689838},
    doi = {10.3389/frsen.2021.689838}
}

@article{Kuhlmann24,
    author = {Kuhlmann, G. and Koene, E. and Meier, S. and Santaren, D. and Broquet, G. and Chevallier, F. and Hakkarainen, J. and Nurmela, J. and Amorós, L. and Tamminen, J. and Brunner, D.},
    title = {The ddeq Python library for point source quantification from remote sensing images (version 1.0)},
    journal = {Geosci. Model Dev.},
    volume = {17},
    number = {12},
    pages = {4773-4789},
    year = {2024},
    doi = {10.5194/gmd-17-4773-2024}
}

@article{Harkonen23,
	author = {H\"ark\"onen, T. and Sundstr\"om, AM. and Tamminen, J. and Hakkarainen, J. and Vakkilainen, E. and Haario, H.},
	title = {{Uncertainty Quantification by Gaussian Random Fields for Point-Like Emissions from Satellite Observations}},
	journal = {International Journal for Uncertainty Quantification},
	year = {2023},
	volume = {13},
	number = {5},
	pages = {41--59},
    doi = {10.1615/Int.J.UncertaintyQuantification.2023044906}
}

@article{Virtanen20,
  title={{SciPy 1.0: fundamental algorithms for scientific computing in Python}},
  author={Virtanen, Pauli and Gommers, Ralf and Oliphant, Travis E and Haberland, Matt and Reddy, Tyler and Cournapeau, David and Burovski, Evgeni and Peterson, Pearu and Weckesser, Warren and Bright, Jonathan and others},
  journal={Nature methods},
  volume={17},
  number={3},
  pages={261--272},
  year={2020},
  doi = {10.1038/s41592-019-0686-2}
}

@techreport{Koene21,
    author = {Koene, E. and Brunner, D. and Kuhlmann, G. and Hakkarainen, J. and Le Brazidec, J. and Broquet, G.},
    title = {Documentation of plume detection and quantification methods},
    institution = {ECMWF (CoCO2 report D4.3).},
    year = {2021},
    url = {https://www.coco2-project.eu/sites/default/files/2022-03/CoCO2-D4-3-V1-0.pdf},
    note = {last access 7 December 2026}
}

@article{Koene24,
  author={Koene, E. and Brunner, D. and Kuhlmann, G.},
  title={On the theory of the divergence method for quantifying source emissions from satellite observations},
  journal={Journal of Geophysical Research: Atmospheres},
  volume={129},
  number={12},
  pages={e2023JD039904},
  year={2024},
  doi = {10.1029/2023JD039904}
}

@article{Koene25,
  title={Bayesian denoising of satellite images using co-registered {NO$_2$} images},
  author={Koene, Erik Franciscus Maria and Kuhlmann, Gerrit and Brunner, Dominik},
  journal={Atmospheric Measurement Techniques},
  volume={19},
  pages={3999--4012},
  year={2026},
  publisher={Copernicus Publications G{\"o}ttingen, Germany},
  doi = {10.5194/amt-19-3999-2026}
}

@article{Wang20,
    author = {Wang, Y. and Broquet, G. and Br\'eon, F.-M. and Lespinas, F. and Buchwitz, M. and Reuter, M. and Meijer, Y. and Loescher, A. and Janssens-Maenhout, G. and Zheng, B. and Ciais, P.},
    title = {{PMIF} v1.0: assessing the potential of satellite observations to constrain {CO2} emissions from large cities and point sources over the globe using synthetic data},
    journal = {Geoscientific Model Development },
    volume = {13},
    number = {11},
    pages = {5813-5831},
    year = {2020},
    doi = {10.5194/gmd-13-5813-2020}
}

@conference{Sarkka11,
    author = {S{\"a}rkk{\"a}, S.},
    booktitle = {Artificial Neural Networks and Machine Learning -- ICANN 2011. Lecture Notes in Computer Science},
    title = {{Linear Operators and Stochastic Partial Differential Equations in Gaussian Process Regression}},
    editor = {Honkela, Timo and Duch, W. and Girolami, M. and Kaski, S.},
    year = {2011},
    pages = {151-158},
    volume = {6792},
    organization = {Springer, Berlin, Heidelberg},
    doi = {10.1007/978-3-642-21738-8_20}
}

@article{Hakkarainen2021,
title = {{Analyzing nitrogen oxides to carbon dioxide emission ratios from space: A case study of Matimba Power Station in South Africa}},
author = {Janne Hakkarainen and Monika E. Szeląg and Iolanda Ialongo and Christian Retscher and Tomohiro Oda and David Crisp},
journal = {Atmospheric Environment: X},
volume = {10},
pages = {100110},
year = {2021},
issn = {2590-1621},
doi = {10.1016/j.aeaoa.2021.100110}
}

@article{Hakkarainen2022,
    title={{Analyzing Local Carbon Dioxide and Nitrogen Oxide Emissions From Space Using the Divergence Method: An Application to the Synthetic SMARTCARB Dataset}},
    author={Hakkarainen, Janne and Ialongo, Iolanda and Koene, Erik and Szel{\k{a}}g, Monika E and Tamminen, Johanna and Kuhlmann, Gerrit and Brunner, Dominik},
    journal={Frontiers in Remote Sensing},
    volume={3},
    pages={878731},
    year={2022},
    doi = {10.3389/frsen.2022.878731}
}

@article{Hakkarainen2024,
    title={Analyzing nitrogen dioxide to nitrogen oxide scaling factors for data-driven satellite-based emission estimation methods: {A case study of Matimba/Medupi power stations in South Africa}},
    author={Hakkarainen, Janne and Kuhlmann, Gerrit and Koene, Erik and Santaren, Diego and Meier, Sandro and Krol, Maarten C and van Stratum, Bart JH and Ialongo, Iolanda and Chevallier, Fr{\'e}d{\'e}ric and Tamminen, Johanna and Dominik Brunner and Gr{\'e}goire Broquet},
    journal={Atmospheric Pollution Research},
    volume={15},
    number={7},
    pages={102171},
    year={2024},
    doi = {10.1016/j.apr.2024.102171}
}

@article{Hakkarainen2025,
    title = {{Linear integrated mass enhancement: A method for estimating hotspot emission rates from space-based plume observations}},
    author = {Janne Hakkarainen and Iolanda Ialongo and Daniel J. Varon and Gerrit Kuhlmann and Maarten C. Krol},
    journal = {Remote Sensing of Environment},
    volume = {319},
    pages = {114623},
    year = {2025},
    issn = {0034-4257},
    doi = {10.1016/j.rse.2025.114623}
}

@article{Santaren25,
    title = {Benchmarking data-driven inversion methods for the estimation of local {CO$_2$ emissions from XCO$_2$ and NO$_2$} satellite images},
    author = {Santaren, Diego and Hakkarainen, Janne and Kuhlmann, Gerrit and Koene, Erik and Chevallier, Fr{\'e}d{\'e}ric and Ialongo, Iolanda and Lindqvist, Hannakaisa and Nurmela, Janne and Tamminen, Johanna and Amor{\'o}s, Laia and Brunner, Dominik and Broquet, Gr{\'e'}goire},
    journal = {Atmospheric Measurement Techniques},
    volume = {18},
    number = {1},
    pages = {211-239},
    year = {2025},
    publisher = {G{\"o}ttingen, Germany},
    doi = {10.5194/amt-18-211-2025}
}

@book{Jacob99,
    title={{Introduction to Atmospheric Chemistry}},
    author={Jacob, Daniel J},
    year={1999},
    publisher={Princeton university press},
    isbn = {9780691001852}
}

@techreport{Pinty17,
    title = {{An Operational Anthropogenic CO$_2$ Emissions Monitoring \& Verification System - Baseline Requirements, Model Components and Functional Architecture}},
    author = {Pinty, B. and Janssens-Maenhout, G. and Dowell, M. and Zunker, H. and Brunhes, T. and Ciais, P. and Dee, D. and Denier Van Der Gon, H. and Dolman, H. and Drinkwater, M. and Engelen, R. and Heimann, M. and Holmlund, K. and Husband, R. and Kentarchos, A. and Meijer, Y. and Palmer, P. and Scholze, M.},
    Institution = {Publications Office of the European Union, Luxembourg, EUR 28736 EN},
    year = {2017},
    doi = {10.2760/08644}
}

@article{Lamminpaa25,
  title = {{Forward model emulator for atmospheric radiative transfer using Gaussian processes and cross validation}},
  author = {Lamminp{\"a}{\"a}, Otto and Susiluoto, Jouni and Hobbs, Jonathan and McDuffie, James and Braverman, Amy and Owhadi, Houman},
  journal = {Atmospheric Measurement Techniques},
  volume = {18},
  number = {3},
  pages = {673--694},
  year = {2025},
  doi = {10.5194/amt-18-673-2025}
}

@article{Susiluoto20,
  title = {{Efficient multi-scale Gaussian process regression for massive remote sensing data with satGP v0.1.2}},
  author={Susiluoto, Jouni and Spantini, Alessio and Haario, Heikki and H{\"a}rk{\"o}nen, Teemu and Marzouk, Youssef},
  journal={Geoscientific Model Development},
  volume={13},
  number={7},
  pages={3439--3463},
  year={2020},
  publisher={Copernicus Publications G{\"o}ttingen, Germany},
  doi = {10.5194/gmd-13-3439-2020}
}

@manual{Cartopy,
author = {{Met Office}},
title = {{Cartopy: a cartographic python library with a Matplotlib interface}},
edition = {v0.16},
year = {2010--2018},
address = {Exeter, Devon},
url = {https://cartopy.readthedocs.io},
note = {last access: 7 December 2026}
}

@article{Varon2018,
  title = {Quantifying methane point sources from fine-scale satellite observations of atmospheric methane plumes},
  author = {Varon, Daniel J and Jacob, Daniel J and McKeever, Jason and Jervis, Dylan and Durak, Berke OA and Xia, Yan and Huang, Yi},
  journal = {Atmospheric Measurement Techniques},
  volume = {11},
  number = {10},
  pages = {5673--5686},
  year = {2018},
  publisher = {Copernicus Publications G{\"o}ttingen, Germany},
  doi = {10.5194/amt-11-5673-2018}
}

@article{Berlinghieri23,
  title={{Gaussian processes at the Helm(holtz): A more fluid model for ocean currents}},
  author={Berlinghieri, Renato and Trippe, Brian L and Burt, David R and Giordano, Ryan and Srinivasan, Kaushik and {\"O}zg{\"o}kmen, Tamay and Xia, Junfei and Broderick, Tamara},
  journal={arXiv [preprint], arXiv:2302.10364},
  year={2023}
}

@book{okabe00,
  title = {{Spatial Tessellations: Concepts and Applications of Voronoi Diagrams}},
  edition = {2},
  author={Okabe, Atsuyuki and Boots, Barry and Sugihara, Kokichi and Chiu, Sung N},
  publisher={John Wiley and Sons},
  year={2000},
  doi = {10.1002/9780470317013}
}

@book{holton13,
  title={{An Introduction to Dynamic Meteorology}},
  author={Holton, James R and Hakim, Gregory J},
  volume={88},
  year={2013},
  publisher={Academic press},
  isbn ={9780123848666}
}

@article{Tresp:2000,
  title={Mixtures of {Gaussian} processes},
  author={Tresp, Volker},
  journal={Advances in Neural Information Processing Systems},
  volume={13},
  pages = {654--660},
  year={2000},
  url = {https://papers.nips.cc/paper_files/paper/2000/hash/9fdb62f932adf55af2c0e09e55861964-Abstract.html},
  note = {last access: 7 December 2026}
}

@inproceedings{Nguyen:2014,
  title={{Fast Allocation of {Gaussian} Process Experts}},
  author={Nguyen, Trung and Bonilla, Edwin},
  booktitle={International Conference on Machine Learning},
  series = {Proceedings of Machine Learning Research},
  pages={145--153},
  year={2014},
  url = {https://proceedings.mlr.press/v32/nguyena14.html},
  note = {last access: 7 December 2026}
}

@article{Zhang:2019,
  author  = {Michael Minyi Zhang and Sinead A. Williamson},
  title   = {Embarrassingly Parallel Inference for {Gaussian} Processes},
  journal = {Journal of Machine Learning Research},
  year    = {2019},
  volume  = {20},
  number  = {169},
  pages   = {1-26},
  url = {https://jmlr.org/papers/v20/18-374.html},
  note = {last access: 7 December 2026}
}

@article{Harkonen:2025,
  author  = {Teemu H{{\"a}}rk{{\"o}}nen and Sara Wade and Kody Law and Lassi Roininen},
  title   = {{Mixtures of Gaussian Process Experts with SMC$^2$}},
  journal = {Journal of Machine Learning Research},
  year    = {2025},
  volume  = {26},
  number  = {206},
  pages   = {1--38},
  url     = {http://jmlr.org/papers/v26/22-0973.html}, 
  note = {last access: 7 December 2026}
}

@inproceedings{Sarkka:2012,
  title = 	 {{Infinite-Dimensional Kalman Filtering Approach to Spatio-Temporal Gaussian Process Regression}},
  author = 	 {S{\"a}rkk{\"a}, Simo and Hartikainen, Jouni},
  booktitle = 	 {Proceedings of the Fifteenth International Conference on Artificial Intelligence and Statistics},
  pages = 	 {993--1001},
  year = 	 {2012},
  volume = 	 {22},
  series = 	 {Proceedings of Machine Learning Research},
  month = 	 {21--23 Apr},
  address = 	 {La Palma, Canary Islands},
  url = {https://proceedings.mlr.press/v22/sarkka12.html},
  note = {last access: 7 December 2026}
}

\end{document}